\documentclass[a4paper,UKenglish,cleveref,autoref,thm-restate,nolineno]{socg-lipics-v2021}%
\hideLIPIcs  %

\graphicspath{{./figures/}}%

\title{Parameterized Complexity of\\Connected Robot Reconfiguration} %

\titlerunning{Parameterized Complexity of Connected Robot Reconfiguration}

\author{Martin N\"ollenburg}{TU Wien, Austria}{noellenburg@ac.tuwien.ac.at}{}{}%

\author{Irene Parada}{Universitat Politècnica de Catalunya, Spain}{irene.parada@upc.edu}{}{}

\author{Manuel Sorge}{TU Wien, Austria}{manuel.sorge@ac.tuwien.ac.at}{}{}

\author{Jules Wulms}{TU Eindhoven, The Netherlands}{j.j.h.m.wulms@tue.nl}{}{}

\authorrunning{M. N\"ollenburg, I. Parada, M. Sorge, J. Wulms} %

\Copyright{Martin N\"ollenburg, Irene Parada, Manuel Sorge, and Jules Wulms} %



\category{} %

\relatedversion{} %

\acknowledgements{The authors would like to thank Daniel Rohr and Esra Ceylan for preliminary discussion on the topic of this paper.}%

\EventEditors{John Q. Open and Joan R. Access}
\EventNoEds{2}
\EventLongTitle{42nd Conference on Very Important Topics (CVIT 2016)}
\EventShortTitle{CVIT 2016}
\EventAcronym{CVIT}
\EventYear{2016}
\EventDate{December 24--27, 2016}
\EventLocation{Little Whinging, United Kingdom}
\EventLogo{}
\SeriesVolume{42}
\ArticleNo{23}

\usepackage{mathtools}
\usepackage{paralist}

\usepackage[textsize=footnotesize,backgroundcolor=green!10]{todonotes}
\usepackage[final,notref,notcite]{showkeys}

\usepackage{needspace}
\usepackage{scrextend}          %

\newcommand{\probname}[1]{\textsc{#1}}

\newcommand{\prob}[6]{%
  \needspace{3\baselineskip}
  \begin{quote}
    \begin{labeling}{#6}%
    \item[#1]
    \item[\emph{#2}]#3
    \item[\emph{#4}]#5
    \end{labeling}%
  \end{quote}%
}

\newcommand{\probdef}[3]{\prob{#1}{Instance:}{#2}{Question:}{#3}{as}}

\newcommand{\pSRR}{\textsc{Sliding Cube Reconfiguration}}
\newcommand{\pSSR}{\textsc{Sliding Square Reconfiguration}}

\newcommand{\switches}{\ensuremath{\mathcal{S}}}
\newcommand{\onset}{\ensuremath{\mathcal{P}}}
\newcommand{\on}{\ensuremath{\operatorname{on}}}
\newcommand{\off}{\ensuremath{\operatorname{off}}}
\newcommand{\pGCS}{\probname{Global Connectivity Switching}}
\newcommand{\pTGCS}{\probname{Temporal Global Connectivity Switching}}
\newcommand{\pBS}{\probname{Blob Selection}}
\newcommand{\db}{\ensuremath{\mathcal{D}}}
\newcommand{\restated}[2][restated]{{\let\origtheorem\theorem\renewcommand{\theorem}[1][]{\origtheorem[#1]}#2}}

\crefname{observation}{Observation}{Observations}
\Crefname{observation}{Observation}{Observations}

\begin{document}

\maketitle

\begin{abstract}
In recent years, the modular robot reconfiguration problem has been studied extensively, across a variety of models. 
A modular robot configuration consists of a facet-connected set of $n$ identical modules in a lattice. 
Modules can move relative to each other 
according to the specific model.
Given an initial and a target configuration, 
the goal of the reconfiguration problem is to compute a (short) sequence of moves that transforms between them and, crucially, preserves connectivity at all times.
For some models, including pivoting squares, even deciding whether a reconfiguration sequence exists is PSPACE-complete. 
For other universally reconfigurable models, like sliding squares and cubes, 
minimizing the number of moves is NP-hard. %
We hence study the complexity of the reconfiguration problem parameterized by 
the length~$k$ of the reconfiguration sequence. 

We consider the well-established sliding and pivoting models in a cube/square lattice. 
We show that in both the sliding and the pivoting \emph{cubes} models, finding a $k$-move reconfiguration sequence is W[1]-hard. %
In contrast, for the sliding and the pivoting \emph{squares} model, we provide an FPT algorithm to find a $k$-move sequence in $f(k) \cdot n^{O(1)}$ time by reducing it to a graph switching problem. 
In it, a configuration is modeled as a graph where a bounded number $p$ of edge sets can be locally switched to mimic connectivity during reconfiguration.
We prove that this problem is fixed-parameter tractable in $p$ by exploiting the planarity of the graph, which solves an open problem of independent interest. 
While our reconfiguration results are stated for sliding and pivoting cube/square models, we believe our techniques are more widely applicable: we leverage only general properties of facet-connected modular robot reconfiguration problems, such as connectivity and locality of moves.
\end{abstract}

\section{Introduction}
\label{sec:introduction}

A modular robot configuration consists of $n$ indistinguishable modules on a lattice, occupying a facet-connected set of cells. 
A self-reconfiguring modular robot changes shape by moving its modules relative to one another, provided that the motions preserve connectivity at all times. 
The goal of the reconfiguration problem is to transform an initial configuration into a target one using as few moves as possible.

Much of the algorithmic work on modular robot reconfiguration concerns sliding squares and cubes, which move along the boundary of the configuration by sliding in a straight line or around a convex corner; see Figures~\ref{fig:moves}(a--d). 
Dumitrescu and Pach showed that any two configurations of $n$ squares can be reconfigured in $O(n^2)$ sliding moves~\cite{pushing06}, and Abel et al.\ established the corresponding bound for cubes~\cite{universal24}. 
Both bounds are tight in the worst case. 
Subsequent work on sliding squares and cubes 
focused on input-sensitive algorithms~\cite{compactsquares22,inputsensitive25,compactjournal25}
and parallelizing moves~\cite{parallel3d26,parallel2d25}.
On a high level, these algorithms transform the source and target into canonical configurations that are easy to reconfigure between. 
Reversing the target’s transformation then completes the sequence.
This detour can require many moves even when the source and target are only a few moves apart.
Minimizing the number of moves is NP-hard for sliding squares~\cite{compactsquares22} 
and log-APX-hard for sliding cubes~\cite{parallel3d26}. 
When allowing moves in parallel, 
deciding whether reconfiguration is possible in a constant number of rounds
is NP-hard for both squares and cubes~\cite{parallel3d26,parallel2d25}.

For pivoting squares and cubes, the difficulty arises even before one asks for a shortest sequence. 
In this model, squares (resp.\ cubes) pivot around vertices (resp.\ edges) shared with other squares (resp.\ cubes); see Figures~\ref{fig:moves}(e--h). 
Pivoting cubes require additional clearance throughout the rotation. 
Due to that, deciding whether reconfiguration is possible becomes $\mathrm{PSPACE}$-complete for pivoting squares and cubes~\cite{characterizing21,pivot3d23}.
Reconfiguration algorithms exist for restricted configuration families~\cite{feshbachsung21,sung15}. 
Moreover, five auxiliary squares suffice for universal reconfiguration of pivoting squares~\cite{helpers21}. 
For pivoting hexagons, the standard set of moves leads to the reconfiguration being also $\mathrm{PSPACE}$-hard, but adding a more powerful move that allows pivoting across small gaps leads to a universal reconfiguration algorithm.
All the algorithms above also go through canonical configurations 
and can therefore yield reconfiguration sequences far from optimal.

\subparagraph{Our contribution.}
We study bounded-length reconfiguration for modular robots under the global connectivity requirement, and provide the following separation between 2D and 3D robots in terms of the computational complexity. %
We show that deciding whether a configuration of sliding or pivoting \emph{cubes} 
can be reconfigured into another in $k$ moves is W[1]-hard parameterized by $k$ (\cref{sec:hardness}). 
In contrast, in dimension $2$, we show that this reconfiguration problem for sliding and pivoting \emph{squares} is fixed-parameter tractable. 
To show this result, we reduce to a temporal switching problem on planar graphs (\cref{sec:reduction}).
Proving that this switching problem is fixed-parameter tractable (\cref{sec:planar-switching}) 
is of independent interest and answers an open problem in the literature~\cite{KernFirbasSorge2026}.%

\subparagraph{Other related work.}
The reconfiguration problem has been studied for other models of modular robots. 
In a variation of the sliding squares model only allowing convex transitions,
a constant-size \emph{seed} suffices to transform between any two configurations with matching checkerboard color counts in $O(n^2)$ rotations~\cite{rotations24}.
For a variety of other models, which apply to existing robotic designs with various particular capabilities, 
reconfiguration requires that the modules are grouped in \emph{meta-modules}, which allows for asymptotically efficient reconfiguration~\cite{direct11,comb09,hierarchy08,hinges21}.
In coordinated motion planning, squares move between adjacent grid positions, subject to collision-avoidance constraints and, in some variants, connectivity constraints (weaker than the ones for sliding squares).
Parallel reconfiguration has been studied in this context with~\cite{connectedswarm23,labeledswarm24} and without~\cite{swarm19}
connectivity constraints. %

Work at the intersection of parameterized complexity and (robot) reconfiguration has yielded fixed-parameter algorithms for moving unlabeled tokens along empty paths in graphs, parameterized by the number of moves%
~\cite{atoms22}.
Routing agents to assigned destinations on planar graphs while avoiding collisions is also fixed-parameter tractable parameterized by the total distance traveled~\cite{energyrouting24}. 
When the occupied vertices must remain connected, routing on general graphs is \(\mathrm{W}[1]\)-hard in the number of agents even for three parallel rounds~\cite{comm25}.

On the technical side, our algorithm has to maintain a global property, connectivity, under a bounded number of local changes.
Since first-order formulas can encode local properties this is related to first-order logic augmented with graph connectivity atoms~\cite{Bojanczyk21,SchirrmacherSV23}, whose model-checking problem has been studied actively recently, with several tractability results on sparse graph classes~\cite{PilipczukSSTV22,GolovachST23,SchirrmacherSSTV24}.
In fact, we will finally also reduce to a first-order model-checking problem which is solvable in fixed-parameter time on logical structures of bounded so-called twin-width.
The results from sparse graph classes seem unfortunately not more directly applicable for several technical reasons that we explain in \cref{sec:planar-switching,app:tgcs-fpt}.
Generally, our approach is a novel example of the strategy that takes a geometric problem and abstracts towards an underlying constraint-satisfaction problem that is in general hard while keeping enough of the geometric structure to retain tractability~\cite{KratschMMPS21,AgrawalKLSZ24}.
In particular, the parameterized problem of connectivity switching in graphs that we intermediately reduce to is in general W[SAT]-hard and remains W[1]-hard even in planar graphs of bounded maximum degree~\cite{KernFirbasSorge2026}.
It was open whether a connectivity property of switches make it then tractable, which we confirm.

\section{Preliminaries}
\label{sec:prelims}

We focus on modular robot models in a square or cube lattice, depending on whether we work in 2D or 3D. We refer to this lattice as the grid~$G$, in which individual squares/cubes are called \emph{cells}. We consider modular robot configurations in the context of this grid: a configuration always consists of $n$ indistinguishable \emph{modules}, which \emph{occupy} cells of~$G$. If there is no module in a cell, we say that the cell is \emph{unoccupied} or \emph{empty}.

Two modules $m$ and $m'$ are considered \emph{adjacent}, if they are in facet-adjacent cells of~$G$, that is, edge-adjacency in 2D or face-adjacency in 3D. This pair of modules is \emph{connected} if they are adjacent, or there is a sequence of pairwise adjacent modules starting with~$m$ and ending with~$m'$. More abstractly, we can consider a \emph{$d$-dimensional robot configuration}, or \emph{configuration} for short, as an occupied subset $C \subseteq G$, where $G$ is a $d$-dimensional grid $\mathbb{Z}^d$. Such a configuration is connected, if every pair of modules in the configuration is connected.

\begin{figure}
    \centering
    \includegraphics[]{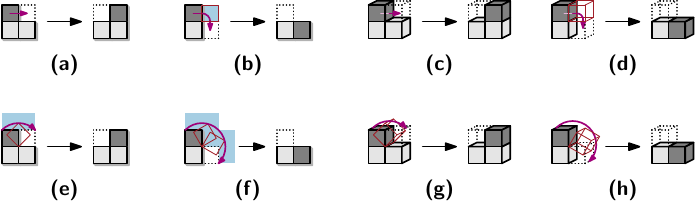}
    \caption{Moves in various models: sliding squares \textbf{\textsf{(a)}}-\textbf{\textsf{(b)}}, sliding cubes \textbf{\textsf{(c)}}-\textbf{\textsf{(d)}}, pivoting squares \textbf{\textsf{(e)}}-\textbf{\textsf{(f)}}, and pivoting cubes \textbf{\textsf{(g)}}-\textbf{\textsf{(h)}}. For the sliding models we show a \emph{slide} and a \emph{convex transition} respectively; for pivoting models $90^\circ$ and $180^\circ$ pivots, respectively. The dark gray module~$m$ moves from cell~$c$ to~$c'$ (dotted outlines); for squares, we indicate in blue which cells must be empty.}
    \label{fig:moves}
\end{figure}

A configuration $C$ can rearrange itself through moves. A \emph{move} changes the location of a module~$m\in C$ from a cell~$c$ to a cell~$c'$. First consider the \emph{sliding squares model}, in which a move is either a slide or a convex transition; see Figures~\ref{fig:moves}(a--b).
A \emph{slide} moves a module~$m$ in cell~$c$ to an edge-adjacent cell~$c'$, along two other (light gray) modules.
A \emph{convex transition} moves a module~$m$ around an edge-adjacent module~$m'$ to a vertex-adjacent empty cell~$c'$.
Consider a 4-cycle~$\square$ of pairwise adjacent cells in $G$.
A slide is \emph{feasible} if three cells of~$\square$ are occupied; $c'$ is the unoccupied cell of~$\square$ and $c$ is adjacent to $c'$ in $\square$.
The convex transition is \emph{feasible} when two adjacent cells of~$\square$ are unoccupied; $c$ is an occupied cell and $c'$ is the cell in~$\square$ not adjacent to~$c$.
A move for module~$m$, transforming configuration~$A$ to configuration~$B$, is \emph{non-breaking}, if the move is feasible and maintains connectivity, that is, $A\setminus\{m\}$ is connected; a feasible move that does not maintain connectivity is \emph{breaking}.%

These definitions extend to different models; see Figures~\ref{fig:moves}(c--h). In the sliding cubes model, during a slide module~$m$ moves to a face-adjacent cell, and during a convex transition $m$ moves around a face-adjacent cell to an edge-adjacent cell. These moves happen in a single plane of $G$, and hence their feasibility can still be expressed via 4-cycles in~$G$. Similarly, we can consider restricted pivoting models, in which $m$ can perform a $90^\circ$ or a $180^\circ$ pivot that does not stay axis-aligned during the move; see Figures~\ref{fig:moves}(e--h). Pivoting moves can be defined similar to sliding moves, but require more cells to be unoccupied for move feasibility.

The optimization problem we investigate aims to find a \emph{reconfiguration sequence}: a sequence of feasible moves that transform configuration~$A$ into configuration~$B$, in which each move is non-breaking when being carried out. For the $d$-dimensional sliding and restricted pivoting cubes models, this results in the following (generic) problem statement.%

\probdef{\textsc{Sliding/Pivoting Cube Reconfiguration}}{%
  Two connected $d$-dimensional configurations $A, B$ and an integer $k$.
}{%
  Is there a reconfiguration sequence of at most $k$ moves in the sliding/pivoting model that transform $A$ into $B$?
}
We also say $A$ is the \emph{initial configuration} and $B$ the \emph{target configuration}.
Note that we require both of them to be connected.
Since each move in a reconfiguration sequence is non-breaking, all configurations that occur in a reconfiguration sequence from~$A$ are then connected as well.
If there is a sequence as above we also call it a \emph{solution}.
In the special case that $d=2$ we call the problem in the sliding model \pSSR .

A configuration is given as a list of its cells.
Throughout the paper, we use that we can check in constant time whether a given cell is contained in a given connected configuration~$C$, such as the initial or the target configuration:
Since $C$ is connected, after a translation each coordinate of each cell of~$C$ is smaller than~$|C|$, and we can thus store $C$ in a $d$-dimensional array with $|C|^d$ entries on a random-access machine.
Using the folklore technique for constant-time array initialization, setting up this array takes $O(|C|)$ time.

\section{\pSRR\ is W[1]-hard}
\label{sec:hardness}

\begin{restatable}{theorem}{hardness}
\label{thm:hardness}
  \pSRR\ parameterized by the budget $k$ of moves is W[1]-hard if the configuration and moves are at least three-dimensional.
\end{restatable}
\begin{proof}[Proof sketch.]
We prove that \pSRR\ is W[1]-hard via a reduction from the \textsc{Multicolored Clique} problem. Given a graph $G=(V,E)$ and a vertex coloring $\phi_k: V \to [k]$, we must find a subset $C\subseteq V$ of size $k$, $|C|=k$, such that every pair of distinct vertices $v_1,v_2\in C$ is adjacent $(v_1,v_2)\in E$, and has different colors, $\phi_k(v_1)\neq\phi_k(v_2)$. We reduce the instance $(G,\phi_k)$ to an instance of \pSRR.

\begin{figure}
    \centering
    \includegraphics[page=1, scale=.63]{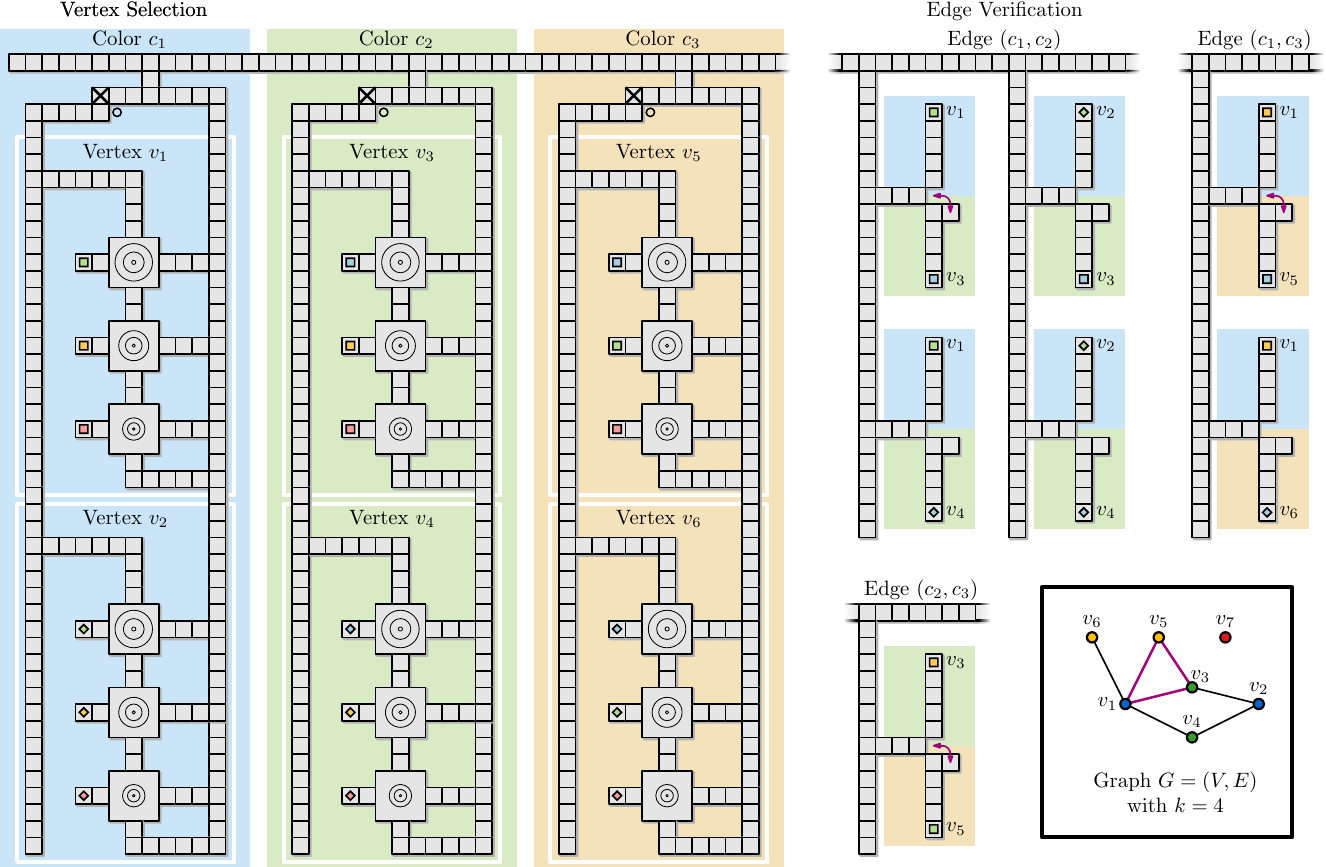}
    \caption{Vertex selection (for $3/4$ of the colors) and edge verification gadgets for graph $G$. For the purple edges of~$G$, arrows indicate the reconfiguration of corresponding edge verification gadgets.}
    \label{fig:hardness-gadgets}
\end{figure}

The reduced instance $(A, B, k')$ consists of initial and target configurations $A$ and $B$, and we must determine whether it can be reconfigured in $k' = f(k)$ moves, for some computable function $f$. The main construction is visualized in Figure~\ref{fig:hardness-gadgets}: configuration~$A$ has a vertex selection gadget for each color~$c_1, \ldots, c_k$ and an edge verification gadget for each edge in the graph $G$ (grouped by multicolored clique edge $(c_i,c_j)$ for $1 \le i<j \le k$). Only the vertex selection gadgets (each) require a small change to go from start to final position: the position near the top with the cross should not be occupied and the vertex-adjacent position with the circle should be occupied in the target configuration~$B$. Reconfiguring these modules locally, via 2 moves, disconnects the left side of the corresponding vertex selection gadget, which dangles from the top-left side of the gadget. In order to create a cycle that contains the module with the cross, the blocks with the target symbols need to be rearranged. This cycle and the crossbow gadget inside those target blocks are shown in more detail in Figure~\ref{fig:hardness-staircase}.

\begin{figure}
    \centering
    \includegraphics[page=3]{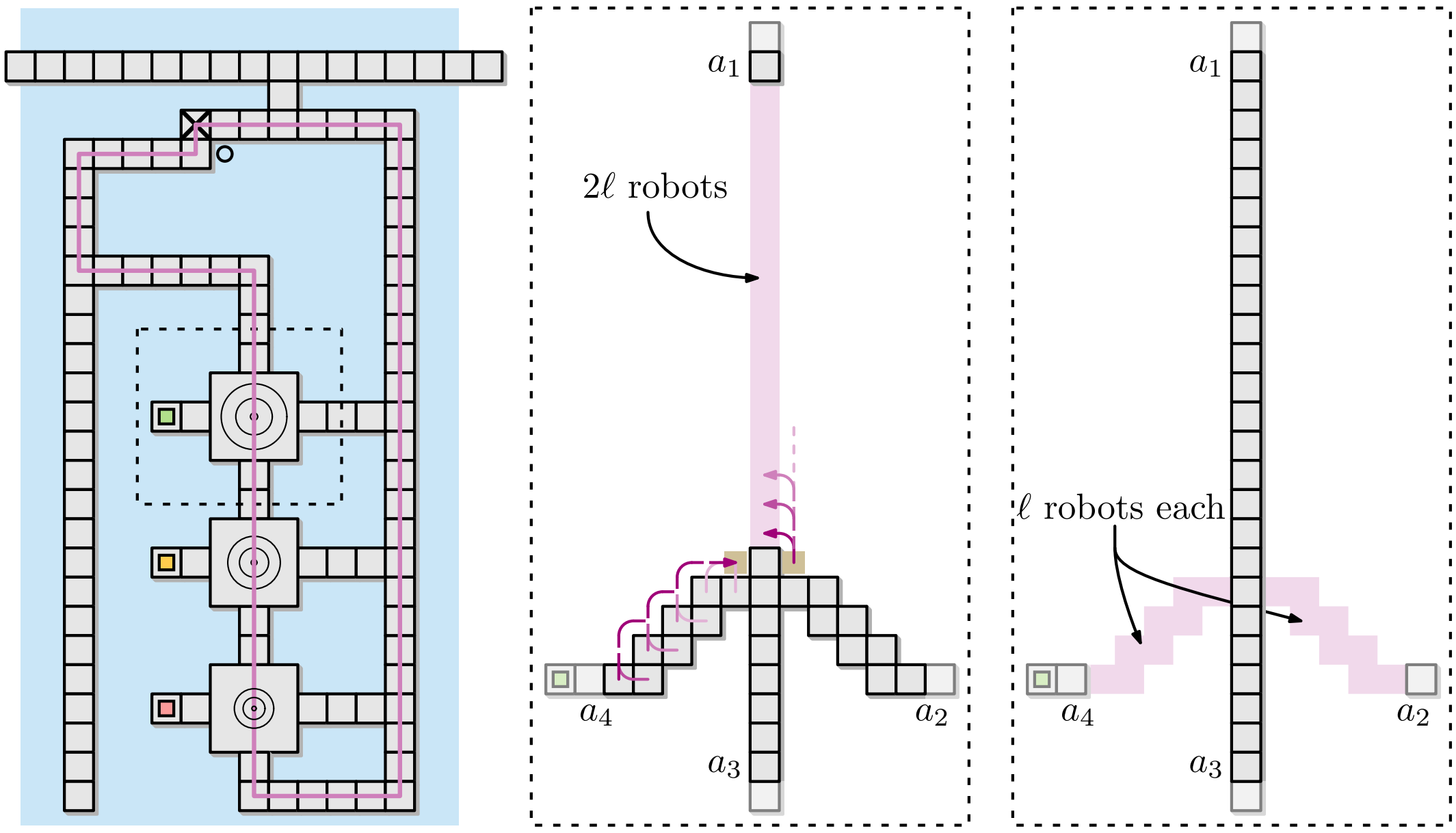}
    \caption{Crossbow gadget with intended reconfiguration: (left) the vertex selection cycle that requires reconfiguration of an entire sequence of crossbow gadgets, (middle) crossbow reconfiguration by deconstructing the staircases, moving modules one by one to the (brown) bridge base, and building the bridge using modules that reach the bridge base, (right) the reconfigured gadget.}
    \label{fig:hardness-staircase}
\end{figure}

To create the cycle, the crossbow gadgets within the target blocks must reconfigure to connect adapters $a_1$ and $a_3$ by building a bridge within each target block involved in the cycle. Doing so will break the connection between $a_2$ and $a_4$, and as a result, the component connected to $a_4$ will be disconnected from the rest of the configuration. To prevent $a_4$ from disconnecting, we can do a single move in the corresponding edge verification gadget that $a_4$ connects to, see Figure~\ref{fig:hardness-3d} for the connections between vertex verification and edge verification gadgets. These trees connecting the gadgets are the only part of the construction that does not live in a single 2D plane. By ensuring that vertices, anywhere in the construction, with degree at least three are spaced out sufficiently, moves out of this 2D plane are not profitable.

\begin{figure}[tbp]
    \centering
    \includegraphics[page=2,scale=0.63]{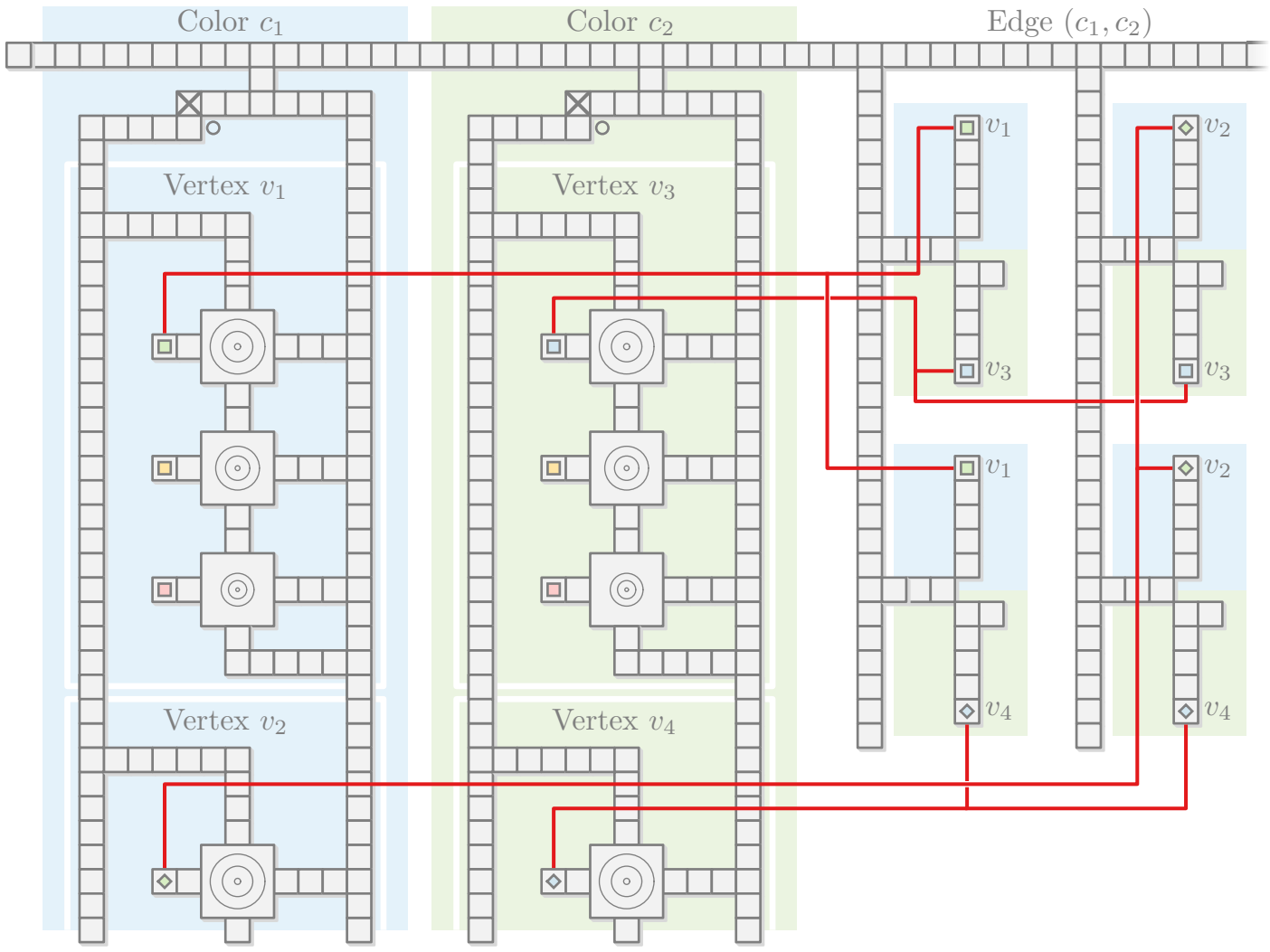}
    \caption{Three-dimensional connections in otherwise 2D instance.}
    \label{fig:hardness-3d}
\end{figure}

The argument for why \pSRR\ is at least as hard as \textsc{Multicolored Clique} goes as follows. Assume $I$ can be reconfigured with $k'$ moves. The minimum number of moves $\mathcal{M}$ to reconfigure the reduced instance $I$ should be achieved when the crossbow gadgets of only one vertex are reconfigured for each color in the vertex selection gadgets, and additionally when only few edge verification gadget moves are necessary to prevent disconnects. As such, the edge verification gadget moves should be used for both components that meet in each edge verification gadget. From such a sequence of moves, we can therefore read off the $k$ selected vertices, one for each color, and a minimum number of moves is achieved when those vertices induce a multicolored $k$-clique and reconfiguring exactly $k \choose 2$ edge verification gadgets suffices. In the other direction, if $G$ has a multicolored $k$-clique, then in the reduced instance $I$, the edge verification gadgets for the edges in that clique can be reconfigured. Afterwards, the crossbows for the vertices in that clique can be reconfigured without disconnecting the configuration. As there is one vertex for each color, this creates a cycle containing the crossed module in each vertex selection gadget, which can therefore be reconfigured to the final state, after which all other moves are undone by reversing all other reconfiguration steps. This should again lead to $\mathcal{M}$ moves.

What remains is proving what the minimum number~$\mathcal{M}$ of moves is for these reconfigurations, as we intend to set $k'=\mathcal{M} = f(k)$ for the reduced instance. By the above argument, $(G,\phi_k)$ is a \textsc{yes}-instance iff $(A, B,  ,k')$ is a \textsc{yes}-instance. Additionally, we must show that no other reconfiguration of~$I$ exists that uses fewer than $\mathcal{M}$ moves. In this proof sketch we determine the number of moves of the intended reconfiguration. Details on the minimality of the intended sequence are deferred to Appendix~\ref{app:hardness}; the proof requires that crossbow gadgets have different bridge lengths to prevent reconfiguration sequences of fewer moves.

\begin{description}
    \item[Edge verification] requires $k(k+1)$ moves: we need to verify all edges of a $k$-clique, and for each we need two moves (one to connect and create a cycle, and one to undo).
    \item[Vertex selection] takes $k(2+2\mathcal{C})$ total moves, where $\mathcal{C}$ is how many moves we spend on reconfiguring a sequence of $k-1$ crossbow gadgets. There are $k$ colors, and for each color we reconfigure crossbows and then do two moves to get to the final configuration. The crossbow gadgets must be returned to their initial state, hence the factor two.
    \item[Crossbow] reconfiguration consists of deconstructing the staircases and constructing the bridge; see Figure~\ref{fig:hardness-staircase}. Constructing a bridge of length $2\ell$ costs $\frac{2\ell(2\ell+1)}{2}=\ell(2\ell+1)$ moves if the modules are at the (brown) base of the bridge. To obtain all these modules, we deconstruct two staircases of $\ell$ modules each. The number of moves to deconstruct a single staircase, that is, bringing each staircase module to the bridge base, can be expressed as the sequence $1+1+3+3+4+4+5+5+6+6+...$. If $\ell\geq4$ and $\ell$ is even, this sequence can be captured by the closed formula
\begin{equation}
    C(\ell) \coloneqq 2\left( \frac{(\ell/2+1)(\ell/2+2)}{2}-2 \right).
\end{equation}
An intended reconfiguration of a crossbow gadget deconstructs both staircases left and right of the base of the bridge, hence $2C(\ell)$ moves are used. Reconfiguring a crossbow gadget then takes $2(\ell(2\ell+1) + 2 C(\ell))$, with an additional factor two for undoing.
\end{description}
We prove that the minimum number~$\mathcal{M}$ of moves is equal to $ k(k+1) + k(2+2\mathcal{C})$.
\end{proof}

\begin{figure}[t]
    \centering\includegraphics[page=5]{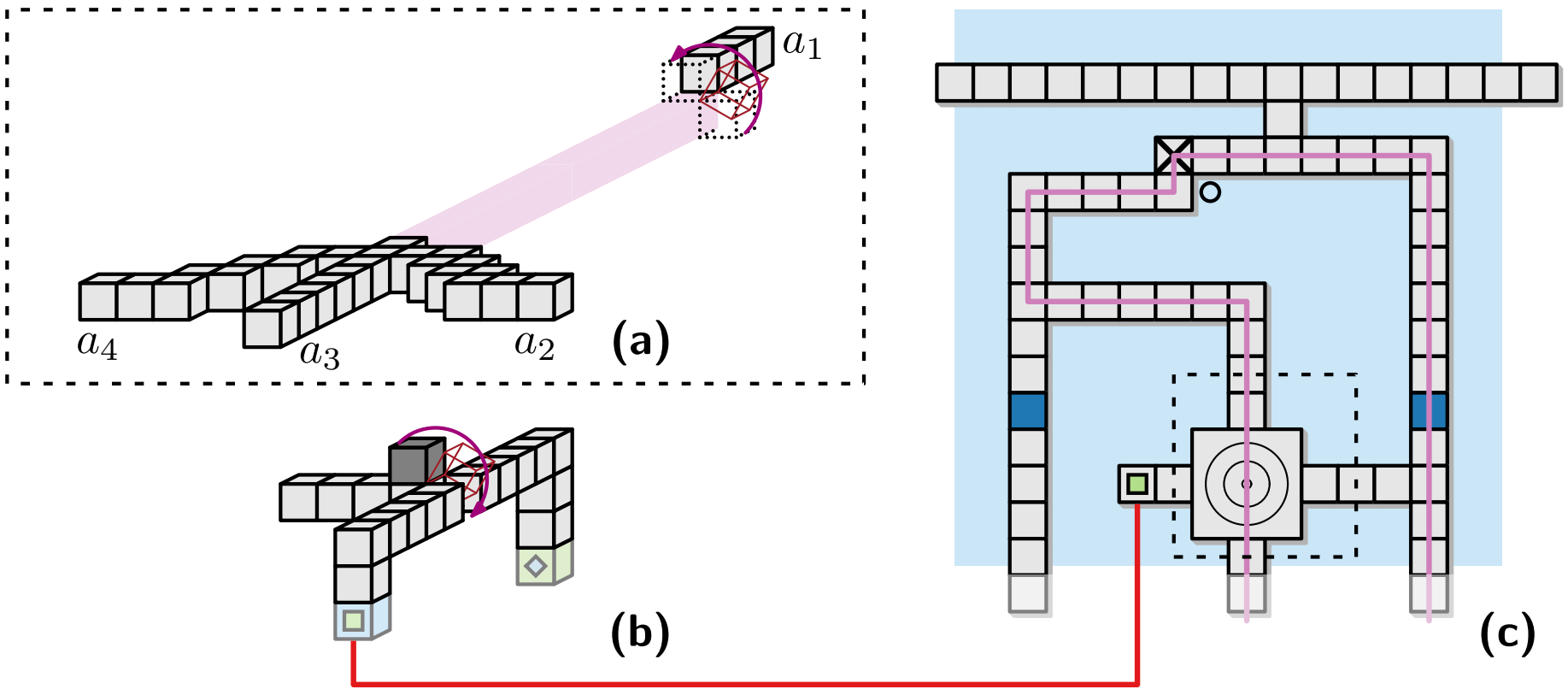}
    \caption{Changes in our reduction for pivoting cubes: \textbf{\textsf{(a)}} the end of the bridge in each crossbow gadget is located one cell higher to allow the last module to finish the bridge with a $180^\circ$ pivot; \textbf{\textsf{(b)}} the moving module in edge verification gadgets is relocated to ``verify'' in one $180^\circ$ pivot; \textbf{\textsf{(c)}} the height difference in vertex selection gadgets can be corrected at the blue modules.}
    \label{fig:hardness-pivoting}
\end{figure}

Theorem~\ref{thm:hardness} shows that fixed-parameter tractability of \pSRR\ is unlikely if we take the number~$k$ of moves as the parameter. While our reduction is specific to the sliding cubes model, it should extend to many other facet-connected robot reconfiguration models. To illustrate this, we show how to adapt our reduction to the (restrictive) pivoting cube model, see Figure~\ref{fig:hardness-pivoting}. Because this model also uses face-connected cube modules, in the reduction the same cubes are allowed to perform moves. However, (restrictive) pivoting moves require more surrounding cells to be unoccupied for feasibility. Outside of crossbow and edge verification gadgets, the intended behavior carries over. Inside these gadgets, we need to make small changes to ensure the intended behavior is achieved, as illustrated in Figure~\ref{fig:hardness-pivoting}. Given the changes, the reduction admits an analogous proof.

\begin{corollary}
  \textsc{Pivoting Cube Reconfiguration} parameterized by the budget $k$ of moves is W[1]-hard if the configuration and moves are at least three-dimensional.
\end{corollary}

\section{The switching problem behind \pSSR}
\label{sec:reduction}
\newcommand{\sqlen}{\ensuremath{5k}}

In this section we reduce \pSSR\ to a temporal variant of the \pGCS\ problem.
Briefly, in this problem, we are given a vertex set and a set of switches over these vertices, which each can turn an edge subset on or off.
The task is to decide if, for a given integer $p$, it is possible to turn on at most $p$ switches to make the resulting graph connected.
In \cref{sec:planar-switching} we prove that the resulting switching problem is fixed-parameter tractable with respect to a suitable parameter.
Combined, this will yield the following theorem, whose detailed proof is given in \cref{app:reduction}.%
\begin{restatable}{theorem}{thmssrfpt}\label{thm:ssr-fpt}
  \pSSR\ and its analogue for pivoting squares, with $n$ modules and at most $k$ moves, can be solved in $f(k) \cdot n^{O(1)}$ time for some computable function~$f$.
\end{restatable}

\begin{figure}[t]
  \centering
  \includegraphics{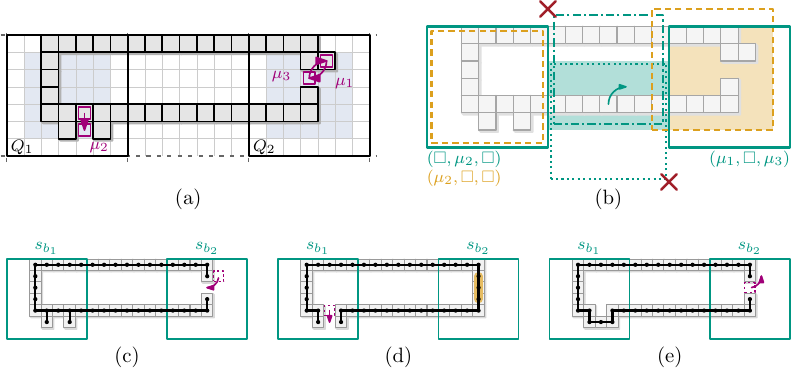}
  \caption{Overview of the reduction from \pSSR\ to \pTGCS. (a) The initial configuration and solution, and a covering by two rectangles $Q_1, Q_2$ indicated in black. (b) A subset of the initial blob database, some blobs shown with both their rectangle and their partial move sequences. They are colored green and orange as in the disjointifying step. Shaded areas mark overlaps, removed green blobs are marked with an x. (c) The three graphs realized by the union of the partial move sequences of the selected solution blobs.}
  \label{fig:outline}
\end{figure}

\subsection{Reduction to the non-breaking blob-selection problem}
\label{sec:blob-selection}

\looseness=-1
The reduction to graph switching works via an intermediate blob-selection problem that encapsulates all choices that we have to make locally in the robot-reconfiguration model under consideration and boils them down to ensuring connectivity properties.
Consult \cref{fig:outline} in the following for illustrations.
The full details are given in \cref{app:blob-selection}.
We describe the reduction for sliding squares.
For pivoting squares only the size of the squares and of their margins changes, because the feasibility of a pivot depends on cells at distance two from the moving module; see \cref{app:pivoting}.
Consider an initial configuration~$A$ and a target configuration~$B$ and consider a reconfiguration sequence~$S$ with $k$ moves.
Mark a cell~$c$ (occupied or not) in the initial configuration~$A$ if at any point in $S$ a module moves into or out of~$c$; this yields a total of at most $2k$ marked cells.
Consider covering the marked cells with pairwise disjoint squares (collections of cells of the grid in a square shape) such that each marked cell lies in the interior of its square, that is, not on the boundary of the square.
As we will see, it is possible to cover the marked cells in this way with at most $k$ squares of side-length~\sqlen.
To find $S$ algorithmically, we could look instead for the correct set of at most $k$ disjoint squares that cover the solution.
This would be sufficient because, once we have the covering squares, we could guess the solution in $f(k)$ time by brute force.

\looseness=-1
\subparagraph{Blobs.} To find the correct squares, it is useful to already know how the solution within them looks like.
To this end, we first build a database of tuples, each consisting of (1) a square of side-length \sqlen\ in the input grid and (2) a concrete set of at most $k$ time-stamped moves between cells in the interior of the square.
We require that, when carried out in this square on its own, all of these moves are feasible (but possibly breaking) and that afterwards the square looks as in the target configuration~$B$.
We call these tuples \emph{blobs} below.
We will see that we can assume blobs to cover at least one of the $n$ modules in $A$ and thus there are $O(n \cdot f(k))$ blobs 
and a database of all possible blobs can be built in $O(n \cdot f(k))$ time for an appropriate function~$f$.
We thus need to find the blobs in the database corresponding to the solution.
Note that a single blob may contain several moves; we say the number of its moves is its \emph{weight}.
There are at most $k$ solution blobs and their weights sum to at most~$k$.

\looseness=-1
\subparagraph*{Disjointifying the blob database.} The blobs in the database can overlap and it is useful to disentangle them.
Here, two blobs overlap if their squares share a cell; in particular, two distinct blobs with the same square overlap.
But the solution blobs do not overlap we can also make the database blobs disjoint as follows:
Randomly color the blobs either orange or green with probability $1/2$, remove all the orange blobs and remove all green blobs that overlap another green blob.
By construction, the remaining blobs are pairwise disjoint.
Each of the at most $k$ solution blobs overlaps at most $f(k)$ other blobs for an appropriate function~$f$.
Hence, with probability at least $1/g(k)$ for some function~$g$, each solution blob is green and each blob that overlaps a solution blob is orange, and then all solution blobs are preserved.
This can be derandomized with standard methods; in the appendix we directly present the derandomized version.
After this step, the database consists of pairwise disjoint blobs.

\looseness=-1
\subparagraph*{The resulting blob selection problem.} We are now in the following situation:
We have a database of pairwise disjoint squares such that for each, if it covers moves of the solution, then we know exactly which moves the solution makes in this square and when.
It remains to find a selection of blobs from the database of total weight at most~$k$ such that, together, they give a solution.
Two properties of a solution come for free.
First, when defining the blobs, we have selected the moves in a blob to be feasible.
Second, each selected blob reconfigures its square into the target configuration, so we reach the target configuration if and only if we select a blob for each square in which the initial and the target configuration differ; we make these blobs mandatory and call them \emph{anchor blobs}.
It thus only remains to ensure that the moves are non-breaking, meaning that they maintain connectivity of the robot at each step.
Thus we obtain a parameter-preserving reduction to the following problem:

\probdef{\pBS}{%
  Two connected configurations $A, B$, an integer $k$, and a set $\db'$ of nonempty blobs for~$(A, B)$ whose squares are pairwise disjoint and such that each difference cell (a cell in $(A \setminus B) \cup (B \setminus A)$) is contained in the square of a blob in~$\db'$.
}{%
  Is there a non-breaking set $\db^\star \subseteq \db'$ of weight at most~$k$ that contains each anchor blob in~$\db'$?
}

\subsection{Reduction to temporal graph switching}
\label{sec:temporal-switching}

In this section we define the problem \pTGCS\ and then reduce \pBS\ to it.

\subparagraph{Temporal switching.}
Let $V$ be a set of vertices and $\tau \in \mathbb{N}$.
A \emph{temporal switch} over~$V$ with \emph{lifetime}~$\tau$ is a tuple $s = (\off(s), \on_1(s), \ldots, \on_\tau(s))$ of sets $\off(s), \on_1(s), \ldots, \on_\tau(s) \subseteq \binom{V}{2}$ of edges over~$V$.
We call $\off(s)$ the \emph{off-edges} of~$s$ and $\on_t(s)$ the \emph{on-edges of~$s$ at time step~$t$}.
A \emph{temporal switch graph} is a pair $H = (V, \switches)$ consisting of a vertex set~$V$ and a nonempty set~\switches\ of temporal switches over~$V$ that all have the same lifetime~$\tau$; we call $\tau$ the \emph{lifetime} of~$H$.
Let $\onset \subseteq \switches$ be a set of switches that we think of as being turned on.
For $t \in \{1, \ldots, \tau\}$, the graph $H^t_{\onset}$ \emph{realized} by \onset\ \emph{at time step~$t$} has vertex set~$V$ and edge set
\(
  \bigcup_{s \in \onset} \on_t(s) \;\cup \bigcup_{s \in \switches \setminus \onset} \off(s),
\)
that is, a switch that is turned off contributes its off-edges at all time steps and a switch that is turned on contributes at each time step~$t$ its on-edges at time step~$t$.
The \emph{footprint} of~$H$ is the multigraph with vertex set~$V$ that has one edge with endpoints $u$ and~$v$ for each pair $(s, \{u, v\})$ of a switch $s \in \switches$ and an edge $\{u, v\} \in \off(s) \cup \on_1(s) \cup \dots \cup \on_\tau(s)$.
We measure temporal switches by the edges that they contribute at any time step or when turned off:
The \emph{size} of a temporal switch $s \in \switches$ is $|\off(s) \cup \on_1(s) \cup \dots \cup \on_\tau(s)|$.
A temporal switch~$s$ is \emph{connected} if the graph that consists of the edges in $\off(s) \cup \on_1(s) \cup \dots \cup \on_\tau(s)$ and their endpoints is connected.
Note that we do not require the edges contributed at a single time step to form a connected graph.

\probdef{\pTGCS}{%
  A temporal switch graph $H = (V, \switches)$ with lifetime~$\tau$ and an integer $p$.
}{%
  Is there a set $\onset \subseteq \switches$ of at most $p$ switches such that $H^t_{\onset}$ is connected for each $t \in \{1, \ldots, \tau\}$?
}
The special case of \pTGCS\ with lifetime $\tau = 1$ is \pGCS.
An edge~$e$ that is present at all time steps regardless of how the switches are set can be modeled by a temporal switch~$s$ with $\off(s) = \on_1(s) = \dots = \on_\tau(s) = \{e\}$; we call such a switch \emph{static}.

\looseness=-1
\subparagraph{Outline of the reduction.}
\Cref{thm:tgcs-fpt} in \cref{sec:temporal-fpt} shows that \pTGCS\ is fixed-parameter tractable with respect to the number of switches turned on, their size, the number of time steps, and the degree of the footprint if it is the case that both the footprint is planar and the switches are connected (we can show that all of these parameters and conditions are necessary).
Our task is hence to give a parameter-preserving reduction that ensures these properties.
We now outline the main ideas.

The vertex set of our temporal switch graph will be the set of cells that are occupied by a module outside of a blob and, for each blob, all cells contained in its square.
The static edges and edge sets of switches are defined in a way to ensure planarity, small degree, and connectivity, while not introducing spurious connections.
Between pairs of modules that are not in the interior of any blob we introduce static switches that simply model the adjacency relation in the initial configuration; these modules will not move in any selection of blobs.
The blob cells are not necessarily occupied by a module; intuitively we need them to ensure planarity but we will need some way to connect them cheaply to the others.

\begin{figure}[tb]
  \centering
  \includegraphics{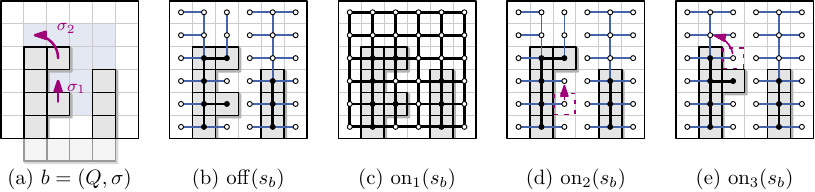}
  \caption{A blob $b = (Q, \sigma)$ with two moves and the edges of its switch~$s_b$ inside~$Q$ (gadgets omitted).
    (a)~The modules of $A \cap Q$ and their moves, the interior of~$Q$ (large black rectangle) with two local components.
    (b)~The off-edges.
    (c)~The on-edges at the dummy time step~$1$.
    (d),~(e)~The on-edges at time steps $2$ and~$3$, while the moving module (dashed) is lifted.
    Thick black edges join adjacent occupied cells; thin blue edges attach the empty cells without merging components.}
  \label{fig:blob-switch}
\end{figure}

A blob is modeled by a switch as follows; see \cref{fig:blob-switch}.
Its off-edges are the adjacencies between the modules in its square in the initial configuration, greedily extended to a spanning forest of the cells of the square that does not merge connected components of modules; the forest attaches the empty cells, which we need as vertices to keep the footprint planar.
Its on-edges at a time step are defined in the same way for the modules that do not move at this time step, reflecting that the configuration must be connected while the moving module is lifted.
Since the trees of these forests need not overlap, the switch may be disconnected.
We repair this by a dummy first time step at which the switch provides the whole grid graph of its square; this is harmless because the initial configuration is connected.
All edges are grid edges, and hence the footprint is planar.

Two pendant gadgets bridge the remaining differences between \pBS\ and \pTGCS:
First, a pendant path makes turning on the switch of a blob of weight~$m$ cost $m$ switches in total, so that the budget $p = k$ bounds the total weight.
Second, a pendant vertex that is attached only by on-edges forces the switch of each anchor blob to be turned on.
Both gadgets preserve planarity of the footprint, connectivity of the switches, and bounded degree.
The following lemma summarizes the reduction; the formal construction and its proof are in \cref{app:temporal-switching}.

\begin{restatable}{lemma}{lembstotgcs}\label{lem:bs-to-tgcs}
  There is an algorithm that, given an instance $(A, B, k, \db')$ of \pBS\ with $|A| = |B| = n$, computes in $k^{O(1)} \cdot (n + |\db'|)$ time an instance $(H, p)$ of \pTGCS\ with $p = k$ such that
  \begin{compactenum}
  \item\label{it:tgcs-params} $H = (V, \switches)$ has lifetime $k + 1$ and satisfies $|V| \leq n + (25k^2 + k) \cdot |\db'|$, the footprint of~$H$ is planar and has maximum degree at most~$11$, and each switch in~\switches\ is connected and has size at most~$50k^2$, and
  \item\label{it:tgcs-equiv} $(A, B, k, \db')$ is a yes-instance of \pBS\ if and only if $(H, p)$ is a yes-instance of \pTGCS.
  \end{compactenum}
\end{restatable}

Assuming that \pTGCS\ is fixed-parameter tractable (\cref{thm:tgcs-fpt} in \cref{sec:temporal-fpt}) we now have all tools to prove \cref{thm:ssr-fpt}:
We reduce to blob selection (\cref{sec:blob-selection}, see \cref{app:blob-selection}), then to temporal switching using \cref{lem:bs-to-tgcs}, and then apply \cref{thm:tgcs-fpt}.

\section{Planar graph switching problems}
\label{sec:temporal-fpt}
\label{sec:planar-switching}

\looseness=-1
We show that \pTGCS\ is fixed-parameter tractable. %

\begin{restatable}{theorem}{thmtgcsfpt}\label{thm:tgcs-fpt}\label{thm:gcs-fpt}%
  \pTGCS\ can be solved in $f(p, \Delta, c, \tau) \cdot |V|^{O(1)}$ time for some computable function~$f$ on temporal switch graphs $H = (V, \switches)$ with lifetime~$\tau$ in which the footprint is planar and has maximum degree at most~$\Delta$ and in which each switch is connected and has size at most~$c$.
  That is, on such temporal switch graphs \pTGCS\ is fixed-parameter tractable with respect to $p + \Delta + c + \tau$.
\end{restatable}

In particular, for $\tau = 1$, \pGCS\ is fixed-parameter tractable with respect to $p + \Delta + c$ on switch graphs with planar footprint and connected switches, which answers an open question~\cite{KernFirbasSorge2026}.

\looseness=-1
We now outline the proof of \cref{thm:tgcs-fpt}; details are provided in \cref{app:tgcs-fpt}.
For the sake of simplicity, we first focus on \pGCS, where a switch~$s$ has off-edges $\off(s)$ and a single set $\on(s)$ of on-edges and $\onset$ realizes a single graph~$H_{\onset}$; at the end we explain how the strategy extends to several time steps.
The natural approach to prove a tractability result for \pGCS\ is to create a win-win situation via tree-like decompositions:
Either the footprint has low treewidth, in which case we can check for a solution via dynamic programming, or, if it has large treewidth, then in some dense part of the graph something is unnecessary and can be removed, eventually decreasing the treewidth.
The issue here is the large-treewidth case: The effect of removing some part of the graph is a priori highly non-local because the connected components in the initial graph can be large and switches can cut them into unboundedly many different pieces, affecting connectivity between them in places that are far from the activated switches.
The key idea in the proof is to step away from the intuitive graph structure and instead to localize the effects of activating switches in an auxiliary matrix structure.
In this way, we reduce \pGCS\ to checking a local condition in this auxiliary structure, which can be done via a first-order formula.

Below we give a reduction to checking whether a given matrix of bounded twinwidth (introduced below) models a fixed first-order formula that encodes activating switches such that the resulting graph becomes connected.
Here are the key ideas that make it work.

\begin{figure}[t]
  \centering
  \includegraphics{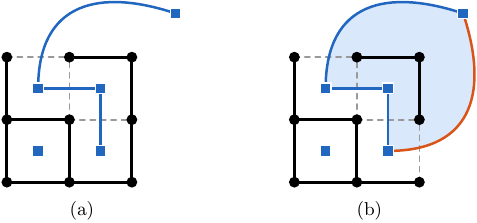}
  \caption{Connectivity of a realization in the dual.
    Disks are vertices, thick black edges are the edges of a realization, dashed edges are missing from the realization; squares are the dual vertices, and only the duals of missing edges (blue, orange) are drawn.
    (a)~The realization is connected and the duals of the missing edges form a forest.
    (b)~One more edge is missing; its dual (orange) closes a cycle separating the shaded vertices.}
  \label{fig:dual-criterion}
\end{figure}

\subparagraph*{Expressing connectivity.}
A first-order formula cannot express graph connectivity in general.
We circumvent this by planar duality.
Consider a switch graph~$H$ with a planar footprint~$G$ and fix an embedding.
Each realized graph $H_{\onset}$ consists of a subset of the edges of~$G$; call the remaining edges \emph{missing}.
Let $G^\ast$ be the dual multigraph, whose edges correspond one-to-one to the edges of~$G$.
Then $H_{\onset}$ is connected if and only if the duals of the missing edges form a forest in~$G^\ast$: a cycle among them separates the vertices inside from those outside; see \cref{fig:dual-criterion}.
The formula will thus select the switches to turn on, determine the missing edges, and verify that their duals form a forest.

\looseness=-1
The edge sets that form forests are the independent sets of the graphic matroid of~$G^\ast$, and it is well known that this matroid can be represented over the field~$\mathbb{F}_2$: there is a matrix with one column for each edge such that a set of edges forms a forest if and only if the corresponding columns are linearly independent.
Independence depends only on the selected columns and is in this sense a local property that a first-order formula can check.
However, the length of such a formula depends on the number of selected columns and on the number of rows, neither of which is so far bounded by the parameter, and the model-checking algorithm that we apply later depends exponentially on the formula length.
We next explain how to deal with this.

\subparagraph*{Keeping the formula-length bounded.}
A simple but highly useful observation is that we can activate few switches and each switch has small size, that is, both are bounded by the parameter, or more precisely by $c \cdot p$.
Thus the number of edges we can add to the initially realized graph is bounded, which means that the number of missing dual edges that we can add to the set of initially missing dual edges from the dual realization is bounded as well.
It follows that in any yes-instance, the initial missing dual edge set must contain at most $c \cdot p$ edges more than a maximal forest contained within the initial set of missing edges.
We can use this fact to find a compressed representation of the graphic matroid in the following (standard) way.

Fix a spanning forest within the missing dual edge set and extend it to a spanning tree $T$ of the dual.
The fundamental matrix of $T$ has a row for each edge of $T$ (a \emph{tree edge}) and a column for each edge not in $T$ (a \emph{co-tree edge}).
The entry for a tree edge $e$ and a co-tree edge $f$ contains 1 if $e$ is on the unique path in $T$ between the endpoints of $f$ and 0 otherwise.
Then one can show that a set $D$ of missing edges induces a forest if and only if the matrix induced by the rows $T\setminus D$ and the columns $D \setminus T$ has rank $|D \setminus T|$ over the field~$\mathbb{F}_2$ with the two elements $0$ and~$1$, in which $1 + 1 = 0$.
Since $|D \setminus T|$ is bounded by $2c \cdot p$ (at most $c \cdot p$ co-tree edges are missing initially and activating the switches makes at most $c \cdot p$ further edges missing), this can be checked by a formula whose length is bounded by the parameter.
It remains to make the fundamental matrix available to the formula.

\subparagraph*{Representing the fundamental matrix by a word.}
The fundamental matrix is fixed once $T$ is fixed; the switches only determine which of its rows and columns the formula selects.
We could thus hand the matrix to the formula as it is.
However, the matrix loses information about the embedding and we need this information (1) for the formula to define switches in a local way and (2) to be able to check the formula efficiently.
So instead we represent the fundamental matrix by the following cyclic word that retains information about the embedding.

\begin{figure}[t]
  \centering
  \includegraphics{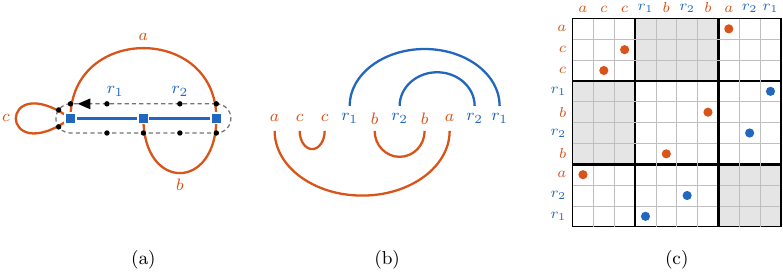}
  \caption{The Euler-tour word and its matrix.
    (a)~A spanning tree of the dual with tree edges $r_1, r_2$ (blue) and co-tree edges $a, b, c$ (orange); the walk (dashed) starts at the arrow and writes down an edge at each dot.
    (b)~The resulting word, with an arc between the two occurrences of each edge; $r_2$ is on the tree path between the endpoints of~$a$ since exactly one occurrence of~$a$ lies between the two occurrences of~$r_2$.
    (c)~The matrix that pairs the two occurrences of each edge, cut into nine zones; the shaded zones are empty.}
  \label{fig:word-matrix}
\end{figure}

Walk once around the tree~$T$ in the plane, that is, start next to an arbitrary vertex of~$T$ and follow the tree at a small distance, keeping it to the left, until returning to the start; see \cref{fig:word-matrix}(a).
While walking, write down each tree edge when passing along it and each co-tree edge when passing one of its two ends.
In the resulting cyclic word, which we call the \emph{Euler-tour word} of~$T$, each edge occurs exactly twice: the walk passes along both sides of each tree edge and passes both ends of each co-tree edge.
The word depends on the embedding and on the start of the walk; any choice works.
Consider a tree edge~$e$ and a co-tree edge~$f$.
Removing~$e$ splits $T$ into two subtrees, and the walk goes around one of them between its two traversals of~$e$ and around the other one afterwards.
Hence, $e$ is on the path in~$T$ between the endpoints of~$f$ if and only if exactly one occurrence of~$f$ lies between the two occurrences of~$e$.
Each entry of the fundamental matrix is thus determined by the relative order of four positions in the word, which a first-order formula can compare once we have given it access to the order structure.
This way of representing the cycles of a plane graph with respect to a spanning tree by a word is classical; see de Fraysseix~\cite[Proposition~6]{Fraysseix81}.

Similarly, the word allows the formula to find all edges of a switch when given one of them.
The edges at a vertex~$v$ of the footprint are, in the dual, the edges around the face that corresponds to~$v$, and the walk around~$T$ traces these faces: from an occurrence of an edge, we reach the next edge around~$v$ by one step in the word, after first jumping to the other occurrence if the edge is a co-tree edge.
Since the degree is bounded and each switch is connected and has bounded size, a bounded number of such steps reaches each edge of a switch from any other of its edges.
We mark one edge of each switch with a description of bounded length that says how to reach the remaining edges of the switch and which of them are off-edges and on-edges; there are boundedly many such descriptions, and we provide each of them to the formula as a unary relation.
After existentially selecting the switches to turn on, the formula can thus define which edges are missing.\footnote{This navigation is why first-order logic with connectivity atoms~\cite{PilipczukSSTV22} does not seem to apply directly: the edges of a switch would have to be definable from the switch within the graph to whose connectivity the atoms refer, and so they would contribute to connectivity even if they are absent from the realized graph. In the word, in contrast, the formula can walk across absent edges.}

\subparagraph*{Evaluating the formula efficiently.}
Deciding whether a structure satisfies a first-order formula is intractable in general, even for short formulas, but it is tractable on structures of bounded twin-width~\cite{BonnetKTW22}.
For a structure with a linear order, such as our word, this means the following: write the relation that pairs the two occurrences of each edge as a 0/1 matrix along the order; see \cref{fig:word-matrix}(c).
Then it is not possible to cut this matrix by many horizontal and vertical lines into zones each of which is complicated, in the sense that it contains many distinct rows or columns.
Intuitively, such structures can be shrunk step by step by merging elements that behave almost the same, with a bounded loss of information around each element, and an algorithm can evaluate the formula along the way.

Our word has this property for the following reason.
Draw each edge as an arc above the word between its two occurrences, and say that two edges \emph{cross} if their arcs do, that is, if the two occurrences of the two arcs alternate.
Two tree edges never cross, because the subtrees that the walk encloses are nested or disjoint.
Two co-tree edges never cross either, because cutting the plane along~$T$ yields a disk whose boundary is the word and in which the co-tree edges are drawn without crossings.
Hence, crossings occur only between a tree edge and a co-tree edge, and no three edges cross pairwise; this is why the tree edges can be drawn above and the co-tree edges below the word without any crossing (like a 2-page book embedding), as in \cref{fig:word-matrix}(b).
As we show in \cref{sec:sw-tww}, a cut of the matrix into many complicated zones, however, would yield three pairwise crossing edges.

\subparagraph{Generalization to \pTGCS.}
For \pTGCS, the realized graph must be connected at each time step.
The strategy carries over: the footprint contains the edges of all switches at all time steps, it is planar, and the tree~$T$ and the word are defined as before.
In particular, the word does not depend on the time step.
The time steps enter only through the unary relations: the description that marks a switch now also records, for each edge of the switch, the time steps at which it is an on-edge.
This is where we need that nothing changes over time outside the switches that are turned on: there are still boundedly many descriptions, and from the boundedly many selected switches the formula can define, for each time step separately, which edges are missing, and check the rank condition for this time step.
In \cref{app:tgcs-fpt} we present the proof directly for \pTGCS.

\bibliography{bibfile}

\begin{thebibliography}{10}

\bibitem{universal24}
Zachary Abel, Hugo~A. Akitaya, Scott~Duke Kominers, Matias Korman, and
  Frederick Stock.
\newblock A universal in-place reconfiguration algorithm for sliding
  cube-shaped robots in a quadratic number of moves.
\newblock In {\em 40th International Symposium on Computational Geometry (SoCG
  2024)}, volume 293 of {\em LIPIcs}, pages 1:1--1:14, 2024.
\newblock \href {https://doi.org/10.4230/LIPIcs.SoCG.2024.1}
  {\path{doi:10.4230/LIPIcs.SoCG.2024.1}}.

\bibitem{AgrawalKLSZ24}
Akanksha Agrawal, Kristine V.~K. Knudsen, Daniel Lokshtanov, Saket Saurabh, and
  Meirav Zehavi.
\newblock The parameterized complexity of guarding almost convex polygons.
\newblock {\em Discrete \& Computational Geometry}, 71(2):358--398, 2024.
\newblock \href {https://doi.org/10.1007/s00454-023-00569-y}
  {\path{doi:10.1007/s00454-023-00569-y}}.

\bibitem{helpers21}
Hugo~A. Akitaya, Esther~M. Arkin, Mirela Damian, Erik~D. Demaine, Vida
  Dujmović, Robin Flatland, Matias Korman, Belén Palop, Irene Parada, André
  van Renssen, and Vera Sacristán.
\newblock Universal reconfiguration of facet-connected modular robots by
  pivots: The {$O(1)$} musketeers.
\newblock {\em Algorithmica}, 83(5):1316--1351, 2021.
\newblock \href {https://doi.org/10.1007/s00453-020-00784-6}
  {\path{doi:10.1007/s00453-020-00784-6}}.

\bibitem{characterizing21}
Hugo~A. Akitaya, Erik~D. Demaine, Andrei Gonczi, Dylan~H. Hendrickson, Adam
  Hesterberg, Matias Korman, Oliver Korten, Jayson Lynch, Irene Parada, and
  Vera Sacrist\'{a}n.
\newblock Characterizing universal reconfigurability of modular pivoting
  robots.
\newblock In {\em 37th International Symposium on Computational Geometry (SoCG
  2021)}, volume 189 of {\em LIPIcs}, pages 10:1--10:20, 2021.
\newblock \href {https://doi.org/10.4230/LIPIcs.SoCG.2021.10}
  {\path{doi:10.4230/LIPIcs.SoCG.2021.10}}.

\bibitem{compactsquares22}
Hugo~A. Akitaya, Erik~D. Demaine, Matias Korman, Irina Kostitsyna, Irene
  Parada, Willem Sonke, Bettina Speckmann, Ryuhei Uehara, and Jules Wulms.
\newblock Compacting squares: Input-sensitive in-place reconfiguration of
  sliding squares.
\newblock In {\em 18th Scandinavian Symposium and Workshops on Algorithm Theory
  (SWAT 2022)}, volume 227 of {\em LIPIcs}, pages 4:1--4:19, 2022.
\newblock \href {https://doi.org/10.4230/LIPIcs.SWAT.2022.4}
  {\path{doi:10.4230/LIPIcs.SWAT.2022.4}}.

\bibitem{parallel3d26}
Hugo~A. Akitaya, Joseph Dorfer, Peter Kramer, Christian Rieck, Gabriel
  Shahrouzi, and Frederick Stock.
\newblock Sliding cubes in parallel.
\newblock In {\em 34th Annual European Symposium on Algorithms (ESA 2026)},
  volume 388 of {\em LIPIcs}, pages 26:1--26:18, 2026.
\newblock \href {https://doi.org/10.4230/LIPIcs.ESA.2026.26}
  {\path{doi:10.4230/LIPIcs.ESA.2026.26}}.

\bibitem{parallel2d25}
Hugo~A. Akitaya, S\'{a}ndor~P. Fekete, Peter Kramer, Saba Molaei, Christian
  Rieck, Frederick Stock, and Tobias Wallner.
\newblock Sliding squares in parallel.
\newblock In {\em 33rd Annual European Symposium on Algorithms (ESA 2025)},
  volume 351 of {\em LIPIcs}, pages 28:1--28:17, 2025.
\newblock \href {https://doi.org/10.4230/LIPIcs.ESA.2025.28}
  {\path{doi:10.4230/LIPIcs.ESA.2025.28}}.

\bibitem{inputsensitive25}
Hugo~A. Akitaya, Matias Korman, and Frederick Stock.
\newblock Input-sensitive reconfiguration of sliding cubes.
\newblock In {\em Proceedings of the 37th Canadian Conference on Computational
  Geometry (CCCG)}, pages 216--222, 2025.
\newblock Preprint: arXiv:2507.04170.
\newblock \href {https://doi.org/10.48550/arXiv.2507.04170}
  {\path{doi:10.48550/arXiv.2507.04170}}.

\bibitem{pivot3d23}
Hugo~A. Akitaya and Frederick Stock.
\newblock Reconfiguration of {3D} pivoting modular robots.
\newblock arXiv:2304.09990, 2023.
\newblock \href {https://doi.org/10.48550/arXiv.2304.09990}
  {\path{doi:10.48550/arXiv.2304.09990}}.

\bibitem{direct11}
Greg Aloupis, Sébastien Collette, Mirela Damian, Erik~D. Demaine, Robin
  Flatland, Stefan Langerman, Joseph O'Rourke, Val Pinciu, Suneeta Ramaswami,
  Vera Sacristán, and Stefanie Wuhrer.
\newblock Efficient constant-velocity reconfiguration of crystalline robots.
\newblock {\em Robotica}, 29(1):59--71, 2011.
\newblock \href {https://doi.org/10.1017/s026357471000072x}
  {\path{doi:10.1017/s026357471000072x}}.

\bibitem{comb09}
Greg Aloupis, Sébastien Collette, Mirela Damian, Erik~D. Demaine, Robin
  Flatland, Stefan Langerman, Joseph O'Rourke, Suneeta Ramaswami, Vera
  Sacristán, and Stefanie Wuhrer.
\newblock Linear reconfiguration of cube-style modular robots.
\newblock {\em Computational Geometry}, 42(6-7):652--663, 2009.
\newblock \href {https://doi.org/10.1016/j.comgeo.2008.11.003}
  {\path{doi:10.1016/j.comgeo.2008.11.003}}.

\bibitem{hierarchy08}
Greg Aloupis, Sébastien Collette, Erik~D. Demaine, Stefan Langerman, Vera
  Sacristán, and Stefanie Wuhrer.
\newblock Reconfiguration of cube-style modular robots using {$O(\log n)$}
  parallel moves.
\newblock In {\em Algorithms and Computation: 19th International Symposium
  (ISAAC)}, volume 5369 of {\em LNCS}, pages 342--353, 2008.
\newblock \href {https://doi.org/10.1007/978-3-540-92182-0_32}
  {\path{doi:10.1007/978-3-540-92182-0_32}}.

\bibitem{Bojanczyk21}
Miko{\l}aj Boja{\'n}czyk.
\newblock Separator logic and star-free expressions for graphs, 2021.
\newblock \href {https://arxiv.org/abs/2107.13953} {\path{arXiv:2107.13953}}.

\bibitem{BonnetGOSTT24}
{\'E}douard Bonnet, Ugo Giocanti, Patrice {Ossona de Mendez}, Pierre Simon,
  St{\'e}phan Thomass{\'e}, and Szymon Toru{\'n}czyk.
\newblock Twin-width {IV}: Ordered graphs and matrices.
\newblock {\em Journal of the {ACM}}, 71(3):21:1--21:45, 2024.
\newblock \href {https://doi.org/10.1145/3651151} {\path{doi:10.1145/3651151}}.

\bibitem{BonnetKTW22}
{\'E}douard Bonnet, Eun~Jung Kim, St{\'e}phan Thomass{\'e}, and R{\'e}mi
  Watrigant.
\newblock Twin-width {I}: Tractable {FO} model checking.
\newblock {\em Journal of the {ACM}}, 69(1):3:1--3:46, 2022.
\newblock \href {https://doi.org/10.1145/3486655} {\path{doi:10.1145/3486655}}.

\bibitem{BrijderT16}
Robert Brijder and Lorenzo Traldi.
\newblock Isotropic matroids {II}: Circle graphs.
\newblock {\em The Electronic Journal of Combinatorics}, 23(4):\#P4.2, 2016.
\newblock \href {https://doi.org/10.37236/5223} {\path{doi:10.37236/5223}}.

\bibitem{rotations24}
Matthew Connor, Othon Michail, and George Skretas.
\newblock All for one and one for all: An o(1)-musketeers universal
  transformation for rotating robots.
\newblock In {\em 3rd Symposium on Algorithmic Foundations of Dynamic Networks
  (SAND 2024)}, volume 292 of {\em LIPIcs}, pages 9:1--9:20, 2024.
\newblock \href {https://doi.org/10.4230/LIPIcs.SAND.2024.9}
  {\path{doi:10.4230/LIPIcs.SAND.2024.9}}.

\bibitem{atoms22}
Alexandre Cooper, Stephanie Maaz, Amer~E. Mouawad, and Naomi Nishimura.
\newblock Parameterized complexity of reconfiguration of atoms.
\newblock In {\em WALCOM: Algorithms and Computation, 16th International
  Conference and Workshops}, LNCS, pages 263--274, 2022.
\newblock \href {https://doi.org/10.1007/978-3-030-96731-4_22}
  {\path{doi:10.1007/978-3-030-96731-4_22}}.

\bibitem{Fraysseix81}
Hubert de~Fraysseix.
\newblock Local complementation and interlacement graphs.
\newblock {\em Discrete Mathematics}, 33(1):29--35, 1981.
\newblock \href {https://doi.org/10.1016/0012-365X(81)90255-7}
  {\path{doi:10.1016/0012-365X(81)90255-7}}.

\bibitem{energyrouting24}
Argyrios Deligkas, Eduard Eiben, Robert Ganian, Iyad Kanj, and M.~S. Ramanujan.
\newblock Parameterized algorithms for coordinated motion planning: Minimizing
  energy.
\newblock In {\em 51st International Colloquium on Automata, Languages, and
  Programming (ICALP 2024)}, volume 297 of {\em LIPIcs}, pages 53:1--53:18,
  2024.
\newblock \href {https://doi.org/10.4230/LIPIcs.ICALP.2024.53}
  {\path{doi:10.4230/LIPIcs.ICALP.2024.53}}.

\bibitem{swarm19}
Erik~D. Demaine, Sándor~P. Fekete, Phillip Keldenich, Henk Meijer, and
  Christian Scheffer.
\newblock Coordinated motion planning: Reconfiguring a swarm of labeled robots
  with bounded stretch.
\newblock {\em SIAM Journal on Computing}, 48(6):1727--1762, 2019.
\newblock \href {https://doi.org/10.1137/18M1194341}
  {\path{doi:10.1137/18M1194341}}.

\bibitem{Diestel05}
Reinhard Diestel.
\newblock {\em Graph Theory}, volume 173 of {\em Graduate Texts in
  Mathematics}.
\newblock Springer, 3rd edition, 2005.

\bibitem{pushing06}
Adrian Dumitrescu and János Pach.
\newblock Pushing squares around.
\newblock {\em Graphs and Combinatorics}, 22(1):37--50, 2006.
\newblock \href {https://doi.org/10.1007/s00373-005-0640-1}
  {\path{doi:10.1007/s00373-005-0640-1}}.

\bibitem{DvorakKT13}
Zden{\v e}k Dvo{\v r}{\'a}k, Daniel Kr{\'a}l', and Robin Thomas.
\newblock Testing first-order properties for subclasses of sparse graphs.
\newblock {\em Journal of the ACM}, 60(5):36:1--36:24, 2013.
\newblock \href {https://doi.org/10.1145/2499483} {\path{doi:10.1145/2499483}}.

\bibitem{connectedswarm23}
Sándor~P. Fekete, Phillip Keldenich, Ramin Kosfeld, Christian Rieck, and
  Christian Scheffer.
\newblock Connected coordinated motion planning with bounded stretch.
\newblock {\em Autonomous Agents and Multi-Agent Systems}, 37(2):43, 2023.
\newblock \href {https://doi.org/10.1007/s10458-023-09626-5}
  {\path{doi:10.1007/s10458-023-09626-5}}.

\bibitem{labeledswarm24}
Sándor~P. Fekete, Peter Kramer, Christian Rieck, Christian Scheffer, and Arne
  Schmidt.
\newblock Efficiently reconfiguring a connected swarm of labeled robots.
\newblock {\em Autonomous Agents and Multi-Agent Systems}, 38(2):39, 2024.
\newblock \href {https://doi.org/10.1007/s10458-024-09668-3}
  {\path{doi:10.1007/s10458-024-09668-3}}.

\bibitem{feshbachsung21}
Daniel Feshbach and Cynthia Sung.
\newblock Reconfiguring non-convex holes in pivoting modular cube robots.
\newblock {\em IEEE Robotics and Automation Letters}, 6(4):6701--6708, 2021.
\newblock \href {https://doi.org/10.1109/LRA.2021.3095030}
  {\path{doi:10.1109/LRA.2021.3095030}}.

\bibitem{comm25}
Foivos Fioravantes, Dušan Knop, Jan~Matyáš Křišťan, Nikolaos Melissinos,
  and Michal Opler.
\newblock Exact algorithms for multiagent path finding with communication
  constraints on tree-like structures.
\newblock {\em Proceedings of the AAAI Conference on Artificial Intelligence},
  39(22):23177--23185, 2025.
\newblock \href {https://doi.org/10.1609/aaai.v39i22.34483}
  {\path{doi:10.1609/aaai.v39i22.34483}}.

\bibitem{FrickG01}
Markus Frick and Martin Grohe.
\newblock Deciding first-order properties of locally tree-decomposable
  structures.
\newblock {\em Journal of the ACM}, 48(6):1184--1206, 2001.
\newblock \href {https://doi.org/10.1145/504794.504798}
  {\path{doi:10.1145/504794.504798}}.

\bibitem{GolovachST23}
Petr~A. Golovach, Giannos Stamoulis, and Dimitrios~M. Thilikos.
\newblock Model-checking for first-order logic with disjoint paths predicates
  in proper minor-closed graph classes.
\newblock In {\em Proceedings of the 2023 Annual ACM-SIAM Symposium on Discrete
  Algorithms (SODA~'23)}, pages 3684--3699. SIAM, 2023.
\newblock \href {https://doi.org/10.1137/1.9781611977554.ch141}
  {\path{doi:10.1137/1.9781611977554.ch141}}.

\bibitem{GroheKS17}
Martin Grohe, Stephan Kreutzer, and Sebastian Siebertz.
\newblock Deciding first-order properties of nowhere dense graphs.
\newblock {\em Journal of the ACM}, 64(3):17:1--17:32, 2017.
\newblock \href {https://doi.org/10.1145/3051095} {\path{doi:10.1145/3051095}}.

\bibitem{HopcroftT74}
John~E. Hopcroft and Robert~E. Tarjan.
\newblock Efficient planarity testing.
\newblock {\em Journal of the {ACM}}, 21(4):549--568, 1974.
\newblock \href {https://doi.org/10.1145/321850.321852}
  {\path{doi:10.1145/321850.321852}}.

\bibitem{KernFirbasSorge2026}
Christoph Kern, Alexander Firbas, and Manuel Sorge.
\newblock Algorithms and complexity of connectivity switching in graphs.
\newblock In {\em Proceedings of the 17th Latin American Symposium on
  Theoretical Informatics ({LATIN} 2026)}, Lecture Notes in Computer Science.
  Springer, 2026.
\newblock Accepted for publication, full version available on arXiv.
\newblock URL: \url{https://arxiv.org/abs/2611.32927}.

\bibitem{compactjournal25}
Irina Kostitsyna, Tim Ophelders, Irene Parada, Tom Peters, Willem Sonke, and
  Bettina Speckmann.
\newblock Optimal in-place compaction of sliding cubes.
\newblock {\em Journal of Computational Geometry}, 16(1):800--820, 2025.
\newblock \href {https://doi.org/10.20382/jocgv16i1a22}
  {\path{doi:10.20382/jocgv16i1a22}}.

\bibitem{KratschMMPS21}
Stefan Kratsch, Tom{\'a}{\v s} Masa{\v r}{\'i}k, Irene Muzi, Marcin Pilipczuk,
  and Manuel Sorge.
\newblock Optimal discretization is fixed-parameter tractable.
\newblock In {\em Proceedings of the 2021 ACM-SIAM Symposium on Discrete
  Algorithms (SODA~'21)}, pages 1702--1719. SIAM, 2021.
\newblock \href {https://doi.org/10.1137/1.9781611976465.103}
  {\path{doi:10.1137/1.9781611976465.103}}.

\bibitem{NaorSS95}
Moni Naor, Leonard~J. Schulman, and Aravind Srinivasan.
\newblock Splitters and near-optimal derandomization.
\newblock In {\em Proceedings of the 36th Annual Symposium on Foundations of
  Computer Science (FOCS~'95)}, pages 182--191. {IEEE} Computer Society, 1995.
\newblock \href {https://doi.org/10.1109/SFCS.1995.492475}
  {\path{doi:10.1109/SFCS.1995.492475}}.

\bibitem{hinges21}
Irene Parada, Vera Sacristán, and Rodrigo~I. Silveira.
\newblock A new meta-module design for efficient reconfiguration of modular
  robots.
\newblock {\em Autonomous Robots}, 45(4):457--472, 2021.
\newblock \href {https://doi.org/10.1007/s10514-021-09977-6}
  {\path{doi:10.1007/s10514-021-09977-6}}.

\bibitem{PilipczukSSTV22}
Micha{\l} Pilipczuk, Nicole Schirrmacher, Sebastian Siebertz, Szymon
  Toru{\'n}czyk, and Alexandre Vigny.
\newblock Algorithms and data structures for first-order logic with
  connectivity under vertex failures.
\newblock In {\em Proceedings of the 49th International Colloquium on Automata,
  Languages, and Programming (ICALP~'22)}, volume 229 of {\em LIPIcs}, pages
  102:1--102:18. Schloss Dagstuhl -- Leibniz-Zentrum f{\"u}r Informatik, 2022.
\newblock \href {https://doi.org/10.4230/LIPIcs.ICALP.2022.102}
  {\path{doi:10.4230/LIPIcs.ICALP.2022.102}}.

\bibitem{SchirrmacherSSTV24}
Nicole Schirrmacher, Sebastian Siebertz, Giannos Stamoulis, Dimitrios~M.
  Thilikos, and Alexandre Vigny.
\newblock Model checking disjoint-paths logic on topological-minor-free graph
  classes.
\newblock In {\em Proceedings of the 39th Annual ACM/IEEE Symposium on Logic in
  Computer Science (LICS~'24)}, pages 68:1--68:12. ACM, 2024.
\newblock \href {https://doi.org/10.1145/3661814.3662089}
  {\path{doi:10.1145/3661814.3662089}}.

\bibitem{SchirrmacherSV23}
Nicole Schirrmacher, Sebastian Siebertz, and Alexandre Vigny.
\newblock First-order logic with connectivity operators.
\newblock {\em ACM Transactions on Computational Logic}, 24(4):30:1--30:23,
  2023.
\newblock \href {https://doi.org/10.1145/3595922} {\path{doi:10.1145/3595922}}.

\bibitem{sung15}
Cynthia Sung, James Bern, John Romanishin, and Daniela Rus.
\newblock Reconfiguration planning for pivoting cube modular robots.
\newblock In {\em 2015 IEEE International Conference on Robotics and Automation
  (ICRA)}, pages 1933--1940, 2015.
\newblock \href {https://doi.org/10.1109/icra.2015.7139451}
  {\path{doi:10.1109/icra.2015.7139451}}.

\end{thebibliography}

\section*{AI statement} 
The ideas developed in \cref{sec:hardness,sec:reduction} did not involve AI.
The main proof ideas for \cref{thm:gcs-fpt} were developed by OpenAI GPT 5.6 Sol in autonomous goal-directed explorations. 
\cref{sec:hardness} was written and illustrated by ourselves without using AI.
The technical details of \cref{sec:reduction,sec:temporal-fpt,app:reduction,app:tgcs-fpt} were written in collaboration between the human authors and Anthropic Claude Fable~5.2.
All utilized AI-generated content was thoroughly checked and revised by us; we take full responsibility for all contents of the paper.

\newpage
\appendix
\section{Detailed Proof for Section~\ref{sec:hardness}}
\label{app:hardness}

\hardness*
\begin{proof}
We prove that \pSRR\ is W[1]-hard via a reduction from the \textsc{Multicolored Clique} problem. Given a graph $G=(V,E)$ and a vertex coloring $\phi_k: V \to [k]$, we must find a subset of vertices $C\subseteq V$ of size $k$, $|C|=k$, such that every pair of distinct vertices $v_1,v_2\in C$ has an edge between them, $(v_1,v_2)\in E$, and has different colors, $\phi_k(v_1)\neq\phi_k(v_2)$. We reduce the instance $(G,\phi_k)$ to an instance of \pSRR.

The reduced instance $(A, B, k')$ consists of initial and target  configurations $A$ and $B$, and we must determine whether it can be reconfigured in $k' = f(k)$ moves, for some computable function $f$. Since $A$ and $B$ are very similar in our construction, that is, most modules will be part of both $A$ and $B$, we will refer to only a single  configuration $I$ in our proof. We will clearly indicate which modules in $I$ are part of only the initial configuration and which are part of only the target configuration. We hence work towards an instance $(I, k')$. The main construction is visualized in Figure~\ref{fig:hardness-gadgets}: configuration~$I$ has a vertex selection gadget for each color~$c_1, \ldots, c_k$ and an edge verification gadget for each edge in the graph $G$ (grouped by multicolored clique edge $(c_i,c_j)$ for $1 \le i<j \le k$). Only the vertex selection gadgets (each) require a small change to go from start to final position: the position with the cross should not be occupied and the diagonally adjacent position with the circle should be occupied in the target configuration. Reconfiguring these modules locally, via 2 moves, disconnects the left side of the corresponding vertex selection gadget, which dangles from the top-left side of the gadget. In order to create a cycle that contains the module with the cross, the blocks with the target symbols need to be rearranged. This cycle and the crossbow gadget inside those target blocks are shown in more detail in Figure~\ref{fig:hardness-staircase}.

To create the cycle, the crossbow gadgets within the target blocks must reconfigure to connect adapters $a_1$ and $a_3$ within each target block involved in the cycle. Doing so will break the connection between $a_2$ and $a_4$, and as a result, the component connected to $a_4$ will be disconnected from the rest of the configuration. To prevent $a_4$ from disconnecting, we can do a single move in the corresponding edge verification gadget that $a_4$ connects to, see Figure~\ref{fig:hardness-3d} for the connections between vertex verification and edge verification gadgets. These trees connecting the gadgets are the only part of the construction that does not live in a single 2D plane. Therefore, we generally draw our construction in two dimensions, and consider mainly moves that keep modules inside this 2D plane. Towards the end of the proof we will argue in more detail how these 3D connections are built, and why moving modules in the third dimension is generally ineffective in this construction.

The argument for why \pSRR\ is at least as hard as \textsc{Multicolored Clique} goes as follows. Assume $I$ can be reconfigured with $k'$ moves. The minimum number of moves $\mathcal{M}$ to reconfigure the reduced instance $I$ should be achieved when the crossbow gadgets of only one vertex are reconfigured for each color in the vertex selection gadgets, and additionally when only few edge verification gadget moves are necessary to prevent disconnects. As such, the edge verification gadget moves should be used for both components that meet in each edge verification gadget. From such a sequence of moves, we can therefore read off the $k$ selected vertices, one for each color, and a minimum number of moves is achieved when those vertices induce a multicolored $k$-clique and reconfiguring exactly $k \choose 2$ edge verification gadgets suffices. In the other direction, if $G$ has a multicolored $k$-clique, then in the reduced instance $I$, the edge verification gadgets for the edges in that clique can be reconfigured. Afterwards, the crossbows for the vertices in that clique can be reconfigured without disconnecting the configuration. As there is one vertex for each color, this creates a cycle containing the crossed module in each vertex selection gadget, which can therefore be reconfigured to the final state, after which all other moves are undone by reversing all other reconfiguration steps. This should again lead to $\mathcal{M}$ moves.

What remains is proving what the minimum number~$\mathcal{M}$ of moves is for these reconfigurations, as we intend to set $k'=\mathcal{M} = f(k)$ for the reduced instance $I$. By the above argument, $(G,\phi_k)$ is a \textsc{yes}-instance iff $(I,k')$ is a \textsc{yes}-instance. Additionally, we must show that no other reconfiguration of~$I$ exists that uses fewer than $\mathcal{M}$ moves. We start by explaining how many moves the above reconfigurations take, and then argue why that number is minimal:

\begin{description}
    \item[Edge verification] requires $k(k+1)$ moves: we need to verify all edges of a $k$-clique, and for each we need two moves (one to connect and create a cycle, and one to undo).
    \item[Vertex selection] takes $k(2+2\mathcal{C})$ total moves, where $\mathcal{C}$ is how many moves we spend on reconfiguring a sequence of $k-1$ crossbow gadgets. There are $k$ colors, and for each color we reconfigure crossbows and then do two moves to get to the final configuration. The crossbow gadgets must be returned to their initial state, hence the factor two.
    \item[Crossbow] reconfiguration consists of deconstructing the staircases and constructing the bridge; see Figure~\ref{fig:hardness-staircase}. Constructing a bridge of length $2\ell$ costs $\frac{2\ell(2\ell+1)}{2}=\ell(2\ell+1)$ moves if the modules are at the (brown) base of the bridge. To obtain all these modules, we deconstruct two staircases of $\ell$ modules each. The number of moves to deconstruct a single staircase, that is, bringing each staircase module to the bridge base, can be expressed as the sequence $1+1+3+3+4+4+5+5+6+6+...$. If $\ell\geq4$ and $\ell$ is even, this sequence can be captured by the closed formula
\begin{equation}
    C(\ell) \coloneqq 2\left( \frac{(\ell/2+1)(\ell/2+2)}{2}-2 \right).
\end{equation}
An intended reconfiguration of a crossbow gadget deconstructs both staircases left and right of the base of the bridge, hence $2C(\ell)$ moves are used. Reconfiguring a crossbow gadget then takes $2(\ell(2\ell+1) + 2 C(\ell))$, with an additional factor two for undoing.
\end{description}

\subparagraph{The third dimension.} Note that the individual moves suggested for the edge verification and crossbow all stay in the $xy$-plane that the gadgets live in. For edge verification it is obvious that this is optimal, as at least one move per gadget is necessary. However, for the reconstruction of the crossbow gadgets, remember that we work in the sliding cubes model, and hence our moves may move modules in the $z$-direction as well. To consider any possible sequence of moves that is allowed in the sliding cube model, our proof will often consider one-dimensional distances as a lower bound for the number of moves. For example, for a module to reach a particular $y$-coordinate, we can use the distance between a modules location and that $y$-coordinate as a lower bound on the number of necessary moves. Regardless of whether that module moves to different $x$- and/or $z$- coordinates via convex transitions, this difference in $y$-coordinate lower bounds the number of necessary moves.

\subparagraph{Variable bridge lengths.} As we will soon address in more detail, each chain of $k-1$ crossbow will use particular bridge lengths that differ within the chain (but separate chains use the same lengths throughout the construction). Each bridge will have a length of the form $2\ell$, but $\ell$ will be instantiated by increasingly larger values $\ell_1 < \ell_2 < \ldots < \ell_{k-1}$: the bottommost gadget in a chain will have a bridge of length $2\ell_1$, the next gadget $2\ell_2$, and so on, resulting in a length of $2\ell_{k-1}$ for the topmost gadget in the chain. Given these numbers we define $\mathcal{C} \coloneqq \sum_{i=1}^{k-1} 2(\ell_i(2\ell_i+1) + 2 C(\ell_i))$. We claim that, if $(G,\phi_k)$ is a \textsc{yes}-instance, then
\begin{equation}
    \mathcal{M} = k(k+1) + k(2+2\mathcal{C}).
\end{equation}

The above numbers correspond to our intended reconfiguration that selects one vertex per color and such that the induced subgraph of this selection is a clique. As such, if we can prove that there is no reconfiguration that uses less than $\mathcal{M}$ moves, then we can set $k' = \mathcal{M}$ and $(I,k')$ will be equivalent to $(G,\phi_k)$. The remainder of the proof elaborates on how to define the bridge lengths in the crossbow gadgets to ensure that indeed $\mathcal{M}$ is the minimum number of moves for reconfiguring an instance $(I, k')$ corresponding to a \textsc{yes}-instance $(G,\phi_k)$.

\subparagraph{Gadget separation.} However, before we consider the exact bridge lengths, we address the fact that there are, in theory, many ways to cheat our gadgets. Notice that the adjacency graph of $I$ is almost tree, except for the loop at the bottom of each sequence of crossbow gadgets. Hence only leaves of the adjacency graph, and modules in those loops allow for non-breaking moves. These modules all reside inside that particular loop, or inside edge verification and crossbow gadgets. To cheat our intended reconfiguration, such leaves have to either directly move to a cell that is only in the target configuration or be moved elsewhere to create a new cycle that then allows other modules to perform non-breaking moves. To ensure that these modules cannot be moved from one gadget to another, we can increase the distances between gadgets to prevent most cheats. To that end, consider the following adaptation to $I$. Any module outside of a crossbow gadget that forms a degree-2 node in the adjacency graph can be replaced by a (straight) path of $\mathcal{M}$ modules. As such, if we take a cube of $\mathcal{M}\times\mathcal{M}\times\mathcal{M}$ grid cells and move it over our construction, this cube contains modules from at most one crossbow gadget, or one edge verification gadget, or a cell that is only in the target configuration. Even stronger, only a single module with degree at least three can be in this cube, as those modules are always separated by at least one degree-2 module. As such, any reconfiguration of $k'=\mathcal{M}$ moves cannot move modules to other gadgets or otherwise relevant parts of $I$, and only the creation of a loop containing the crossed module, which is only in the initial configuration, can lead to reconfiguration sequence that reaches the target configuration in $k'$ moves. This adaptation increases the size $I$ by a factor $O(\mathcal{M})=O(k')=f(k)$, which is allowed in a parameterized construction. For the remainder of the proof, we hence need to consider only ways in which a cycle can be created that contains the crossed module.

\subparagraph{Anti-cheat crossbow construction.} To ``cheat'' the intended reconfiguration of a sequence of crossbow gadgets, a different cycle can be created that involves the module with the cross in the vertex selection gadget; see Figure~\ref{fig:hardness-cheat}.
To do so, we connect $a_1$ to either $a_2$ or $a_4$. Regardless of whether we connect $a_1$ to $a_2$ or $a_4$, the edge verification gadget connected to $a_4$ of that crossbow still has to be reconfigured to ensure that the crossbow gadget does not disconnect from the rest of the configuration and a loop is created. Without loss of generality, assume we connect $a_1$ to $a_2$, and hence the $\ell$ modules in the staircase to $a_4$ can be reconfigured to connect $a_1$ and $a_2$. Such a cheating reconfiguration connecting $a_1$ and $a_2$ needs at least $3\ell$ modules to create such a connection, as the $L_\infty$ distance between $a_1$ and $a_2$ is $3\ell$. As such, besides the staircase to $a_2$ an additional $2\ell$ modules are necessary, to create the connection between $a_1$ and $a_2$.

\begin{figure}
    \centering
    \includegraphics[page=4]{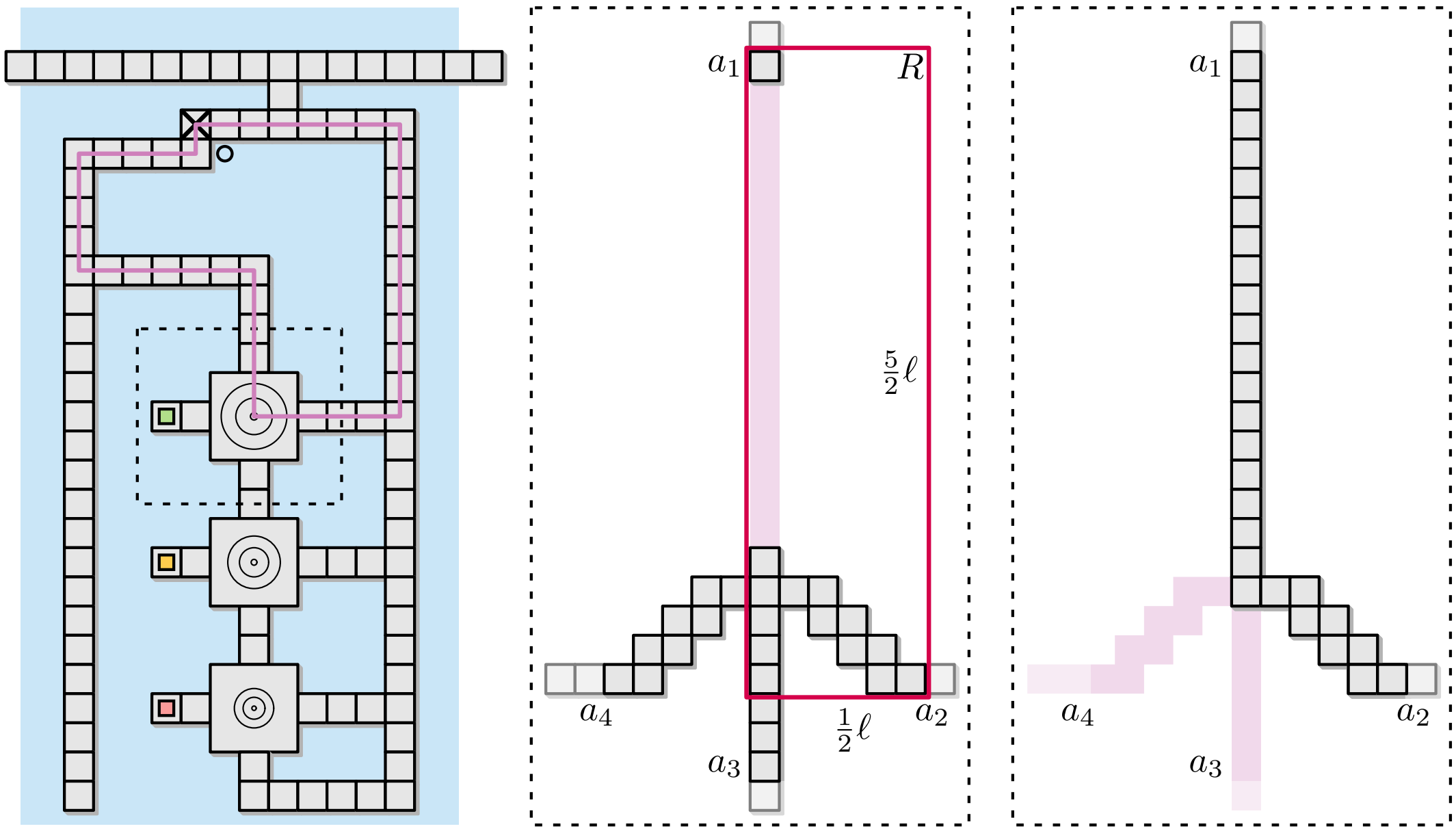}
    \caption{Cheating vertex selection: (left) a loop that does not require all crossbows in a sequence to be reconfigured, (middle) the (red) rectangle~$R$ within which we can build a connection between $a_1$ and $a_2$, (right) the outcome of the cheating reconfiguration.}
    \label{fig:hardness-cheat}
\end{figure}

We now argue where the connection between $a_1$ and $a_2$ will be located such that the fewest moves are necessary to reconfigure the initial crossbow gadget to have this connection. Consider the rectangle~$R$ with $a_1$ as its top-left corner and $a_2$ as the bottom-right corner, which has a vertical length of $5\ell/2$ and a horizontal width of $\ell/2$. Any connection going outside of~$R$ requires more than $3\ell$ modules and such a connection would cost more moves than a connection staying inside of $R$: all usable modules are either already inside $R$ or left/below $R$, because the modules past $a_2$ are intended to be part of the created cycle and cannot be used. As such, a connection outside $R$ would require modules to be obtained further away. 

Now consider any connection that does not follow the staircase at $a_2$ horizontally across the rectangle, and then goes straight up towards $a_1$. If the connection lies above the staircase, then both the total horizontal distance and the total vertical distance that the modules have to move to construct the bridge increases: the bridge robots have to move, and at least $3\ell/2$ robots have to move horizontally across as well. If the connection across lies below the staircase, then the total vertical distance that modules have to move increases: again the staircase modules have to move, and at least $\ell/2-2$ have to move vertically downward on top of the vertically upwards movement that is equivalent to when we keep this staircase intact. We conclude that the cheapest reconfiguration keeps the staircase to $a_2$ intact, and $2\ell$ modules are obtained left and below $R$, towards $a_3$ and $a_4$, to build the vertical connection from the bridge base to $a_1$.

\subparagraph{Obtaining additional modules.} To obtain the necessary $2\ell$ additional modules, we can deconstruct the staircase towards $a_4$, but then we still need an additional $\ell$ modules, and they can come from different places. For example, the modules that go vertically down from the base of the bridge towards $a_3$ in the crossbow gadget take increasingly more moves the further away from the base they are. If we take the modules for which the vertical distance is at most as far as as for the modules on the $\ell$ staircase modules, we get $\ell/2$ modules, whose moves to reach the bridge base sum up to
\begin{equation}
    V(\ell/2) \coloneqq \sum_{i=1}^{\ell/2} i = \frac{\ell/2(\ell/2+1)}{2} = \ell^2/8 + \ell/4.
\end{equation}
Notice that in a reconfiguration, the module furthest from the bridge has to move first: if any other module in the vertical stretch moves first, it locally disconnects the bottom part of the gadget resulting in extremely long detours for any further modules.

Furthermore, at the end of each staircase, we have a horizontal stretch of modules, which can also be used to cheat the crossbow gadget. These modules take $\ell/2$ moves to move over a staircase of $\ell$ modules, and reaching the staircase takes increasingly more moves the further away the module starts. Deconstructing this horizontal stretch can hence be expressed as
\begin{equation}
    H(\ell/2) \coloneqq \sum_{i=1}^{\ell/2} \ell/2 +1 + i-1 = \sum_{i=1}^{\ell/2} \ell/2 + \frac{\ell/2(\ell/2+1)}{2} = \ell^2/4 + \ell^2/8 + \ell/4 = 3\ell^2/8 + \ell/4.
\end{equation}
Notice that for the staircase modules, the number of moves to reach the bridge base is roughly equal to the vertical distance to the bridge base. Hence, deconstructing the $\ell$ staircase modules towards $a_4$ is cheaper than taking modules that are further than $\ell/2$ cells downwards towards $a_3$. Additionally, to cover any reconfiguration of these modules, we will consider the vertical distance they have to move as a lower bound on the number of moves that are necessary. As such the $\ell/2$ modules in the horizontal stretch past $a_4$ are now considered to be closer than any module that is further than $\ell/2$ cells downwards towards~$a_3$. With this we are now ready to prove a lower bound on the number of moves that are necessary for a cheating reconfiguration, which will help us define bridge lengths to prevent the cheating.

\subparagraph{Bounding bridge lengths.} For $\ell=\ell_1$ we want that $2 C(\ell_1) < C(\ell_1) + H(\ell_1/2) + V(\ell_1/2)$. Note that the $C(\ell_1)$ on the right cancels out one $C(\ell_1)$ on the left. Since we want to cover any possible reconfiguration, we use a lower bound on the number of moves used to reconfigure the $l$ modules that are not part of a staircase but otherwise closest to the bridge base. We observe that these are $l/2$ modules from the horizontal stretch past the staircase that will be reconfigured, and $l/2$ modules from the vertical stretch below the bridge base. To create the bridge, these modules must reach the $y$-coordinate of the bridge base, and hence we use the vertical distance to the base as a lower bound for the number of moves for each of these modules. This reduces $H(\ell_1/2)$ to $\sum_{i=1}^{\ell_1/2} \ell_1/2 = \ell_1^2/4$, and $H(\ell_1/2) + V(\ell_1/2)$ to $3\ell_1^2/8 + \ell_1/4$.

To pick a value for the length of $\ell_1$ we solve $C(\ell_1) < H(\ell_1/2) + V(\ell_1/2)$ for $\ell_1$. We find the roots of $C(\ell_1) = H(\ell_1/2) + V(\ell_1/2)$ and use the lower bounds for the right side.
\begin{align*}
     C(\ell_1) &= H(\ell_1/2) + V(\ell_1/2) \\
2\left( \frac{(\ell_1/2+1)(\ell_1/2+2)}{2}-2 \right) &= 3/8 \ell_1^2 + \ell_1/4 \\
2\ell_1^2/8 + 6\ell_1/4 - 2 &= 3/8 \ell_1^2 + \ell_1/4\\
\ell_1^2/8 - 5\ell_1/4 + 2 &= 0 \\
\ell_1 &= 5 \pm 3
\end{align*}
Thus, $C(\ell_1) < H(\ell_1/2) + V(\ell_1/2)$ holds when $\ell_1 < 2$ and $\ell_1 > 8$. Remember that our definition of $C(x)$ describes the number of moves for a staircase of even size at least four, and hence only $\ell_1 > 8$ leads to a valid solution; we can pick $\ell_1 = 10$.

For $\ell_2$ we need $2 C(\ell_1) + 2 C(\ell_2) < C(\ell_2) + H(\ell_2/2) + V(\ell_2/2)$. Again, the $C(\ell_2)$ on the right cancels out one $C(\ell_2)$ on the left, leaving the right side with $H(\ell_2/2) + V(\ell_2/2) = 3\ell_2^2/8 + \ell_2/4$. Using the vertical distance to the bridge base as a lower bound, we reduce $H(\ell_2/2)$ to $\sum_{i=1}^{\ell_2/2} \ell_2/2 = \ell_2^2/4$. We can then compute $2 C(\ell_1) + C(\ell_2)$ as follows.
\begin{align*}
    2 C(\ell_1) + C(\ell_2) &= 4\left( \frac{(\ell_1/2+1)(\ell_1/2+2)}{2}-2 \right) + 2\left( \frac{(\ell_2/2+1)(\ell_2/2+2)}{2}-2 \right)\\
    &= \ell_1^2/2 + 3\ell_1 + 4 - 8 + \ell_2^2/4 + 3\ell_2/2 + 2 - 4 \\
    &= 2\ell_2^2/8 + 6 \ell_2/4 +\ell_1^2/2 + 3\ell_1 - 6
\end{align*}

To find the increase in length of $\ell_2$, we solve $2 C(\ell_1) + C(\ell_2) < H(\ell_2/2) + V(\ell_2/2)$ with $\ell_1$ as a given constant; by our previous calculations we know that any constant $\ell_1 > 8$ works. To do so, we find the roots of $2 C(\ell_1) + C(\ell_2) = H(\ell_2/2) + V(\ell_2/2)$.
\begin{align*}
     2 C(\ell_1) + C(\ell_2) &= H(\ell_2/2) + V(\ell_2/2) \\
2\ell_2^2/8 + 6 \ell_2/4 +\ell_1^2/2 + 3\ell_1 - 6 &= 3/8 \ell_2^2 + \ell_2/4 \\
\ell_2^2/8 - 5\ell_2/4 - \ell_1^2/2 - 3\ell_1 + 6 &= 0 \\
\ell_2 &= 5 \pm \sqrt{4\ell_1^2 + 6\ell_1 - 23}
\end{align*}

Thus $2 C(\ell_1) + C(\ell_2) < H(\ell_2/2) + V(\ell_2/2)$ holds when $\ell_2 < 5 - \sqrt{4\ell_1^2 + 6\ell_1 - 23}$ or $\ell_2 > 5 + \sqrt{4\ell_1^2 + 6\ell_1 - 23}$. The former solution is negative for allowed values of $\ell_1$, but the latter is valid: with $\ell_1=10$ we can choose $l_2=26$. %

For subsequent values of $\ell_i$ we can see the following general pattern. Since we want all previous crossbow gadgets to be reconstructed instead of the cheat in crossbow gadget $i$, we can consider $\ell_1, \ldots, \ell_{i-1}$ to be constants and solve $C(\ell_i) + \sum_{j=1}^{i-1}2 C(\ell_j) < H(\ell_i/2) + V(\ell_i/2)$. We can repeat the above computations and discard the negative root, to arrive at
\begin{equation}
     \ell_i > 5 + \sqrt{\sum_{j=1}^{i-1} O(\ell_j^2)} = \Theta(2^{i/2}\ell_1) = \Theta(2^{i/2}).
\end{equation}
This shows that the bridges must grow exponentially in length to prevent the possibility to cheat the intended reconfiguration. The last bridge in a chain has a length of $2\ell_{k-1} = \Theta(2^{(k-1)/2})$. This is fine for our reduction though, since we are doing a parameterized reduction from $(G,\phi_k)$, which means $I$ may have size $f(k)\cdot n^{O(1)}$ for any computable function~$f$. Additionally, $\mathcal{M}$ is still dependent only on $k$ and hence can act as parameter $k'$ for $I$ in the reduced instance $(I, k')$.

This concludes the proof: we have shown that an instance $(G,\phi_k)$ of the \textsc{Multicolored Clique} problem, we can be reduced to an instance $(I,k')$ of the \pSRR\ problem via a parameterized reduction. The latter problem therefore is W[1]-hard.
\end{proof}

\section{Detailed Proofs for Section~\ref{sec:reduction}}
\label{app:reduction}

This section contains the reduction to \pBS\ (\cref{lem:ssr-to-bs}), the proof of \cref{lem:bs-to-tgcs}, and the proof of \cref{thm:ssr-fpt}.

\subsection{Details of the reduction to the blob-selection problem}
\label{app:blob-selection}

In this subsection we give a reduction from \pSSR\ to \pBS, which is defined in \cref{sec:blob-selection} (the corresponding formal definitions are below).
That is, we show that from an instance $(A, B, k)$ of \pSSR\ with $n$ modules we can compute in $2^{k^{O(k)}} \cdot n \log n$ time a family of $2^{k^{O(k)}} \cdot \log n$ instances of \pBS\ such that $(A, B, k)$ is a yes-instance if and only if at least one of the computed instances is.

We first show that each solution decomposes into at most $k$ blobs whose squares are pairwise disjoint (\cref{lem:cover,lem:database}).
We then show how to compute a small family of subsets of the database of all blobs such that the blobs in each subset have pairwise disjoint squares and the blobs of a solution are all contained in at least one of the subsets (\cref{lem:disjoint}).
Finally, we show that, when selecting blobs with pairwise disjoint squares, all moves are automatically feasible (\cref{lem:blob-local}), moves of different blobs that are scheduled for the same time step can be carried out one after the other (\cref{lem:serialize}), and the target configuration is reached as long as we select certain mandatory blobs (\cref{lem:target}).
Hence, in the resulting blob-selection problem it only remains to ensure that the moves maintain connectivity and that their number is at most~$k$.
Together, these results prove \cref{lem:ssr-to-bs}.

Throughout, let $(A, B, k)$ be an instance of \pSSR\ and let $n \coloneqq |A| = |B|$.

\subparagraph{Moves.}
We treat cells as pairs of integers.
For a cell $c = (x, y)$, let $N[c] \coloneqq \{x - 1, x, x + 1\} \times \{y - 1, y, y + 1\}$ denote the set consisting of~$c$ and the eight cells around it.
We represent a move by the pair $(u, v)$ of its \emph{origin}~$u$ and its \emph{target}~$v$, where $v \in N[u] \setminus \{u\}$; the move is a slide if $u$ and $v$ are adjacent and a convex transition otherwise.
\emph{Applying} $(u, v)$ to a configuration~$C$ with $u \in C$ and $v \notin C$ yields the configuration $(C \setminus \{u\}) \cup \{v\}$.
Recall that feasibility of a move does not require the involved configurations to be connected; below we thus also speak of feasibility in disconnected configurations.

The following is immediate from the definition of feasibility, since each cell whose occupancy is relevant for a slide or convex transition from $u$ to $v$ is contained in~$N[u]$.

\begin{observation}\label{obs:local}
  Let $(u, v)$ be a move and let $C, C'$ be two configurations such that $C \cap N[u] = C' \cap N[u]$.
  Then $(u, v)$ is feasible in~$C$ if and only if it is feasible in~$C'$.
\end{observation}

Furthermore, a module can only move along other modules:
For a feasible slide from $u$ to~$v$, one of the two modules along which the moving module slides is adjacent to~$u$ and the other one is adjacent to~$v$.
For a feasible convex transition from $u$ to~$v$, the module around which the moving module moves is adjacent to both $u$ and~$v$.
In both cases, these modules are located in $N[u]$.

\begin{observation}\label{obs:support}
  Let $(u, v)$ be a move that is feasible in a configuration~$C$.
  Then $(C \setminus \{u\}) \cap N[u]$ contains a module %
  that is adjacent to~$u$ and a module that is adjacent to~$v$.
\end{observation}

\subparagraph{Squares.}
We now show that the moves of a solution can be covered by few disjoint squares of small side-length.
A \emph{square} of \emph{side-length}~$w \in \mathbb{N}$, or \emph{$w$-square} for short, is a set of cells of the form $\{x, \ldots, x + w - 1\} \times \{y, \ldots, y + w - 1\}$ for two integers $x, y$.
Its \emph{interior} is $\{x + 1, \ldots, x + w - 2\} \times \{y + 1, \ldots, y + w - 2\}$.
Note that, if $c$ is in the interior of a square~$Q$, then $N[c] \subseteq Q$.

Now we can prove the covering lemma:

\begin{lemma}\label{lem:cover}
  Let $S$ be a sequence of at most $k$ moves.
  There is a set of at most $k$ pairwise disjoint $\sqlen$-squares such that for each move in~$S$ there is an $\sqlen$-square in the set that contains both the origin and the target of the move in its interior.
\end{lemma}
\begin{proof}
  Let $M$ be the set of origins and targets of the moves in~$S$; we have $|M| \leq 2k$.
  For $a, b \in \{0, \ldots, 5k - 1\}$ and $i, j \in \mathbb{Z}$ let $Q^{a, b}_{i, j} \coloneqq \{a + 5ki, \ldots, a + 5ki + 5k - 1\} \times \{b + 5kj, \ldots, b + 5kj + 5k - 1\}$.
  For fixed $a, b$, the $\sqlen$-squares $Q^{a, b}_{i, j}$, $i, j \in \mathbb{Z}$, partition the set of all cells.
  A cell $(x, y)$ is not in the interior of the square $Q^{a, b}_{i, j}$ containing it if and only if $x \bmod 5k \in \{a, (a - 1) \bmod 5k\}$ or $y \bmod 5k \in \{b, (b - 1) \bmod 5k\}$.
  Thus, for each cell in~$M$ there are at most two choices of~$a$ that put its first coordinate into the first or last column of its square.
  Since $2 \cdot |M| \leq 4k < 5k$, there is a choice of~$a$ such that this happens for no cell in~$M$.
  Analogously, there is a suitable choice for~$b$.
  Fix these choices; then each cell in~$M$ is in the interior of the square $Q^{a, b}_{i, j}$ that contains it.

  Now take the set of those squares $Q^{a, b}_{i, j}$ that contain a cell of~$M$.
  These squares are pairwise disjoint.
  Consider a move $(u, v)$ in~$S$ and let $Q$ be the square containing~$u$.
  Since $u$ is in the interior of~$Q$ we have $v \in N[u] \subseteq Q$ and, as shown above, $v$ is in the interior of~$Q$ as well.
  Thus, each move has its origin and target in the interior of the same square, and hence the number of squares we took is at most the number~$k$ of moves.
\end{proof}

\subparagraph{Blobs.}
We now formally introduce blobs.

A \emph{partial move sequence} is a sequence $\sigma = (\sigma_1, \ldots, \sigma_k)$ in which each entry is either a move or the symbol~$\square$; think of $\sigma_t$ as the move carried out at time step~$t$, if any.
Let $Q$ be a $\sqlen$-square and $\sigma$ a partial move sequence, and put $b = (Q, \sigma)$.
We define the configurations that result from carrying out $\sigma$ in isolation in~$Q$:
Let $C_0(b) \coloneqq A \cap Q$ and, for $t = 1, \ldots, k$, let $C_t(b) \coloneqq C_{t - 1}(b)$ if $\sigma_t = \square$ and otherwise let $C_t(b)$ result from applying $\sigma_t$ to $C_{t - 1}(b)$.
We say that $b$ is a \emph{blob} (for~$(A, B)$) if
\begin{compactenum}
\item for each $t$ with $\sigma_t = (u, v) \neq \square$ it holds that $u$ and $v$ are in the interior of~$Q$ and $(u, v)$ is feasible in $C_{t - 1}(b)$ (in particular, $C_t(b)$ is well defined), and
\item $C_k(b) = B \cap Q$, that is, after carrying out~$\sigma$ the situation in~$Q$ is as in the target configuration.
\end{compactenum}
Note that being a blob only depends on $A \cap Q$ and $B \cap Q$.
We call $Q$ the \emph{square} of the blob~$b$.
A blob is \emph{nonempty} if its partial move sequence contains at least one move.

The \emph{weight} of a blob is the number of moves in its partial move sequence and the weight of a set of blobs is the sum of the weights of its blobs.
For a set $\db^\star$ of blobs and $t \in \{1, \ldots, k\}$, let $M_t(\db^\star)$ denote the set of moves that occur at position~$t$ in the partial move sequence of some blob in~$\db^\star$.

\subparagraph{The database.}
The \emph{database}~$\db$ is the set of all nonempty blobs for~$(A, B)$.

\begin{lemma}\label{lem:database}
  The database~$\db$ contains $k^{O(k)} \cdot n$ blobs and can be computed in $k^{O(k)} \cdot n$ time.
  Moreover, if there is a reconfiguration sequence $S = (\mu_1, \ldots, \mu_j)$ from $A$ to~$B$ with $j \leq k$ moves, then there is a set $\db^\star \subseteq \db$ of at most $k$ blobs with pairwise disjoint squares such that $M_t(\db^\star) = \{\mu_t\}$ for each $t \in \{1, \ldots, j\}$ and $M_t(\db^\star) = \emptyset$ for each $t \in \{j + 1, \ldots, k\}$; in particular, exactly one blob in~$\db^\star$ has a move at position $t \leq j$.
\end{lemma}
\begin{proof}
  Let $(Q, \sigma)$ be a nonempty blob.
  The origin of the first move in~$\sigma$ is contained in $C_0((Q, \sigma)) = A \cap Q$.
  Thus $Q$ is one of the at most $25k^2 \cdot n$ $\sqlen$-squares that contain a module of~$A$.
  Since there are at most $200k^2$ moves with origin in~$Q$, there are at most $(200k^2 + 1)^k$ partial move sequences~$\sigma$ such that $(Q, \sigma)$ is a blob.
  The size bound follows.
  To compute~$\db$, we enumerate all pairs $(Q, \sigma)$ as above and check for each in $k^{O(1)}$ time whether it is a blob (here we use that we can check in constant time whether a cell is contained in~$A$ or in~$B$).

  For the second statement, let $A = C_0, C_1, \ldots, C_j = B$ be the configurations such that $C_t$ results from applying $\mu_t$ to $C_{t - 1}$ and put $C_t \coloneqq B$ for $t \in \{j + 1, \ldots, k\}$.
  Let $Q_1, \ldots, Q_r$ be the squares obtained from applying \cref{lem:cover} to~$S$, where we discard squares that contain no move.
  For each $i \in \{1, \ldots, r\}$ let $\sigma^i$ be the partial move sequence whose $t$-th entry is $\mu_t$ if $t \leq j$ and $\mu_t$ is contained in~$Q_i$, and $\square$ otherwise, and let $b_i \coloneqq (Q_i, \sigma^i)$.
  By \cref{lem:cover} each move is contained in exactly one of the pairwise disjoint squares $Q_1, \ldots, Q_r$, and thus for each $t \leq j$ exactly one of $\sigma^1, \ldots, \sigma^r$ has a move at position~$t$ and this move is~$\mu_t$.
  It remains to show that each $b_i$ is a blob; then $b_i \in \db$ and $\db^\star \coloneqq \{b_1, \ldots, b_r\}$ is as required.
  We show by induction on~$t$ that $C_t(b_i)$ is well defined and equals $C_t \cap Q_i$; this in particular gives $C_k(b_i) = C_k \cap Q_i = B \cap Q_i$ as required for a blob.
  The claim holds for $t = 0$.
  Let $t \geq 1$.
  If $\sigma^i_t = \square$, then either $t > j$ or both origin and target of $\mu_t$ are outside of~$Q_i$, giving $C_t \cap Q_i = C_{t - 1} \cap Q_i = C_{t - 1}(b_i) = C_t(b_i)$.
  Otherwise, $\sigma^i_t = \mu_t = (u, v)$ where $u$ and $v$ are in the interior of~$Q_i$ by \cref{lem:cover}.
  Since $S$ is a reconfiguration sequence, $\mu_t$ is feasible in~$C_{t - 1}$.
  Since $N[u] \subseteq Q_i$ and $C_{t - 1} \cap Q_i = C_{t - 1}(b_i)$, by \cref{obs:local} the move $\mu_t$ is feasible in~$C_{t - 1}(b_i)$.
  Applying $\mu_t$ to both configurations yields $C_t \cap Q_i = C_t(b_i)$.
\end{proof}

\subparagraph{Making the database disjoint.}
The squares of the blobs in~$\db$ overlap, whereas the squares of the blobs in $\db^\star$ from \cref{lem:database} are pairwise disjoint.
We now compute a small family of subsets of~$\db$, each consisting of blobs with pairwise disjoint squares, such that one of them contains~$\db^\star$.
The idea is to color the blobs in~$\db$ green and orange and to keep only those green blobs whose square is disjoint from the squares of all other green blobs.
The blobs in $\db^\star$ are all kept if they are green and each other blob whose square intersects one of their squares is orange.
Since the number of the latter blobs is bounded in terms of~$k$, instead of coloring randomly we can obtain suitable colorings from universal sets.

For two integers $m \geq q \geq 1$, an \emph{$(m, q)$-universal set} is a family~$\mathcal{U}$ of subsets of $\{1, \ldots, m\}$ such that for each $Y \subseteq \{1, \ldots, m\}$ with $|Y| = q$ and each $Z \subseteq Y$ there is a set $U \in \mathcal{U}$ with $U \cap Y = Z$.

\begin{lemma}[Naor, Schulman, and Srinivasan~\cite{NaorSS95}]\label{lem:universal}
  For any two integers $m \geq q \geq 1$, an $(m, q)$-universal set of size $2^q \cdot q^{O(\log q)} \cdot \log m$ can be computed in $2^q \cdot q^{O(\log q)} \cdot m \log m$ time.
\end{lemma}

For a set $U \subseteq \db$ of blobs (the green blobs), let $\db_U$ be the set of blobs in~$U$ whose square is disjoint from the squares of all other blobs in~$U$.

\begin{lemma}\label{lem:disjoint}
  In $2^{k^{O(k)}} \cdot n \log n$ time we can compute a family~$\mathcal{F}$ of $2^{k^{O(k)}} \cdot \log n$ subsets of~$\db$ such that
  \begin{compactenum}
  \item for each $\db' \in \mathcal{F}$ the squares of the blobs in $\db'$ are pairwise disjoint, and
  \item for each set $\db^\star \subseteq \db$ of at most $k$ blobs with pairwise disjoint squares there is a set $\db' \in \mathcal{F}$ with $\db^\star \subseteq \db'$.
  \end{compactenum}
\end{lemma}
\begin{proof}
  Recall from the proof of \cref{lem:database} that each $\sqlen$-square yields at most $(200k^2 + 1)^k$ blobs of~$\db$.
  Observe that each $\sqlen$-square intersects at most $(10k - 1)^2$ $\sqlen$-squares.
  Let $q \coloneqq k + k \cdot (10k - 1)^2 \cdot (200k^2 + 1)^k = k^{O(k)}$ and $m \coloneqq \max\{|\db|, q\}$, and identify the blobs in~$\db$ with pairwise distinct elements of $\{1, \ldots, m\}$.
  Compute an $(m, q)$-universal set~$\mathcal{U}$ using \cref{lem:universal} and put $\mathcal{F} \coloneqq \{\db_{U \cap \db} \mid U \in \mathcal{U}\}$.

  By \cref{lem:database} we have $m = k^{O(k)} \cdot n$ and thus $|\mathcal{F}| \leq |\mathcal{U}| = 2^{k^{O(k)}} \cdot \log n$, and computing~$\mathcal{U}$ takes $2^{k^{O(k)}} \cdot n \log n$ time.
  For each $U \in \mathcal{U}$ we can compute $\db_{U \cap \db}$ in $k^{O(k)} \cdot n$ time: after storing the blobs of $U \cap \db$ in a dictionary indexed by their squares, we can check for each of them in $k^{O(k)}$ time whether its square intersects the square of another blob in $U \cap \db$.
  This gives the claimed running time.

  The first property of~$\mathcal{F}$ holds by the definition of $\db_{U \cap \db}$.
  For the second property, let $X$ be the set of blobs in $\db \setminus \db^\star$ whose square intersects the square of some blob in~$\db^\star$.
  By the above observations, $|\db^\star \cup X| \leq q$.
  Let $Y$ be an arbitrary superset of $\db^\star \cup X$ in $\{1, \ldots, m\}$ of size exactly~$q$.
  Since $\mathcal{U}$ is universal, there is a set $U \in \mathcal{U}$ with $U \cap Y = \db^\star$.
  We claim $\db^\star \subseteq \db_{U \cap \db}$.
  Let $b \in \db^\star$; then $b \in U \cap \db$.
  Every blob~$b' \ne b$ in $U \cap \db$ is either contained in $\db^\star$, in which case its square is disjoint from that of~$b$ by assumption, or $b'$ is not in $\db^\star \cup X$ because $U \cap X = \emptyset$, in which case its square is disjoint from the one of~$b$ by the definition of~$X$.
\end{proof}
\begin{remark}
  We do not attempt to optimize the dependence of the running time on~$k$ here, because it will be dominated by the running time of the strong tools that we apply later on.
  Let us nevertheless mention that the doubly exponential dependence on~$k$ in \cref{lem:disjoint} can be improved to $k^{O(k^2)}$:
  The squares obtained in the proof of \cref{lem:cover} all stem from a common grid of squares.
  By trying all $25k^2$ possibilities for this grid we may thus restrict the database to blobs whose squares are in the grid; any two such squares are either equal or disjoint.
  It then remains to select one blob for each grid square.
  To this end, we may color the grid squares with $k$ colors using a perfect hash family, so that the at most $k$ squares of a solution receive pairwise distinct colors, and try for each color all possibilities for the partial move sequence of the blobs in squares of this color, where the moves are encoded relative to the position of the square.
\end{remark}

\subparagraph{Selecting blobs.}
We now consider what happens if we select an arbitrary set of blobs with pairwise disjoint squares and carry out their moves.
Note that two selected blobs may both have a move at the same position of their partial move sequences, making it a priori not possible to combine their sequences of moves.  
Excluding this would be straightforward by making the blob-selection problem use colored blobs, but this would further complicate the definitions of the problems we are working with.
Instead, we simply carry out all moves that are scheduled for the same time step simultaneously and later show in \cref{lem:serialize} that the simultaneous moves can be serialized again.
The crucial property of blobs with pairwise disjoint squares is that, regardless of which of them we select, the moves do not interfere with each other and are thus all feasible.
Moreover, the selected blobs do not alter anything outside of the interiors of their squares; this will later allow us to model each blob by a switch.

Let $\db^\star$ be a set of blobs with pairwise disjoint squares.
The configurations \emph{induced} by $\db^\star$ are the configurations $C_0, \ldots, C_k$ where $C_0 \coloneqq A$ and, for $t \in \{1, \ldots, k\}$, we put $C_t \coloneqq (C_{t - 1} \setminus U_t) \cup V_t$, where $U_t$ is the set of origins and $V_t$ the set of targets of the moves in~$M_t(\db^\star)$.
We say that $\db^\star$ is \emph{non-breaking} if $C_{t - 1} \setminus U_t$ is connected for each $t \in \{1, \ldots, k\}$, and \emph{breaking} otherwise.
That is, the configuration remains connected when we simultaneously lift all modules that move in time step~$t$.
Finally, a \emph{difference cell} is a cell in $(A \setminus B) \cup (B \setminus A)$.
A blob is an \emph{anchor blob} if its square contains a difference cell.

\begin{lemma}\label{lem:blob-local}
  Let $\db^\star$ be a set of blobs for~$(A, B)$ with pairwise disjoint squares and let $C_0, \ldots, C_k$ be the configurations induced by~$\db^\star$.
  For each $t \in \{0, \ldots, k\}$,
  \begin{compactenum}
  \item\label{it:inside} $C_t \cap Q = C_t(b)$ for each blob $b = (Q, \sigma) \in \db^\star$,
  \item\label{it:outside} $C_t$ and $A$ contain the same cells %
  among those that are not in the interior of the square of a blob in~$\db^\star$, and
  \item\label{it:feasible} if $t \geq 1$, then each move in $M_t(\db^\star)$ is feasible in $C_{t - 1}$.
  \end{compactenum}
\end{lemma}
\begin{proof}
  We use induction on~$t$.
  For $t = 0$, \cref{it:inside,it:outside} hold by definition.
  Let $t \geq 1$ and assume that \cref{it:inside,it:outside} hold for $t - 1$.
  Let $(u, v) \in M_t(\db^\star)$ and let $b = (Q, \sigma) \in \db^\star$ be a blob with $\sigma_t = (u, v)$.
  Since $b$ is a blob, $u$ and $v$ are in the interior of~$Q$ and $(u, v)$ is feasible in $C_{t - 1}(b)$.
  By \cref{it:inside} for $t - 1$ we have $C_{t - 1}(b) = C_{t - 1} \cap Q$ and, since $N[u] \subseteq Q$, by \cref{obs:local} the move $(u, v)$ is feasible in~$C_{t - 1}$, showing \cref{it:feasible}.

  Since the squares of the blobs in $\db^\star$ are pairwise disjoint, for each blob $b = (Q, \sigma) \in \db^\star$ the only move in $M_t(\db^\star)$ whose origin or target is in~$Q$ is~$\sigma_t$, if $\sigma_t \neq \square$.
  Thus, $C_t \cap Q$ results from applying $\sigma_t$ to $C_{t - 1} \cap Q = C_{t - 1}(b)$ if $\sigma_t \neq \square$, and $C_t \cap Q = C_{t - 1} \cap Q$ otherwise.
  In both cases $C_t \cap Q = C_t(b)$, showing \cref{it:inside}.
  Finally, $C_t$ and $C_{t - 1}$ differ only in origins and targets of moves in $M_t(\db^\star)$, which are in the interiors of the squares of the blobs in~$\db^\star$.
  This gives \cref{it:outside}.
\end{proof}

It remains to take care of connectivity.
Let again $\db^\star$ be a set of blobs with pairwise disjoint squares, let $C_0, \ldots, C_k$ be the induced configurations, and let $U_t$ and~$V_t$ be the sets of origins and targets of the moves in~$M_t(\db^\star)$, respectively.
Note that the definition of non-breaking sets does not explicitly require the configuration to be connected after the modules that move in time step~$t$ are put down again; this follows automatically:
By \cref{it:feasible} of \cref{lem:blob-local} and \cref{obs:support}, the target of each move $(u, v) \in M_t(\db^\star)$ is adjacent to a module in $N[u] \setminus \{u\}$; this module does not move in time step~$t$, because $N[u]$ is contained in the square of the blob of $(u, v)$ and the squares are pairwise disjoint.
Thus, the target is adjacent to a cell in $C_{t - 1} \setminus U_t$, and $C_t = (C_{t - 1} \setminus U_t) \cup V_t$ is connected if $C_{t - 1} \setminus U_t$ is connected.
Hence, if at most one module moves in each time step, then, since $A$ is connected, $\db^\star$ is non-breaking if and only if each of its moves is non-breaking in the configuration in which it is carried out.
The next lemma shows that we may indeed treat moves that are scheduled for the same time step as simultaneous: they can be carried out one after the other in an arbitrary order.

\begin{lemma}\label{lem:serialize}
  Let $\db^\star$ be a non-breaking set of blobs for~$(A, B)$ with pairwise disjoint squares, let $j$ be its weight, and let $C_k$ be the last configuration induced by~$\db^\star$.
  Then there is a reconfiguration sequence from $A$ to~$C_k$ with exactly $j$ moves.
\end{lemma}
\begin{proof}
  Let $C_0, \ldots, C_k$ be the configurations induced by~$\db^\star$.
  It suffices to show that for each $t \in \{1, \ldots, k\}$ with $M_t(\db^\star) \neq \emptyset$ there is a reconfiguration sequence from $C_{t - 1}$ to~$C_t$ that consists of the moves in $M_t(\db^\star)$; concatenating these sequences for increasing~$t$ then yields the required reconfiguration sequence, because the weight of~$\db^\star$ equals $\sum_{t = 1}^{k} |M_t(\db^\star)|$.
  Here we use that the moves at position~$t$ of two distinct blobs in~$\db^\star$ are distinct, since they are contained in disjoint squares.

  Fix $t$ and let $(u_1, v_1), \ldots, (u_r, v_r)$ be the moves in $M_t(\db^\star)$ in an arbitrary order.
  Recall that these moves are contained in the interiors of pairwise distinct squares of blobs in~$\db^\star$; let $Q_i$ be the one containing $u_i$ and~$v_i$.
  Let $X \coloneqq C_{t - 1} \setminus \{u_1, \ldots, u_r\}$ and, for $i \in \{0, \ldots, r\}$, let $D_i \coloneqq X \cup \{v_1, \ldots, v_i\} \cup \{u_{i + 1}, \ldots, u_r\}$.
  Then $D_0 = C_{t - 1}$, $D_r = C_t$, and $D_i$ results from applying $(u_i, v_i)$ to $D_{i - 1}$.
  We claim that for each $i \in \{1, \ldots, r\}$ the move $(u_i, v_i)$ is non-breaking in~$D_{i - 1}$, that is, it is feasible in $D_{i - 1}$ and both $D_{i - 1} \setminus \{u_i\}$ and $D_i$ are connected.

  For feasibility, observe that $D_{i - 1}$ and $C_{t - 1}$ differ only in cells outside of~$Q_i$ and thus $D_{i - 1} \cap N[u_i] = C_{t - 1} \cap N[u_i]$.
  Since $(u_i, v_i)$ is feasible in $C_{t - 1}$ by \cref{it:feasible} of \cref{lem:blob-local}, it is feasible in $D_{i - 1}$ by \cref{obs:local}.

  For connectivity, observe that both $D_{i - 1} \setminus \{u_i\}$ and $D_i$ consist of~$X$ and some of the cells $u_1, \ldots, u_r, v_1, \ldots, v_r$.
  Since $\db^\star$ is non-breaking, $X = C_{t - 1} \setminus U_t$ is connected, where $U_t = \{u_1, \ldots, u_r\}$.
  Moreover, each of $u_1, \ldots, u_r, v_1, \ldots, v_r$ is adjacent to a cell in~$X$: by \cref{obs:support}, $u_i$ and~$v_i$ are adjacent to modules in $(C_{t - 1} \setminus \{u_i\}) \cap N[u_i]$, and these are in~$X$ because $N[u_i] \subseteq Q_i$ contains no other origin $u_{i'}$.
  Thus, both $D_{i - 1} \setminus \{u_i\}$ and~$D_i$ are connected.
\end{proof}

\subparagraph{Reaching the target configuration.}
We now show that reaching~$B$ can be ensured in advance.
Since the situation within the square of each blob ends up as in~$B$ by the definition of blobs, we only need that the selected squares cover all cells in which $A$ and $B$ differ, that is, all difference cells.

\begin{lemma}\label{lem:target}
  Let $\db'$ be a set of blobs for~$(A, B)$ with pairwise disjoint squares, let $\db^\star \subseteq \db'$, and let $C_k$ be the last configuration induced by~$\db^\star$.
  The following are equivalent.
  \begin{compactenum}
  \item\label{it:target} $C_k = B$.
  \item\label{it:covered} Each difference cell is contained in the square of a blob in~$\db^\star$.
  \item\label{it:anchors} Each difference cell is contained in the square of a blob in~$\db'$, and $\db^\star$ contains each anchor blob in~$\db'$.
  \end{compactenum}
\end{lemma}
\begin{proof}
  For each blob $b = (Q, \sigma) \in \db^\star$ we have $C_k \cap Q = C_k(b) = B \cap Q$ by \cref{it:inside} of \cref{lem:blob-local} and the definition of blobs.
  For each cell~$c$ that is in no square of a blob in~$\db^\star$ we have $c \in C_k$ if and only if $c \in A$ by \cref{it:outside} of \cref{lem:blob-local}.
  Thus, $C_k = B$ if and only if $A$ and $B$ coincide outside of the squares of the blobs in~$\db^\star$, that is, \cref{it:target,it:covered} are equivalent.

  Assume that \cref{it:covered} holds.
  The first part of \cref{it:anchors} is then clear.
  For the second part, let $b' \in \db'$ be an anchor blob and let $c$ be a difference cell in its square.
  By \cref{it:covered}, $c$ is contained in the square of a blob $b \in \db^\star$.
  Since the squares of the blobs in~$\db'$ are pairwise disjoint, $b' = b \in \db^\star$.
  Conversely, assume that \cref{it:anchors} holds and let $c$ be a difference cell.
  Then $c$ is contained in the square of a blob $b \in \db'$, which is thus an anchor blob and hence contained in~$\db^\star$.
\end{proof}

\subparagraph{Combining the lemmas.}
We now combine the above lemmas into the reduction announced at the beginning of this subsection.

\begin{lemma}\label{lem:ssr-to-bs}
  There is an algorithm that, given two configurations $A, B$ with $|A| = |B| = n$ and an integer~$k$, computes in $2^{k^{O(k)}} \cdot n \log n$ time a family~$\mathcal{F}$ of $2^{k^{O(k)}} \cdot \log n$ sets~$\db'$, each of which forms an instance $(A, B, k, \db')$ of \pBS, such that the following holds:
  There is a reconfiguration sequence from $A$ to~$B$ with at most $k$ moves if and only if there is a set $\db' \in \mathcal{F}$ such that $(A, B, k, \db')$ is a yes-instance of \pBS.
\end{lemma}
\begin{proof}
  If there are more than $2k$ difference cells, then there is no reconfiguration sequence from $A$ to~$B$ with at most $k$ moves, since each move changes the occupancy of exactly two cells; in this case the algorithm outputs $\mathcal{F} = \emptyset$.
  Otherwise, the algorithm computes the database~$\db$ (\cref{lem:database}) and then the family from \cref{lem:disjoint}.
  From this family it removes each set~$\db'$ for which some difference cell is not contained in the square of a blob in~$\db'$, obtaining~$\mathcal{F}$.
  For each set~$\db'$ this can be checked in $k^{O(1)}$ time after storing the blobs of~$\db'$ in a dictionary indexed by their squares, because there are at most $2k$ difference cells and each cell is contained in $25k^2$ $\sqlen$-squares.

  Let $\db' \in \mathcal{F}$ such that $(A, B, k, \db')$ is a yes-instance of \pBS, witnessed by $\db^\star \subseteq \db'$.
  By \cref{lem:serialize} there is a reconfiguration sequence with at most $k$ moves from $A$ to the last configuration induced by~$\db^\star$.
  By \cref{lem:target}, this configuration is~$B$.

  Conversely, let $S = (\mu_1, \ldots, \mu_j)$ be a reconfiguration sequence from $A$ to~$B$ with $j \leq k$ moves.
  By \cref{lem:database} there is a set $\db^\star \subseteq \db$ of at most $k$ blobs with pairwise disjoint squares such that $M_t(\db^\star) = \{\mu_t\}$ for $t \leq j$ and $M_t(\db^\star) = \emptyset$ for $t > j$.
  Hence, $\db^\star$ has weight~$j \leq k$, the configurations induced by~$\db^\star$ are the ones obtained by successively applying the moves of~$S$ to~$A$, and $\db^\star$ is non-breaking:
  For $t \leq j$, the set $C_{t - 1} \setminus U_t$ arises from~$C_{t - 1}$ by removing the origin of~$\mu_t$ and is thus connected because $\mu_t$ is non-breaking, and for $t > j$ we have $U_t = \emptyset$ and $C_{t - 1} = B$, which is connected.
  In particular, the last configuration induced by~$\db^\star$ is~$B$.
  By \cref{lem:disjoint} there is a set~$\db'$ in the family computed by the algorithm with $\db^\star \subseteq \db'$.
  Thus, by \cref{lem:target}, each difference cell is contained in the square of a blob in~$\db'$, that is, $\db' \in \mathcal{F}$, and $\db^\star$ contains each anchor blob in~$\db'$.
  Hence, $\db^\star$ witnesses that $(A, B, k, \db')$ is a yes-instance.
\end{proof}

\subsection{Details of the reduction to temporal graph switching}
\label{app:temporal-switching}

We now construct the instance $(H, p)$ of \pTGCS\ in \cref{lem:bs-to-tgcs} from an instance of \pBS, following the outline in \cref{sec:temporal-switching}, and prove \cref{lem:bs-to-tgcs}.
We first make the ingredients of the outline precise: the adjacency relation of a set of cells, the forests that attach the empty cells of a square to the modules in it without merging connected components of modules, and the situation in the square of a blob while the module that moves in a time step is lifted.
The construction then follows the outline.

Let $(A, B, k, \db')$ be an instance of \pBS\ and let $n \coloneqq |A| = |B|$.
Recall that the initial configuration~$A$ is connected.
For a set~$W$ of cells, let $G_W$ denote the graph with vertex set~$W$ in which two cells are joined by an edge if and only if they are adjacent in the underlying square grid.
Thus, a configuration~$W$ is connected if and only if $G_W$ is connected, and for a square~$Q$ the graph~$G_Q$ is a grid graph.
For a square~$Q$ and a nonempty set $W \subseteq Q$, which will be the set of cells of~$Q$ that are occupied at some time step, let $F_Q(W) \subseteq E(G_Q)$ be a set of edges such that $(Q, F_Q(W))$ is a forest %
in which each tree contains exactly one cell of~$W$; for example, we may take the edges of a breadth-first-search forest of~$G_Q$ that is started simultaneously from all cells of~$W$. %
In particular, no edge in~$F_Q(W)$ has both endpoints in~$W$.
We put $E_Q(W) \coloneqq E(G_W) \cup F_Q(W)$.
Intuitively, $E_Q(W)$ consists of the adjacencies between the modules in~$W$ together with pendant trees that attach the empty cells of~$Q$ to these modules.

For a blob $b = (Q, \sigma)$ and $t \in \{1, \ldots, k\}$, let $L_t(b) \coloneqq C_{t - 1}(b) \setminus \{u\}$ if $\sigma_t = (u, v)$ and let $L_t(b) \coloneqq C_{t - 1}(b)$ if $\sigma_t = \square$; this is the situation in~$Q$ during time step~$t$ while the moving module, if any, is lifted.
If $b$ is nonempty, then the sets $A \cap Q$ and $L_t(b)$ are nonempty for each~$t$:
The origin of the first move in~$\sigma$ is contained in $C_0(b) = A \cap Q$, and the moves in~$\sigma$ do not change the number of modules in~$Q$, so all sets $C_t(b)$ are nonempty.
Moreover, if $\sigma_t = (u, v)$, then $L_t(b) = C_{t - 1}(b) \setminus \{u\}$ contains a cell that is adjacent to~$u$ by \cref{obs:support}.

We now construct the temporal switch graph $H = (V, \switches)$ with lifetime $\tau \coloneqq k + 1$.
Time step~$1$ is the dummy time step mentioned in the outline.
For $t \in \{1, \ldots, k\}$, time step~$t + 1$ of the switch graph represents time step~$t$ of the blobs while the moving modules are lifted.
For each blob $b = (Q, \sigma) \in \db'$, fix an arbitrary cell $c_b \in Q$ and let $m_b$ be the weight of~$b$; we have $1 \leq m_b \leq k$ because $b$ is nonempty and $\sigma$ has length~$k$.
The vertex set~$V$ consists of
\begin{compactitem}
\item the cells in~$A$,
\item the cells in the squares of the blobs in~$\db'$,
\item for each blob $b \in \db'$, new vertices $x^b_1, \ldots, x^b_{m_b - 1}$, and
\item for each anchor blob $b \in \db'$, a new vertex~$y_b$.
\end{compactitem}
To introduce the paths that model the blobs' weights, for each blob $b \in \db'$, let $x^b_0 \coloneqq c_b$ and let $e^b_i \coloneqq \{x^b_{i - 1}, x^b_i\}$ for $i \in \{1, \ldots, m_b - 1\}$; that is, the edges $e^b_1, \ldots, e^b_{m_b - 1}$ form a path that starts in~$c_b$.
Moreover, let $Y_b \coloneqq \{\{c_b, y_b\}\}$ if $b$ is an anchor blob and $Y_b \coloneqq \emptyset$ otherwise.
The set~\switches\ consists of the following switches.
\begin{compactitem}
\item For all cells $c, c' \in A$ that are adjacent and that are both not in the interior of the square of a blob in~$\db'$, a static switch with edge~$\{c, c'\}$.
\item For each blob $b = (Q, \sigma) \in \db'$, a \emph{blob switch}~$s_b$ with
  \begin{align*}
    \off(s_b) &\coloneqq E_Q(A \cap Q) \cup \{e^b_1, \ldots, e^b_{m_b - 1}\}, \\
    \on_1(s_b) &\coloneqq E(G_Q) \cup Y_b, \text{ and} \\
    \on_{t + 1}(s_b) &\coloneqq E_Q(L_t(b)) \cup Y_b \quad\text{for } t \in \{1, \ldots, k\}.
  \end{align*}
\item For each blob $b \in \db'$ and each $i \in \{1, \ldots, m_b - 1\}$, a \emph{weight switch}~$r^b_i$ with $\off(r^b_i) \coloneqq \emptyset$ and $\on_j(r^b_i) \coloneqq \{e^b_i\}$ for each $j \in \{1, \ldots, \tau\}$.
\end{compactitem}
Finally, we put $p \coloneqq k$.

The roles of the parts of this construction are as follows.
The static switches provide the adjacencies between modules that never move.
If a blob switch $s_b$ is turned off, it provides the adjacencies within the square of~$b$ in the initial configuration; if it is turned on, it provides at time step $t + 1$ the adjacencies within the square of~$b$ while $\sigma_t$ is carried out, that is, with the moving module lifted.
At the dummy time step~$1$, a blob switch that is turned on provides all edges of the grid graph of its square; this makes each blob switch connected.
The vertex~$y_b$ of an anchor blob~$b$ is isolated unless $s_b$ is turned on, which forces us to turn on~$s_b$.
The path through $x^b_1, \ldots, x^b_{m_b - 1}$ is provided by~$s_b$ if $s_b$ is turned off; if $s_b$ is turned on, then all $m_b - 1$ weight switches of~$b$ need to be turned on as well.
Thus, selecting~$b$ costs $m_b$ switches, which translates the bound $k$ on the weight in \pBS\ into the bound $p$ on the number of switches in \pTGCS.
We now show that the construction is correct and that it satisfies the conditions of \cref{thm:tgcs-fpt}; that is, we prove \cref{lem:bs-to-tgcs}, which we restate here, where $(H, p)$ is the instance defined above.

\lembstotgcs*
\begin{proof}
  \emph{Running time.}
  For each blob $b \in \db'$ we can compute the sets $C_{t - 1}(b)$ and $L_t(b)$ for $t \in \{1, \ldots, k\}$, the corresponding sets $E_Q(\cdot)$, and thus the switches $s_b$ and $r^b_1, \ldots, r^b_{m_b - 1}$ in $k^{O(1)}$ time; here, we check whether $b$ is an anchor blob by testing for each of the $25k^2$ cells in its square whether it is contained in~$A$ and whether it is contained in~$B$.
  To compute the static switches, we store the blobs of~$\db'$ in a dictionary indexed by their squares.
  Then, for each cell of~$A$ we can check in $k^{O(1)}$ time whether it is in the interior of the square of a blob in~$\db'$, because each cell is contained in $25k^2$ $\sqlen$-squares.

  \emph{\Cref{it:tgcs-params}.}
  We have $|V| \leq n + (25k^2 + k) \cdot |\db'|$ because each square contains $25k^2$ cells and because for each blob $b \in \db'$ we add at most $m_b - 1 + 1 \leq k$ new vertices.
  Each edge of the footprint that is not incident to a new vertex~$x^b_i$ or~$y_b$ joins two adjacent cells: for static switches this holds by definition, and for blob switches it holds because $E_Q(W) \subseteq E(G_Q)$ for each nonempty $W \subseteq Q$.
  Hence, after merging parallel edges, the footprint arises from a subgraph of the infinite grid graph, which is planar and has maximum degree~$4$, by attaching for each blob $b \in \db'$ a path and possibly a further pendant vertex to~$c_b$.
  This preserves planarity, and a multigraph is planar if and only if it is planar after merging parallel edges.
  For the maximum degree we need to take the multiplicities into account.
  Each edge between two adjacent cells is contained in at most one static switch and, since the squares of the blobs in~$\db'$ are pairwise disjoint, in at most one blob switch; thus, it occurs at most twice in the footprint and each cell is incident to at most $2 \cdot 4 = 8$ such edges.
  Each edge~$e^b_i$ is contained in exactly two switches, namely $s_b$ and~$r^b_i$, and the edge in~$Y_b$ is contained only in~$s_b$.
  Since the cells $c_b$ are pairwise distinct, each cell is thus incident to at most three further edges, namely the two copies of~$e^b_1$ and the edge in~$Y_b$, and each new vertex is incident to at most four edges.
  Thus, the maximum degree of the footprint is at most~$11$.

  Static switches and weight switches consist of a single edge and are thus connected and have size~$1$.
  Consider the blob switch~$s_b$ of a blob $b = (Q, \sigma) \in \db'$.
  The edges in $\on_1(s_b) \supseteq E(G_Q)$ form a connected graph that contains all cells of~$Q$, and every other edge of~$s_b$ either has both endpoints in~$Q$ or is one of the edges $e^b_1, \ldots, e^b_{m_b - 1}$ and~$\{c_b, y_b\}$, which form a tree together with~$c_b \in Q$.
  Thus, $s_b$ is connected.
  Each edge of~$s_b$ is contained in $E(G_Q) \cup \{e^b_1, \ldots, e^b_{m_b - 1}\} \cup Y_b$ and thus the size of~$s_b$ is at most $|E(G_Q)| + (m_b - 1) + 1 \leq 2 \cdot 5k \cdot (5k - 1) + k \leq 50k^2$; here, $2 \cdot 5k \cdot (5k - 1)$ is the number of edges of a $5k \times 5k$ grid graph.

  \emph{\Cref{it:tgcs-equiv}.}
  Recall that a set $\onset \subseteq \switches$ of switches that are turned on realizes a graph~$H^t_\onset$ at each time step $t \in \{1, \ldots, k + 1\}$.
  The core of the proof is \cref{claim:realized} below, which relates the connectivity of these graphs to the connectivity of the configurations induced by the set of blobs whose blob switches are in~\onset.
  The claim needs \onset\ to be compatible with the anchor vertices~$y_b$ and with the weight switches~$r^b_i$, in the following sense.
  We say that a set $\onset \subseteq \switches$ \emph{respects the gadgets} if
  \begin{inparaenum}[(i)]
  \item $s_b \in \onset$ for each anchor blob $b \in \db'$ and
  \item $r^b_1, \ldots, r^b_{m_b - 1} \in \onset$ for each blob $b \in \db'$ with $s_b \in \onset$.
  \end{inparaenum}
  For a set $\onset \subseteq \switches$ let $\db_{\onset} \coloneqq \{b \in \db' \mid s_b \in \onset\}$ denote the set of blobs whose blob switch is turned on.

  \begin{claim}\label{claim:realized}
    Let $\onset \subseteq \switches$ respect the gadgets, let $C_0, \ldots, C_k$ be the configurations induced by~$\db_\onset$, and for $t \in \{1, \ldots, k\}$ let $U_t$ be the set of origins of the moves in~$M_t(\db_\onset)$.
    Then $H^1_\onset$ is connected and, for each $t \in \{1, \ldots, k\}$, $H^{t + 1}_\onset$ is connected if and only if $C_{t - 1} \setminus U_t$ is connected.
  \end{claim}
  \begin{claimproof}
    Let $T$ be the set consisting of the edges $e^b_i$ and the edges in~$Y_b$ for all blobs $b \in \db'$.
    Each edge in~$T$ is an edge of $H^j_\onset$ for each time step $j \in \{1, \ldots, \tau\}$:
    The edges $e^b_1, \ldots, e^b_{m_b - 1}$ are contained in $\off(s_b)$ if $s_b \notin \onset$, and they are provided by the weight switches of~$b$ if $s_b \in \onset$, because \onset\ respects the gadgets.
    If $Y_b \neq \emptyset$, then $b$ is an anchor blob, so $s_b \in \onset$ and $Y_b \subseteq \on_j(s_b)$.
    Moreover, the edges in~$T$ are the only edges of the footprint that are incident to new vertices, and for each blob $b \in \db'$ the edges $e^b_1, \ldots, e^b_{m_b - 1}$ and the edges in~$Y_b$ form a tree that contains~$c_b$ and otherwise only new vertices.

    We first consider time step~$1$.
    Let $c, c' \in A$ be adjacent cells; we show that they are joined by an edge in~$H^1_\onset$.
    If both are contained in the square~$Q$ of a blob $b \in \db'$, then $\{c, c'\}$ is contained both in $E_Q(A \cap Q) \subseteq \off(s_b)$ and in $E(G_Q) \subseteq \on_1(s_b)$.
    Otherwise, neither of them is in the interior of the square of a blob in~$\db'$, because each cell that is adjacent to a cell in the interior of a square~$Q$ is contained in~$Q$.
    Hence, $\{c, c'\}$ is the edge of a static switch.
    Since $A$ is connected, it thus remains to show that each vertex of~$H^1_\onset$ that is not in~$A$ is connected to a cell of~$A$ in~$H^1_\onset$.
    Each such vertex is a new vertex or a cell in the square of a blob in~$\db'$.
    By the above properties of~$T$, each new vertex is connected to a cell~$c_b$, which is in a square.
    So let $c$ be a cell in the square~$Q$ of a blob $b \in \db'$, and recall that $A \cap Q = C_0(b) \neq \emptyset$.
    If $s_b \in \onset$, then $c$ is connected to a cell of $A \cap Q$ by the edges in $E(G_Q) \subseteq \on_1(s_b)$.
    Otherwise, $c$ is connected to a cell of $A \cap Q$ by the edges of the tree of $(Q, F_Q(A \cap Q))$ that contains~$c$, which are contained in~$\off(s_b)$.
    Thus, $H^1_\onset$ is connected.

    Now let $t \in \{1, \ldots, k\}$, let $j \coloneqq t + 1$, and let $X \coloneqq C_{t - 1} \setminus U_t$.
    We need to show that $H^j_\onset$ is connected if and only if $G_X$ is connected.
    To this end, we first determine~$X$ and then the edges of~$H^j_\onset$.
    By \cref{it:outside} of \cref{lem:blob-local}, $C_{t - 1}$ contains the same cells as~$A$ among the cells that are not in the interior of the square of a blob in~$\db_\onset$.
    Since each cell of~$U_t$ is in such an interior, the same holds for~$X$.
    Because the squares of the blobs in~$\db'$ are pairwise disjoint, it follows that $X \cap Q = A \cap Q$ for each blob $(Q, \sigma) \in \db' \setminus \db_\onset$.
    Now let $b = (Q, \sigma) \in \db_\onset$.
    By \cref{it:inside} of \cref{lem:blob-local} we have $C_{t - 1} \cap Q = C_{t - 1}(b)$.
    Moreover, $U_t \cap Q$ consists of the origin of~$\sigma_t$ if $\sigma_t \neq \square$ and is empty otherwise, because the moves of the other blobs in~$\db_\onset$ have their origins in the interiors of their own squares.
    Hence, $X \cap Q = L_t(b)$.
    Comparing with the definition of the blob switches, we obtain that for each blob $(Q, \sigma) \in \db'$, regardless of whether its blob switch is turned on, the blob switch provides at time step~$j$ exactly the edges in $E_Q(X \cap Q) = E(G_{X \cap Q}) \cup F_Q(X \cap Q)$ and possibly edges in~$T$.
    Here, $X \cap Q$ is one of the sets $A \cap Q$ and~$L_t(b)$, which are nonempty as shown above, so $F_Q(X \cap Q)$ is defined.

    Let $F$ be the union of the sets $F_Q(X \cap Q)$ over all blobs $(Q, \sigma) \in \db'$.
    We claim that the edge set of $H^j_\onset$ is $E(G_X) \cup F \cup T$.
    By the above, it suffices to show that $E(G_X)$ is the union of the edges of the static switches and of the sets $E(G_{X \cap Q})$ for all blobs $(Q, \sigma) \in \db'$.
    Each set $E(G_{X \cap Q})$ is contained in $E(G_X)$ since $X \cap Q \subseteq X$.
    The edge $\{c, c'\}$ of a static switch joins two adjacent cells of~$A$ that are not in the interior of the square of a blob in~$\db'$; thus, $c, c' \in X$ by the above, and $\{c, c'\} \in E(G_X)$.
    Conversely, let $c, c' \in X$ be adjacent.
    If both are contained in the square~$Q$ of a blob in~$\db'$, then $\{c, c'\} \in E(G_{X \cap Q})$.
    Otherwise, as shown for time step~$1$, neither of them is in the interior of the square of a blob in~$\db'$; thus, $c, c' \in A$ by the above, and $\{c, c'\}$ is the edge of a static switch.

    Finally, we show that $(V, F \cup T)$ is a forest in which each tree contains exactly one vertex of~$X$.
    The forests $(Q, F_Q(X \cap Q))$ for the blobs $(Q, \sigma) \in \db'$ are pairwise vertex-disjoint and each of their trees contains exactly one cell of~$X$.
    The edges in~$T$ attach to each cell~$c_b$ a tree whose other vertices are new.
    Each remaining vertex is a cell of~$A$ that is not contained in any square, which is contained in~$X$ by the above and forms a tree on its own.
    Since $X \subseteq V$, the graph $H^j_\onset = (V, E(G_X) \cup F \cup T)$ thus arises from~$G_X$ by attaching to each vertex of~$X$ a tree, where the trees are pairwise vertex-disjoint.
    Hence, $H^j_\onset$ is connected if and only if $G_X$ is connected.
  \end{claimproof}

  We now prove the equivalence in \cref{it:tgcs-equiv}.
  First, let $\db^\star \subseteq \db'$ be a non-breaking set of weight at most~$k$ that contains each anchor blob in~$\db'$.
  Let \onset\ consist of the switches $s_b$ and $r^b_1, \ldots, r^b_{m_b - 1}$ for all $b \in \db^\star$.
  Then \onset\ respects the gadgets, $\db_\onset = \db^\star$, and $|\onset| = \sum_{b \in \db^\star} m_b \leq k = p$.
  Let $C_0, \ldots, C_k$ and $U_1, \ldots, U_k$ be as in \cref{claim:realized}.
  Since $\db^\star$ is non-breaking, $C_{t - 1} \setminus U_t$ is connected for each $t \in \{1, \ldots, k\}$.
  By \cref{claim:realized}, $H^j_\onset$ is thus connected for each $j \in \{1, \ldots, \tau\}$, that is, $(H, p)$ is a yes-instance.

  Conversely, let $\onset \subseteq \switches$ be a set of at most $p = k$ switches such that $H^j_\onset$ is connected for each $j \in \{1, \ldots, \tau\}$.
  We first show that \onset\ respects the gadgets.
  Let $b \in \db'$ be an anchor blob.
  The only edge of the footprint that is incident to~$y_b$ is $\{c_b, y_b\}$, which is contained only in the on-edges of~$s_b$.
  Since $y_b$ is not isolated in~$H^1_\onset$, we obtain $s_b \in \onset$.
  Now let $b \in \db'$ with $s_b \in \onset$ and suppose that $r^b_i \notin \onset$ for some $i \in \{1, \ldots, m_b - 1\}$.
  The edge~$e^b_i$ is contained only in $\off(s_b)$ and in the on-edges of~$r^b_i$, so it is not an edge of~$H^1_\onset$.
  Since each edge of the footprint that is incident to one of $x^b_i, \ldots, x^b_{m_b - 1}$ is one of $e^b_i, \ldots, e^b_{m_b - 1}$, the vertex~$x^b_i$ is then not connected to~$c_b$ in~$H^1_\onset$, a contradiction.
  Hence, \onset\ respects the gadgets.
  Let $\db^\star \coloneqq \db_\onset$.
  Then $\db^\star \subseteq \db'$ contains each anchor blob in~$\db'$.
  Since \onset\ respects the gadgets, it contains the $m_b$ switches $s_b, r^b_1, \ldots, r^b_{m_b - 1}$ for each $b \in \db^\star$, and these switches are pairwise distinct for distinct blobs.
  Thus, the weight of~$\db^\star$ is $\sum_{b \in \db^\star} m_b \leq |\onset| \leq k$.
  Let $C_0, \ldots, C_k$ and $U_1, \ldots, U_k$ be as in \cref{claim:realized}.
  By \cref{claim:realized}, $C_{t - 1} \setminus U_t$ is connected for each $t \in \{1, \ldots, k\}$, so $\db^\star$ is non-breaking.
  Hence, $\db^\star$ witnesses that $(A, B, k, \db')$ is a yes-instance of \pBS.
\end{proof}

\subsection{Putting the reductions together: proof of \cref{thm:ssr-fpt}}
\label{app:ssr-fpt}

In this subsection we chain the two reductions and derive \cref{thm:ssr-fpt}.
\Cref{lem:ssr-to-bs} in \cref{app:blob-selection} replaces an instance of \pSSR\ by a family of instances of \pBS, at least one of which is a yes-instance if and only if the original instance is, and \cref{lem:bs-to-tgcs} in \cref{sec:temporal-switching} translates each instance of \pBS\ into an equivalent instance of \pTGCS.
What is left to check is that the parameters do not get out of hand along the way: the first reduction is a Turing reduction, so we need to bound the number of instances that it produces, and the instances of \pTGCS\ that we obtain need to be only moderately larger than the given configuration and need to have all parameters of \cref{thm:tgcs-fpt} bounded in terms of~$k$.
The algorithm for \pTGCS\ that we rely on is provided by \cref{thm:tgcs-fpt}.

As we show next, the number of instances and all of these parameters are indeed bounded as required, and hence each algorithm for \pTGCS\ on planar footprints with connected switches yields an algorithm for \pSSR\ with the same dependence on the input size up to a logarithmic factor.
We state this consequence in terms of the exponent~$\alpha$ in the running time of an algorithm for \pTGCS, so that an improvement of this exponent directly carries over to \pSSR.

\begin{proposition}\label{prop:chain}
  Let $\alpha \geq 1$ be a constant and let $f$ be a computable function such that \pTGCS\ can be solved in $f(p, \Delta, c, \tau) \cdot |V|^{\alpha}$ time on temporal switch graphs $H = (V, \switches)$ with lifetime~$\tau$ in which the footprint is planar and has maximum degree at most~$\Delta$ and in which each switch is connected and has size at most~$c$.
  Then there is a computable function~$g$ such that \pSSR\ can be solved in $g(k) \cdot n^{\alpha} \log n$ time, where $n$ is the number of modules and $k$ is the maximum number of moves.
\end{proposition}
\begin{proof}
  Let $(A, B, k)$ be an instance of \pSSR\ and let $n \coloneqq |A|$.
  The algorithm proceeds in three steps.
  First, it applies the algorithm of \cref{lem:ssr-to-bs} to obtain a family~$\mathcal{F}$ of sets~$\db'$ of blobs.
  Second, for each $\db' \in \mathcal{F}$ it computes the instance $(H_{\db'}, p)$ of \pTGCS\ that \cref{lem:bs-to-tgcs} assigns to the instance $(A, B, k, \db')$ of \pBS; recall that $p = k$.
  Third, it solves each instance $(H_{\db'}, p)$ with the assumed algorithm for \pTGCS\ and accepts if and only if at least one of them is a yes-instance.

  \emph{Correctness.}
  By \cref{lem:ssr-to-bs}, there is a reconfiguration sequence from $A$ to~$B$ with at most $k$ moves if and only if there is a set $\db' \in \mathcal{F}$ such that $(A, B, k, \db')$ is a yes-instance of \pBS.
  By \cref{it:tgcs-equiv} of \cref{lem:bs-to-tgcs}, the latter holds if and only if there is a set $\db' \in \mathcal{F}$ such that $(H_{\db'}, p)$ is a yes-instance of \pTGCS.
  It remains to show that the assumed algorithm for \pTGCS\ is applicable to $(H_{\db'}, p)$ for each $\db' \in \mathcal{F}$.
  By \cref{it:tgcs-params} of \cref{lem:bs-to-tgcs}, the footprint of~$H_{\db'}$ is planar and has maximum degree at most~$11$, and each switch of~$H_{\db'}$ is connected and has size at most~$50k^2$.
  Hence, $H_{\db'}$ is a temporal switch graph of the required form with $\Delta = 11$ and $c = 50k^2$.

  \emph{Running time.}
  By \cref{lem:ssr-to-bs}, the first step takes $2^{k^{O(k)}} \cdot n \log n$ time and we have $|\mathcal{F}| \leq 2^{k^{O(k)}} \cdot \log n$.
  Consider a set $\db' \in \mathcal{F}$.
  Each set in~$\mathcal{F}$ is a subset of the database~$\db$ of all blobs and thus $|\db'| \leq |\db| = k^{O(k)} \cdot n$ by \cref{lem:database}.
  Hence, by \cref{lem:bs-to-tgcs}, computing $(H_{\db'}, p)$ takes $k^{O(1)} \cdot (n + |\db'|) = k^{O(k)} \cdot n$ time, and the vertex set~$V$ of~$H_{\db'}$ satisfies
  \[
    |V| \leq n + (25k^2 + k) \cdot |\db'| = k^{O(k)} \cdot n.
  \]
  Moreover, the lifetime of~$H_{\db'}$ is $\tau = k + 1$.
  Thus, solving $(H_{\db'}, p)$ takes
  \[
    f(k, 11, 50k^2, k + 1) \cdot \bigl(k^{O(k)} \cdot n\bigr)^{\alpha} = f(k, 11, 50k^2, k + 1) \cdot k^{O(k)} \cdot n^{\alpha}
  \]
  time, where we use that $\alpha$ is a constant.
  Summing over the at most $2^{k^{O(k)}} \cdot \log n$ sets in~$\mathcal{F}$ and using $\alpha \geq 1$, the second and third step together take $g(k) \cdot n^{\alpha} \log n$ time for a function~$g$ with $g(k) = 2^{k^{O(k)}} \cdot f(k, 11, 50k^2, k + 1)$.
  This bound also dominates the running time of the first step.
  Finally, $g$ is computable because $f$ is.
\end{proof}

We can now prove the main result of \cref{sec:reduction}.

\thmssrfpt*
\begin{proof}
  By \cref{thm:tgcs-fpt} in \cref{sec:temporal-fpt}, there are a constant~$\alpha \geq 1$ and a computable function~$f$ that satisfy the precondition of \cref{prop:chain}.
  Hence, by \cref{prop:chain}, \pSSR\ can be solved in $g(k) \cdot n^{\alpha} \log n = g(k) \cdot n^{O(1)}$ time for some computable function~$g$.
  The statement for pivoting squares follows in the same way from \cref{cor:pivoting} in \cref{app:pivoting}.
\end{proof}

\subsection{Pivoting squares}
\label{app:pivoting}

We now explain how to adapt the reduction to the pivoting squares model.
Recall that in this model a module pivots by $90^\circ$ or by $180^\circ$ around a corner that it shares with an adjacent module, and that the cells that it sweeps over have to be unoccupied, see \cref{fig:moves}(e--f).
As a slide or a convex transition, a pivot takes a module from its origin~$u$ to a target $v \in N[u] \setminus \{u\}$.
We thus again represent a move by the pair $(u, v)$, and we say that $(u, v)$ is feasible in a configuration if there is a feasible pivot from $u$ to~$v$ in this configuration.
The notions of a non-breaking move and of a reconfiguration sequence are as for sliding squares.

The proofs in \cref{app:blob-selection,app:temporal-switching,app:ssr-fpt} use the sliding squares model only via the representation of moves by pairs and via \cref{obs:local,obs:support}.
Let $N_2[u] \coloneqq \{x - 2, \ldots, x + 2\} \times \{y - 2, \ldots, y + 2\}$ for a cell $u = (x, y)$.
\Cref{obs:support} holds for pivoting squares with $N_2[u]$ in place of $N[u]$:
The module around whose corner the moving module pivots is adjacent to~$u$, and after the pivot the moving module is adjacent to a module other than itself, which is adjacent to $v \in N[u]$ and thus located in $N_2[u]$.
\Cref{obs:local} does not hold for pivoting squares as stated, because a pivoting module may sweep over cells that are not in $N[u]$; see \cref{fig:moves}(f).
However, the pivoting module stays within distance~$\sqrt{2}$ of a corner of the cell~$u$, and so each cell that it sweeps over, and hence each cell whose occupancy is relevant for the pivot, is contained in $N_2[u]$.
Thus, \cref{obs:local} holds for pivoting squares as well if we replace $N[u]$ by $N_2[u]$.

Accordingly, we make the following three changes.
\begin{compactenum}
\item The \emph{interior} of the square $\{x, \ldots, x + w - 1\} \times \{y, \ldots, y + w - 1\}$ is $\{x + 2, \ldots, x + w - 3\} \times \{y + 2, \ldots, y + w - 3\}$.
  Then $N_2[c] \subseteq Q$ for each cell~$c$ in the interior of a square~$Q$, and each application of \cref{obs:local,obs:support} to a move with origin in the interior of a square goes through with $N_2$ in place of~$N$.
\item We use squares of side-length~$9k$ instead of~$\sqlen$.
  In the proof of \cref{lem:cover}, for each cell in~$M$ there are now at most four choices of~$a$ that put the cell into one of the first two or last two columns of its square, and since $4 \cdot |M| \leq 8k < 9k$ there is a choice of~$a$ such that this happens for no cell in~$M$; analogously for~$b$.
  The remainder of that proof is unchanged, because the target of a move is contained in $N[u] \subseteq N_2[u]$ for its origin~$u$.
\item Each bound that is derived from the side-length of the squares changes by a constant factor.
  In particular, a square contains $81k^2$ instead of $25k^2$ cells, and in \cref{lem:bs-to-tgcs} we obtain $|V| \leq n + (81k^2 + k) \cdot |\db'|$ and switches of size at most $2 \cdot 9k \cdot (9k - 1) + k \leq 162k^2$.
  The bound on the maximum degree of the footprint and the lifetime are unchanged, and the bounds on the number of blobs, on the size of the family~$\mathcal{F}$, and on the running times remain of the form $k^{O(k)} \cdot n$, $2^{k^{O(k)}} \cdot \log n$, and $2^{k^{O(k)}} \cdot n \log n$, respectively.
\end{compactenum}
With these changes, the statements and proofs of \cref{app:blob-selection,app:temporal-switching} carry over to pivoting squares, and so does the proof of \cref{prop:chain}, which uses only the form of these bounds.

\begin{corollary}\label{cor:pivoting}
  Let $\alpha$ and~$f$ be as in \cref{prop:chain}.
  Then there is a computable function~$g$ such that the analogue of \pSSR\ for pivoting squares can be solved in $g(k) \cdot n^{\alpha} \log n$ time, where $n$ is the number of modules and $k$ is the maximum number of moves.
\end{corollary}

\section{Proof of Theorem~\ref{thm:tgcs-fpt}}
\label{app:tgcs-fpt}

In this section we prove \cref{thm:tgcs-fpt}, following the outline in \cref{sec:planar-switching}.

\restated{\thmtgcsfpt*}

The proof has five steps, one per subsection, after fixing the setup in \cref{sec:sw-support}.
In \cref{sec:sw-dual} we turn connectivity of the realized graphs into a rank condition on a bounded number of columns of a matrix, the fundamental matrix of a spanning tree of the dual graph.
In \cref{sec:sw-word} we encode this matrix and the embedding in a cyclic word, the Euler-tour word of the spanning tree.
In \cref{sec:sw-tww} we show that this word, viewed as a relational structure, has bounded twin-width, which makes first-order model checking on it fixed-parameter tractable.
In \cref{sec:sw-owner} we show how a first-order formula finds the edges of a switch in the word.
Finally, in \cref{sec:sw-sentence} we give the first-order sentence that expresses the existence of a solution and prove \cref{thm:tgcs-fpt}.

Throughout this section, let $(H, p)$ be an instance of \pTGCS, where $H = (V, \switches)$ has lifetime~$\tau$, and let $c$ be the maximum size of a switch in~\switches.

\subsection{The footprint and the time-independent default}
\label{sec:sw-support}

Recall from \cref{sec:temporal-switching} that the footprint of~$H$ is a multigraph that has one edge with endpoints $u$ and~$v$ for each pair $(s, \{u, v\})$ of a switch $s \in \switches$ and an edge $\{u, v\} \in \off(s) \cup \on_1(s) \cup \dots \cup \on_\tau(s)$.
Throughout this section, we denote the footprint by~$G$.
We say that the edge of~$G$ that belongs to the pair $(s, \{u, v\})$ is \emph{owned} by switch~$s$; we call it an \emph{off-edge} of~$s$ if $\{u, v\} \in \off(s)$ and an \emph{on-edge of~$s$ at time step~$t$} if $\{u, v\} \in \on_t(s)$.
Thus, each edge of~$G$ has exactly one owner and a switch of size at most~$c$ owns at most $c$ edges of~$G$.
By the assumptions of \cref{thm:tgcs-fpt}, $G$ is planar and has maximum degree at most~$\Delta$, where parallel edges count separately.
The proof manipulates the edges of each switch separately, which is why the footprint keeps one copy of an edge for each switch that contains it.

For $\onset \subseteq \switches$ and $t \in \{1, \ldots, \tau\}$, the set of edges of~$G$ that are \emph{present} under~\onset\ at time step~$t$ is the set of the on-edges at time step $t$ in switches that are turned on together with the off-edges in switches that are turned off, that is,
\begin{align*}
  E^t_\onset \coloneqq {} & \{e \in E(G) \mid e \text{ is an on-edge at time step~$t$ of a switch in~\onset}\} \\
  {} \cup {} & \{e \in E(G) \mid e \text{ is an off-edge of a switch in~$\switches \setminus \onset$}\}.
\end{align*}
The realized graph $H^t_\onset$ arises from $(V, E^t_\onset)$ by merging parallel edges and hence $H^t_\onset$ is connected if and only if $(V, E^t_\onset)$ is.
Since $\off(s)$ does not depend on the time step, $E^t_\emptyset$ is the same set for each~$t$; we denote it by~$E_\emptyset$.

\subsection{Connectivity as a rank condition in the dual}
\label{sec:sw-dual}

Connectivity of the graphs $(V, E^t_\onset)$ from \cref{sec:sw-support} is a global property that a first-order formula cannot express directly.
In this subsection we replace it by a condition that involves only a number of edges bounded in terms of the switch size $c$ and the upper bound~$p$ on the number of switches to turn on.
We proceed in three steps.
First, connectivity is equivalent to the missing edges forming a forest in the dual of the footprint (\cref{lem:sw-dual}).
Second, in a yes-instance the edges that are missing by default are close to a forest (\cref{lem:sw-nullity}), which allows us to fix a spanning tree of the dual that contains all but few of the missing edges, for each choice of at most $p$ switches and each time step (\cref{lem:sw-few-cotree}).
Third, whether a set of edges of the dual is a forest can be read off from the rank of the submatrix of a fixed matrix whose columns are the edges of the set outside of the spanning tree (\cref{lem:sw-rank}).
A priori, each time step could need its own spanning tree and its own matrix but indeed, a single one serves all time steps because the default edge set (where all switches are off) does not depend on the time step.
The result of this subsection is the rank-condition in \cref{cor:sw-criterion} that will be checked by the formula later.

\subparagraph{The dual criterion.}
If the footprint~$G$ is disconnected, then $(H, p)$ is a no-instance, because each realized graph arises from a subgraph of~$G$ by merging parallel edges.
We thus assume from now on that $G$ is connected.
Fix a plane embedding of~$G$, which can be computed in linear time~\cite{HopcroftT74}, and let $G^\ast$ be the dual multigraph of~$G$:
it has one vertex for each face of~$G$ and one edge~$e^\ast$ for each edge $e \in E(G)$, which joins the two faces that are incident with~$e$.
If the same face lies on both sides of~$e$, then $e^\ast$ is a loop, and two faces that share several edges of~$G$ are joined by several parallel edges of~$G^\ast$.
We embed~$G^\ast$ in the plane as a plane dual of~$G$ in the sense of Diestel~\cite[Section~4.6]{Diestel05}: each vertex of~$G^\ast$ lies in the corresponding face of~$G$, and each edge~$e^\ast$ crosses~$e$ in exactly one point, which is the only point in which $e^\ast$ meets~$G$ and the only point in which $e$ meets~$G^\ast$.
The multigraph~$G^\ast$ is connected.
A \emph{cycle} in a multigraph is a loop, a pair of parallel edges, or a cycle in the usual sense with at least three edges; we identify a cycle with its edge set.
A set of edges of a multigraph is a \emph{forest} if it does not contain a cycle.

For $\onset \subseteq \switches$ and $t \in \{1, \ldots, \tau\}$ recall that $E^t_\onset \subseteq E(G)$ is the set of edges of~$G$ that are present under~\onset\ at time step~$t$.
We say that the remaining edges of~$G$ are \emph{missing} under~\onset\ at time step~$t$ and let
\[
  D^t_\onset \coloneqq \{e^\ast \mid e \in E(G) \setminus E^t_\onset\}
\]
be the set of their dual edges.
Since $E^t_\emptyset = E_\emptyset$ does not depend on~$t$, neither does $D^t_\emptyset$; we denote this set by~$D_\emptyset$ and call it the \emph{default}.

\begin{lemma}[Dual criterion]\label{lem:sw-dual}
  For each $\onset \subseteq \switches$ and each $t \in \{1, \ldots, \tau\}$, the realized graph $H^t_\onset$ is connected if and only if $D^t_\onset$ is a forest.
\end{lemma}
\begin{proof}
  Graph $H^t_\onset$ is connected if and only if $(V, E^t_\onset)$ is connected.
  The graph $(V, E^t_\onset)$ is disconnected if and only if there is a partition of~$V$ into two nonempty sets $V_1$ and~$V_2$ such that no edge in~$E^t_\onset$ has an endpoint in both, that is, such that the set of all edges of~$G$ with an endpoint in both $V_1$ and~$V_2$ is contained in $E(G) \setminus E^t_\onset$.
  Such a set of edges is a \emph{cut} of~$G$, and it is nonempty because $G$ is connected.
  Since there are finitely many cuts, each nonempty cut contains an inclusion-wise minimal nonempty cut; hence, $(V, E^t_\onset)$ is disconnected if and only if $E(G) \setminus E^t_\onset$ contains a minimal nonempty cut of~$G$.
  The multigraph~$G^\ast$ is a connected plane multigraph whose plane dual is~$G$, and loops and pairs of parallel edges count as cycles in it.
  By the duality of cycles and minimal cuts in connected plane multigraphs~\cite[Proposition~4.6.1]{Diestel05}, applied to~$G^\ast$, a set of edges of~$G^\ast$ is a cycle in~$G^\ast$ if and only if the corresponding set of edges of~$G$ is a minimal nonempty cut of~$G$.
  That is, a set $F \subseteq E(G)$ is a minimal nonempty cut of~$G$ if and only if $\{e^\ast \mid e \in F\}$ is a cycle in~$G^\ast$.
  Hence, $(V, E^t_\onset)$ is disconnected if and only if $D^t_\onset$ contains a cycle.
\end{proof}

\subparagraph{The default is almost a forest.}
\Cref{lem:sw-dual} turns the task into finding at most $p$ switches such that the missing edges form a forest at each time step.
We next show that turning on few switches changes the set of missing edges only slightly, so that in a yes-instance the default~$D_\emptyset$ is close to a forest.
We measure the distance to a forest as follows.
For a set $D \subseteq E(G^\ast)$, all inclusion-wise maximal forests contained in~$D$ have the same number of edges, namely the number of vertices of~$G^\ast$ minus the number of connected components of $(V(G^\ast), D)$.
The \emph{nullity}~$\nu(D)$ of~$D$ is the number of edges of~$D$ outside of a maximal forest contained in~$D$.
Thus, $D$ is a forest if and only if $\nu(D) = 0$.

\begin{lemma}\label{lem:sw-few-changes}
  For each $\onset \subseteq \switches$ and each $t \in \{1, \ldots, \tau\}$, the sets $D^t_\onset$ and~$D_\emptyset$ differ only in duals of edges of~$G$ that are owned by switches in~\onset.
  In particular, if $|\onset| \leq p$, then $|D^t_\onset \setminus D_\emptyset| + |D_\emptyset \setminus D^t_\onset| \leq c \cdot p$.
\end{lemma}
\begin{proof}
  Let $e$ be an edge of~$G$ whose owner~$s$ is not in~\onset.
  By the definition of the present edges in \cref{sec:sw-support}, $e$ is in~$E^t_\onset$ if and only if $e$ is an off-edge of~$s$, and the same holds for~$E_\emptyset$.
  Hence, the dual of~$e$ is either in both $D^t_\onset$ and~$D_\emptyset$ or in neither.
  The second statement follows because each switch owns at most $c$ edges of~$G$.
\end{proof}

\begin{lemma}[The default is almost a forest]\label{lem:sw-nullity}
  If $(H, p)$ is a yes-instance, then $\nu(D_\emptyset) \leq c \cdot p$.
\end{lemma}
\begin{proof}
  Let \onset\ be a solution, that is, $|\onset| \leq p$ and $H^t_\onset$ is connected for each $t \in \{1, \ldots, \tau\}$.
  By \cref{lem:sw-dual}, $D^1_\onset$ is a forest, that is, $\nu(D^1_\onset) = 0$.
  The set $D_\emptyset \cap D^1_\onset$ of edges that are missing both by default and under~\onset\ at time step~$1$ is contained in the forest~$D^1_\onset$ and is thus a forest.
  Let $F$ be a maximal forest contained in~$D_\emptyset$ that contains $D_\emptyset \cap D^1_\onset$.
  Then each edge in $D_\emptyset \setminus F$ is in~$D_\emptyset$ but not in~$D^1_\onset$, and there are at most $c \cdot p$ such edges by \cref{lem:sw-few-changes}.
  Hence, $\nu(D_\emptyset) = |D_\emptyset \setminus F| \leq c \cdot p$.
\end{proof}

The nullity of~$D_\emptyset$ can be computed in linear time.
Hence, we may reject if $\nu(D_\emptyset) > c \cdot p$ and assume $\nu(D_\emptyset) \leq c \cdot p$ from now on.

\subparagraph{A spanning tree for all time steps.}
Fix a maximal forest $T_\emptyset \subseteq D_\emptyset$ in the default missing edge set and extend it to a spanning tree~$T$ of~$G^\ast$ (with $T_\emptyset \subseteq T$), which exists because $G^\ast$ is connected.
We identify~$T$ with its edge set.
The edges in~$T$ are \emph{tree edges} and the edges in $E(G^\ast) \setminus T$ are \emph{cotree edges}.
The tree~$T$ is chosen once and depends neither on the switches that are turned on nor on the time step.
Nevertheless, it contains all but a bounded number of the missing edges in each relevant situation:

\begin{lemma}[Few missing cotree edges]\label{lem:sw-few-cotree}
  For each $\onset \subseteq \switches$ with $|\onset| \leq p$ and each $t \in \{1, \ldots, \tau\}$ we have $|D^t_\onset \setminus T| \leq 2 c \cdot p$.
\end{lemma}
\begin{proof}
  Each edge in $D^t_\onset \setminus T$ is in $D_\emptyset \setminus T$ or in $D^t_\onset \setminus D_\emptyset$.
  Here, $|D^t_\onset \setminus D_\emptyset| \leq c \cdot p$ by \cref{lem:sw-few-changes}.
  As to $D_\emptyset \setminus T$, the set $T \cap D_\emptyset$ is a forest contained in~$D_\emptyset$ that contains~$T_\emptyset$ and hence equals~$T_\emptyset$ by the maximality of~$T_\emptyset$.
  Thus, $|D_\emptyset \setminus T| = |D_\emptyset \setminus T_\emptyset| = \nu(D_\emptyset) \leq c \cdot p$.
\end{proof}

\subparagraph{The rank criterion.}
It remains to express that a set $D \subseteq E(G^\ast)$ is a forest in terms of the few cotree edges in~$D$.
The idea is that each cycle is determined by its cotree edges, and that the tree edges that it uses can be computed from them by calculations in the two-element field.
Let $\mathbb{F}_2$ denote the field with the two elements $0$ and~$1$, in which addition and multiplication are carried out modulo~$2$; in particular, a sum of elements of~$\mathbb{F}_2$ is~$1$ if and only if an odd number of the summands is~$1$.

Each cotree edge~$a$ closes a unique cycle with~$T$; let $\operatorname{cyc}(a) \subseteq T$ denote the set of tree edges on this cycle.
That is, if $a$ is a loop, which is the case if and only if $a$ is the dual of a bridge of~$G$, then $\operatorname{cyc}(a) = \emptyset$, and otherwise $\operatorname{cyc}(a)$ is the edge set of the path in~$T$ between the two endpoints of~$a$.
The \emph{fundamental matrix} of~$T$ is the matrix~$\mathbf{C}$ over~$\mathbb{F}_2$ with a row for each tree edge and a column for each cotree edge such that $\mathbf{C}[r, a] = 1$ if and only if $r \in \operatorname{cyc}(a)$.
For a set~$R$ of tree edges and a set~$A$ of cotree edges we denote by $\mathbf{C}[R, A]$ the submatrix of~$\mathbf{C}$ that consists of the rows in~$R$ and the columns in~$A$.

The following criterion is a reformulation of the standard fact that the fundamental cycles with respect to a spanning tree, here the cycles $\{a\} \cup \operatorname{cyc}(a)$, form a basis of the cycle space of a connected graph~\cite[Theorem~1.9.6]{Diestel05}.
We give a proof because we need the criterion for multigraphs with loops and parallel edges and in terms of the matrix~$\mathbf{C}$.

\begin{lemma}[Rank criterion]\label{lem:sw-rank}
  A set $D \subseteq E(G^\ast)$ is a forest if and only if the matrix $\mathbf{C}[T \setminus D, D \setminus T]$ has rank $|D \setminus T|$ over~$\mathbb{F}_2$, that is, if and only if its columns are linearly independent.
\end{lemma}
\begin{proof}
  Call a set $Z \subseteq E(G^\ast)$ \emph{even} if each vertex of~$G^\ast$ is incident with an even number of edges in~$Z$, where a loop is counted twice.
  We use the following three facts, which are standard for graphs without loops and parallel edges~\cite[Proposition~1.9.2]{Diestel05}.
  \begin{compactenum}[(a)]
  \item Each cycle is even, and the symmetric difference of two even sets is even.
  \item Each nonempty even set~$Z$ contains a cycle.
    Indeed, if $Z$ contains no loop, then consider a path in $(V(G^\ast), Z)$ with a maximum number of edges, which is at least one, and let $x$ be its last vertex.
    Since $x$ is incident with at least two edges in~$Z$, there is an edge in~$Z$ at~$x$ that is not on the path; by the maximality of the path, its other endpoint is on the path, and so this edge closes a cycle with a part of the path.
  \item The tree~$T$ contains no nonempty even set, by~(b).
  \end{compactenum}
  For a set~$A$ of cotree edges let $Z_A$ be the symmetric difference of the cycles $\{a\} \cup \operatorname{cyc}(a)$ over all $a \in A$.
  By~(a), $Z_A$ is even.
  The cotree edges of $Z_A$ are exactly the edges in~$A$, and a tree edge~$r$ is in~$Z_A$ if and only if $r$ is in $\operatorname{cyc}(a)$ for an odd number of edges $a \in A$, that is, if and only if the sum of the entries $\mathbf{C}[r, a]$ over all $a \in A$ is~$1$ in~$\mathbb{F}_2$.

  Suppose first that $D$ is not a forest, and let $K \subseteq D$ be a cycle.
  Let $A \coloneqq K \setminus T$; then $A \subseteq D \setminus T$ and, since $T$ contains no cycle, $A \neq \emptyset$.
  The symmetric difference of $K$ and~$Z_A$ is even by~(a) and contains no cotree edge, so it is empty by~(c); that is, $K = Z_A$.
  Consider a tree edge~$r$ outside of~$D$, that is, a row of the matrix $\mathbf{C}[T \setminus D, D \setminus T]$.
  Since $Z_A = K \subseteq D$, the edge~$r$ is not in~$Z_A$.
  As observed above, this means that $r$ is in $\operatorname{cyc}(a)$ for an even number of edges $a \in A$, that is, the entries $\mathbf{C}[r, a]$ over all $a \in A$ sum to~$0$.
  Since this holds for each row, the columns in~$A$ of the matrix $\mathbf{C}[T \setminus D, D \setminus T]$ sum to the zero vector.
  As $A$ is nonempty, the columns of this matrix are linearly dependent.

  Conversely, suppose that the columns of $\mathbf{C}[T \setminus D, D \setminus T]$ are linearly dependent.
  Over~$\mathbb{F}_2$ this means that there is a nonempty set $A \subseteq D \setminus T$ whose columns sum to the zero vector.
  Then no tree edge outside of~$D$ is in~$Z_A$, and thus $Z_A \subseteq A \cup (T \cap D) \subseteq D$.
  Since $Z_A \supseteq A$ is a nonempty even set, it contains a cycle by~(b), and so $D$ is not a forest.
\end{proof}

We now combine the lemmas of this subsection into the criterion that the first-order sentence will express.

\begin{corollary}\label{cor:sw-criterion}
  A set $\onset \subseteq \switches$ with $|\onset| \leq p$ is a solution of $(H, p)$ if and only if for each time step $t \in \{1, \ldots, \tau\}$ there is a set~$R_t$ of exactly $|D^t_\onset \setminus T|$ tree edges outside of~$D^t_\onset$ such that the square matrix $\mathbf{C}[R_t, D^t_\onset \setminus T]$ is nonsingular over~$\mathbb{F}_2$.
  Moreover, $|D^t_\onset \setminus T| \leq 2 c \cdot p$ for each such \onset\ and~$t$.
\end{corollary}
\begin{proof}
  By \cref{lem:sw-dual,lem:sw-rank}, \onset\ is a solution if and only if for each $t \in \{1, \ldots, \tau\}$ the matrix $\mathbf{C}[T \setminus D^t_\onset, D^t_\onset \setminus T]$ has rank $j_t \coloneqq |D^t_\onset \setminus T|$, which is its number of columns.
  A matrix with $j_t$ columns has rank~$j_t$ if and only if it has $j_t$ rows that form a nonsingular $j_t \times j_t$ matrix; for $j_t = 0$ both conditions hold.
  The bound on~$j_t$ is \cref{lem:sw-few-cotree}.
\end{proof}

\Cref{cor:sw-criterion} is a statement about at most $4 c \cdot p$ edges of~$G^\ast$ at each time step, which is what a first-order sentence can express, provided that it has access to the entries of~$\mathbf{C}$ and can determine the sets~$D^t_\onset$ from the switches that are turned on.
The next subsections provide both.

\subsection{The Euler-tour word}
\label{sec:sw-word}

By \cref{cor:sw-criterion}, a first-order sentence that decides the instance needs to read entries of the fundamental matrix~$\mathbf{C}$ of the spanning tree~$T$ of the dual~$G^\ast$ from \cref{sec:sw-dual}.
An entry $\mathbf{C}[r, a]$ states that the tree edge~$r$ lies on the cycle that the cotree edge~$a$ closes with~$T$; this is a statement about a path of unbounded length in~$T$ and thus not first-order definable in~$G^\ast$.
In this subsection we arrange the edges of~$G^\ast$ along a cyclic word, the Euler-tour word, in which this relation becomes a relation between four positions (\cref{lem:sw-alternation}).
We then turn the word into a relational structure in which a first-order formula can read the entries of~$\mathbf{C}$ (\cref{lem:sw-word-fo}).
The word also retains the embedding, which we use in \cref{sec:sw-owner}.

If $G$ has no edge, then, since $G$ is connected, it consists of a single vertex and $(H, p)$ is a yes-instance.
We thus assume from now on that $G$, and hence~$G^\ast$, has at least one edge.

\subparagraph{The walk around the tree.}
We now describe the walk around~$T$ in terms of the embedding of~$G^\ast$, see also \cref{fig:word-matrix}.
Let us say that each edge of~$G^\ast$ consists of two \emph{half-edges}, one at each of its endpoints; a loop has two half-edges at the same vertex.
For a half-edge~$h$, let $\overline{h}$ denote the other half-edge of the same edge.
The embedding determines for each vertex of~$G^\ast$ the cyclic order in which the half-edges at this vertex leave it counterclockwise; for a half-edge~$h$ let $\operatorname{next}(h)$ denote the half-edge that follows~$h$ in the cyclic order at its vertex, where $\operatorname{next}(h) = h$ if $h$ is the only half-edge at its vertex.
A half-edge is a \emph{tree half-edge} if its edge is a tree edge and a \emph{cotree half-edge} otherwise.
The walk passes the half-edges one after the other.
After a cotree half-edge it stays at the same vertex and continues with the next half-edge there.
After a tree half-edge~$h$ it follows the edge of~$h$ to its other endpoint and continues there with the half-edge after~$\overline{h}$.
Formally, for each half-edge~$h$ let
\[
  \operatorname{succ}(h) \coloneqq
  \begin{cases}
    \operatorname{next}(h), & \text{if $h$ is a cotree half-edge,} \\
    \operatorname{next}(\overline{h}), & \text{if $h$ is a tree half-edge.}
  \end{cases}
\]
The next lemma states that this walk passes each half-edge exactly once before it returns to its start, and it describes what the walk does between the two half-edges of a tree edge.
For a tree edge~$r$ and a half-edge~$h$ of~$r$, let $T_h$ denote the connected component of $T - r$ that contains the vertex of~$h$.
Thus, $T - r$ consists of the two components $T_h$ and~$T_{\overline{h}}$.

\begin{lemma}[Tour]\label{lem:sw-tour}
  The map $\operatorname{succ}$ is a cyclic permutation of the set of half-edges of~$G^\ast$.
  Moreover, when starting at a tree half-edge~$h$ and repeatedly applying~$\operatorname{succ}$, the half-edges that are reached strictly before~$\overline{h}$ are exactly the half-edges other than~$\overline{h}$ at the vertices of~$T_{\overline{h}}$.
\end{lemma}
\begin{proof}
  For a tree half-edge~$h$, let $B(h)$ be the set of half-edges other than~$\overline{h}$ at the vertices of~$T_{\overline{h}}$.
  We first show the following claim: the sequence of half-edges that is obtained by starting at~$h$ and repeatedly applying~$\operatorname{succ}$ passes, after~$h$, through each half-edge in~$B(h)$ exactly once and through no other half-edge before it reaches~$\overline{h}$.

  We prove the claim by induction on the number of vertices of~$T_{\overline{h}}$.
  Let $\psi$ be the vertex of~$\overline{h}$ and let $\overline{h}, g_1, \ldots, g_q$ with $q \geq 0$ be the half-edges at~$\psi$ in their cyclic order, that is, $\operatorname{next}(\overline{h}) = g_1$, $\operatorname{next}(g_i) = g_{i + 1}$ for $i < q$, and $\operatorname{next}(g_q) = \overline{h}$; if $q = 0$, then $\operatorname{next}(\overline{h}) = \overline{h}$.
  We have $\operatorname{succ}(h) = \operatorname{next}(\overline{h})$.
  Consider a half-edge~$g_i$ and let $g_{q + 1} \coloneqq \overline{h}$.
  If $g_i$ is a cotree half-edge, then $\operatorname{succ}(g_i) = g_{i + 1}$.
  If $g_i$ is a tree half-edge, then $T_{\overline{g_i}}$ is a subtree of~$T_{\overline{h}}$ that does not contain~$\psi$, and so the induction hypothesis applies to~$g_i$:
  after~$g_i$ the sequence passes through each half-edge in~$B(g_i)$ exactly once and through no other half-edge, then reaches~$\overline{g_i}$, and then continues with $\operatorname{succ}(\overline{g_i}) = \operatorname{next}(g_i) = g_{i + 1}$.
  Hence, before reaching~$\overline{h}$, the sequence passes exactly once through each of $g_1, \ldots, g_q$ and, for each tree half-edge~$g_i$, through each half-edge in $B(g_i) \cup \{\overline{g_i}\}$, and through no other half-edge.
  The vertex set of~$T_{\overline{h}}$ is the disjoint union of~$\{\psi\}$ and of the vertex sets of the trees~$T_{\overline{g_i}}$ over all tree half-edges~$g_i$.
  Thus, these half-edges are exactly the half-edges in~$B(h)$, which proves the claim.

  If $T$ has no edge, then $G^\ast$ has a single vertex, $\operatorname{succ} = \operatorname{next}$, and the first statement holds; the second statement is void.
  Otherwise, let $h$ be a tree half-edge.
  By the claim for $h$ and for~$\overline{h}$, the sequence that starts at~$h$ passes through the half-edges in~$B(h)$, then through~$\overline{h}$, then through the half-edges in~$B(\overline{h})$, and then returns to~$h$, passing through each of these half-edges exactly once.
  Since each half-edge is at a vertex of $T_h$ or of~$T_{\overline{h}}$, these are all half-edges of~$G^\ast$.
  This shows both statements.
\end{proof}

By \cref{lem:sw-tour}, the half-edges of~$G^\ast$ form a cyclic sequence in which each half-edge~$h$ is followed by~$\operatorname{succ}(h)$.
We call the half-edges in this context \emph{places}, and we call the cyclic sequence of places, in which each place is labeled with its edge, the \emph{Euler-tour word}~$w$ of~$T$.
Each edge of~$G^\ast$ thus has exactly two places and labels exactly two positions of~$w$, and $w$ has $2 |E(G)|$ places.
The word~$w$ can be computed in linear time from the embedding.
For example, for the tree in \cref{fig:word-matrix}(a), starting at the half-edge of~$a$ at the left vertex yields the word $a\,c\,c\,r_1\,b\,r_2\,b\,a\,r_2\,r_1$ shown in \cref{fig:word-matrix}(b).

\subparagraph{Alternation.}
Two distinct edges $e$ and~$f$ of~$G^\ast$ \emph{alternate} if their places occur in the cyclic order $e, f, e, f$ in~$w$, that is, if on each of the two parts into which the two places of~$e$ divide the cyclic sequence there is exactly one place of~$f$.
In \cref{fig:word-matrix}(b), the tree edge~$r_2$ alternates with the cotree edges $a$ and~$b$, the tree edge~$r_1$ alternates with~$a$, and no other two edges alternate.
In terms of the arcs in the figure, two edges alternate if and only if their arcs would cross if both were drawn on the same side of the word.
The following lemma shows that the Euler-tour word encodes the fundamental matrix, and that the pattern of alternations is restricted, which we use in \cref{sec:sw-tww} to bound the twin-width.

\begin{lemma}[Alternation]\label{lem:sw-alternation}
  \begin{compactenum}[(i)]
  \item For each tree edge~$r$ and each cotree edge~$a$ we have $\mathbf{C}[r, a] = 1$, that is, $r \in \operatorname{cyc}(a)$, if and only if $r$ and~$a$ alternate.
  \item No two tree edges alternate and no two cotree edges alternate. In particular, no three edges alternate pairwise.
  \end{compactenum}
\end{lemma}
\Cref{lem:sw-alternation} is not new: the walk around the spanning tree and the resulting word are the construction with which de Fraysseix~\cite[Proposition~6]{Fraysseix81} shows that the bipartite graph that joins each tree edge of a planar graph to the cotree edges whose cycles contain it is a circle graph, that is, the crossing graph of chords of a circle.
De Fraysseix describes the construction as well known and does not give a formal proof; a detailed proof is contained in the proof of Proposition~49 of Brijder and Traldi~\cite{BrijderT16}.
Since these sources do not discuss loops and parallel edges, we give a proof.
\begin{proof}
  Let $r$ be a tree edge with half-edges $h$ and~$\overline{h}$.
  By \cref{lem:sw-tour}, the two places of~$r$ divide~$w$ into two parts, one of which consists of the half-edges other than~$\overline{h}$ at the vertices of~$T_{\overline{h}}$ and the other one of the half-edges other than~$h$ at the vertices of~$T_h$.
  Hence, an edge $e \neq r$ alternates with~$r$ if and only if one endpoint of~$e$ is in~$T_h$ and the other one is in~$T_{\overline{h}}$.

  (i): A cotree edge~$a$ has one endpoint in~$T_h$ and the other one in~$T_{\overline{h}}$ if and only if $a$ is not a loop and the path in~$T$ between the endpoints of~$a$ contains~$r$, that is, if and only if $r \in \operatorname{cyc}(a)$.

  (ii): A tree edge $r' \neq r$ is an edge of $T_h$ or of~$T_{\overline{h}}$ and thus has both endpoints in the same of these two trees.
  Hence, $r$ and~$r'$ do not alternate.

  For cotree edges we use the following geometric description of the walk.
  Let $N$ be the union of a small closed disk around each vertex of~$G^\ast$ and a narrow closed band along each tree edge, chosen small enough that the disks are pairwise disjoint, the bands are pairwise disjoint outside of the disks, and each cotree edge meets~$N$ only in a short initial segment of each of its two half-edges.
  Since $T$ is a tree, $N$ is homeomorphic to a closed disk, and its boundary~$\Gamma$ is a closed curve.
  Each cotree half-edge crosses~$\Gamma$ in exactly one point; we call it the \emph{mark} of the half-edge.
  Traverse~$\Gamma$ such that $N$ lies to the left.
  Along the disk of a vertex, the curve~$\Gamma$ passes the half-edges at this vertex in their counterclockwise order; it passes a cotree half-edge at its mark, and when it reaches a tree half-edge~$h$ it follows the band of this edge to the other endpoint and continues there with the half-edge after~$\overline{h}$.
  Comparing with the definition of~$\operatorname{succ}$, the marks occur along~$\Gamma$ in the same cyclic order as the cotree half-edges in~$w$.

  Now let $a$ and~$b$ be two distinct cotree edges.
  The parts of $a$ and~$b$ outside of the interior of~$N$ are two disjoint arcs, since distinct edges of a plane multigraph intersect at most in their endpoints, which are in the interior of~$N$.
  These arcs join the two marks of~$a$ and the two marks of~$b$, respectively, and apart from the marks they lie in the complement of~$N$.
  Viewing the plane as a sphere, the closure of the complement of~$N$ is a closed disk with boundary~$\Gamma$.
  By the Jordan curve theorem, the arc of~$a$ separates this disk into two parts, each of which contains one of the two parts into which the marks of~$a$ divide~$\Gamma$.
  Since the arc of~$b$ is connected and disjoint from the arc of~$a$, both marks of~$b$ are on the same of these two parts of~$\Gamma$.
  Hence, $a$ and~$b$ do not alternate.

  Finally, among any three edges there are two tree edges or two cotree edges, and so no three edges alternate pairwise.
\end{proof}

\subparagraph{The word structure.}
We now make the word accessible to first-order formulas.
We first introduce the relevant notation. 
A \emph{structure} consists of a finite set, its \emph{domain}, together with finitely many named relations on the domain; all structures in this paper have only unary and binary relations.
A \emph{first-order formula} over a structure is built from atomic formulas, which state that two variables are equal or that a tuple of variables is in one of the named relations, by means of the Boolean connectives and of existential and universal quantification over elements of the domain.
For a structure~$\mathbb{A}$, a formula $\varphi(x_1, \ldots, x_j)$ with free variables $x_1, \ldots, x_j$, and elements $u_1, \ldots, u_j$ of the domain, we write $\mathbb{A} \models \varphi(u_1, \ldots, u_j)$ if $\varphi$ holds in~$\mathbb{A}$ when each~$x_i$ is interpreted as~$u_i$.
A \emph{sentence} is a formula without free variables.

Now to our specifics.
The \emph{word structure} $\mathbb{W}$ has the set of places of~$w$ as its domain and the following relations.
\begin{compactitem}
\item A linear order~$<$ of the places that arises from cutting the cyclic sequence~$w$ at an arbitrary position; that is, $w$ consists of the places in increasing order, and the largest place is followed by the smallest one.
\item A symmetric binary relation $\mathsf{Pair}$ that relates the two places of each edge, that is, each half-edge~$h$ with~$\overline{h}$.
\item Unary relations $\mathsf{Tree}$ and $\mathsf{Missing}$ that contain the places of the tree edges and the places of the edges in the default~$D_\emptyset$, respectively.
\end{compactitem}
Each edge of~$G^\ast$, and thus each edge of~$G$, is represented by its two places.
The linear order, as opposed to only the relation between consecutive places, is what allows a formula to compare places that are far apart in the word.

\begin{lemma}[Definability in the word]\label{lem:sw-word-fo}
  There are first-order formulas $\mathsf{Succ}(x, y)$ and $\mathsf{Alt}(x, y)$ over~$\mathbb{W}$ such that for all places $x$ and~$y$ the following holds.
  \begin{compactenum}[(i)]
  \item $\mathbb{W} \models \mathsf{Succ}(x, y)$ if and only if $y = \operatorname{succ}(x)$, that is, $y$ follows~$x$ in the cyclic sequence~$w$.
  \item $\mathbb{W} \models \mathsf{Alt}(x, y)$ if and only if $x$ and~$y$ are places of two distinct edges that alternate.
  \end{compactenum}
  In particular, if $x$ is a place of a tree edge~$r$ and $y$ is a place of a cotree edge~$a$, then $\mathbb{W} \models \mathsf{Alt}(x, y)$ if and only if $\mathbf{C}[r, a] = 1$.
\end{lemma}
\begin{proof}
  (i): The place~$y$ follows~$x$ in~$w$ if and only if $y$ is the successor of~$x$ in the linear order or $x$ is the largest and $y$ the smallest place.
  We thus let
  \begin{align*}
    \mathsf{Succ}(x, y) \coloneqq {} & \bigl(x < y \wedge \neg \exists z\, (x < z \wedge z < y)\bigr) \\
    & {} \vee \bigl(\neg \exists z\, (x < z) \wedge \neg \exists z\, (z < y)\bigr).
  \end{align*}

  (ii): Two distinct edges $e$ and~$f$ alternate if and only if their four places occur in the linear order in the pattern $e, f, e, f$ or in the pattern $f, e, f, e$, because cutting the cyclic sequence~$w$ at an arbitrary position turns the cyclic order $e, f, e, f$ into one of these two patterns.
  To express this, we first name, for a given place~$x$, the two places of the edge that has~$x$ as one of its places, in their order: let
  \[
    \mathsf{Places}(x, x_1, x_2) \coloneqq \mathsf{Pair}(x_1, x_2) \wedge x_1 < x_2 \wedge (x = x_1 \vee x = x_2)
  \]
  state that $x_1 < x_2$ are the two places of one edge and that the place~$x$ is one of them.
  For each place~$x$ there is exactly one such pair of places $x_1$ and~$x_2$.
  We then let
  \begin{align*}
    \mathsf{Alt}(x, y) \coloneqq \exists x_1\, \exists x_2\, \exists y_1\, \exists y_2\, \Bigl(
    & \mathsf{Places}(x, x_1, x_2) \wedge \mathsf{Places}(y, y_1, y_2) \wedge {} \\
    & \bigl((x_1 < y_1 \wedge y_1 < x_2 \wedge x_2 < y_2) \vee {} \\
    & \phantom{\bigl(}(y_1 < x_1 \wedge x_1 < y_2 \wedge y_2 < x_2)\bigr)\Bigr).
  \end{align*}
  The two alternatives in the last two lines are the two patterns.
  Neither of them holds if $x$ and~$y$ are places of the same edge, since then $x_1 = y_1$.

  The last statement follows from~(ii) and \cref{lem:sw-alternation}.
\end{proof}

\subsection{The word structure has bounded twin-width}
\label{sec:sw-tww}

The word structure~$\mathbb{W}$ from \cref{sec:sw-word} is not sparse in any useful sense, since it contains a (dense) linear order, so the classical tractability results for first-order model checking on sparse structures~\cite{FrickG01,DvorakKT13,GroheKS17} do not apply.
We instead use twin-width: a first-order sentence can be evaluated efficiently on a structure that is given together with a contraction sequence of small width (\cref{thm:sw-fo-tww}).
What needs to be shown is that $\mathbb{W}$ has such a sequence and that it can be computed.
A priori this is not clear, because computing good contraction sequences is not known to be tractable in general.
For structures with a linear order, however, Bonnet et al.~\cite{BonnetGOSTT24} show that it suffices to exclude a certain grid-like pattern in a matrix that represents the structure (\cref{prop:sw-tww-alg}), and for~$\mathbb{W}$ this pattern would yield three edges that alternate pairwise, which do not exist by \cref{lem:sw-alternation} (\cref{lem:sw-grid}).
In \cref{sec:sw-owner} we will add further unary relations to~$\mathbb{W}$.
We therefore show all statements for an arbitrary \emph{expansion} of~$\mathbb{W}$ by unary relations, that is, a structure that arises from~$\mathbb{W}$ by adding finitely many unary relations.
The result of this subsection is \cref{cor:sw-mc}.

\subparagraph{Twin-width and model checking.}
The results that we use are stated for structures all of whose relations are binary; we call such a structure a \emph{binary structure}.
Let $\mathbb{A}$ be a binary structure with domain~$A$.
Two disjoint sets $X, Y \subseteq A$ are \emph{homogeneous} if for each relation~$E$ of~$\mathbb{A}$ either all or none of the pairs in $X \times Y$ are in~$E$, and either all or none of the pairs in $Y \times X$ are in~$E$.
A \emph{contraction sequence} of~$\mathbb{A}$ is a sequence $\mathcal{P}_{|A|}, \ldots, \mathcal{P}_1$ of partitions of~$A$ such that $\mathcal{P}_{|A|}$ consists of singletons, $\mathcal{P}_1 = \{A\}$, and each partition~$\mathcal{P}_i$ with $i < |A|$ arises from~$\mathcal{P}_{i + 1}$ by merging two parts.
Its \emph{width} is the smallest integer~$d$ such that in each of the partitions each part is homogeneous with all but at most $d$ of the other parts.
The \emph{twin-width} of~$\mathbb{A}$ is the smallest width of a contraction sequence of~$\mathbb{A}$.
A contraction sequence of width at most~$d$ is called a $d$-sequence or a sequence of $d$-contractions in the literature.

\begin{theorem}[Bonnet, Kim, Thomass\'e, and Watrigant~{\cite[Theorem~1.1]{BonnetKTW22}}]\label{thm:sw-fo-tww}
  There is a computable function~$g$ and an algorithm that, given a binary structure~$\mathbb{A}$ with $n$ elements, a contraction sequence of~$\mathbb{A}$ of width~$d$, and a first-order sentence~$\varphi$ over~$\mathbb{A}$, decides in $g(d, |\varphi|) \cdot n$ time whether $\mathbb{A} \models \varphi$.
\end{theorem}

Our structures have unary relations.
To apply \cref{thm:sw-fo-tww} and the results below without further ado, we replace them by binary relations as follows.
Let $\mathbb{A}$ be a structure with at least two elements that has a linear order~$<$ among its relations, and for each element~$x$ let $\operatorname{succ}(x)$ denote the element that follows~$x$ in the order if $x$ is not the largest element, and the smallest element otherwise.
For the word structure this is the map $\operatorname{succ}$ from \cref{sec:sw-word}.
The \emph{binary version}~$\mathbb{A}^{\to}$ of~$\mathbb{A}$ arises from~$\mathbb{A}$ by replacing each unary relation~$U$ by the binary relation
\[
  U^{\to} \coloneqq \{(x, \operatorname{succ}(x)) \mid x \in U\}.
\]
Since each element~$x$ occurs as a first entry of a pair in~$U^{\to}$ if and only if $x \in U$, replacing each atomic formula $U(x)$ in a formula~$\varphi$ over~$\mathbb{A}$ by $\exists y\, U^{\to}(x, y)$, for a variable~$y$ that does not occur in~$\varphi$, yields a formula~$\varphi^{\to}$ over~$\mathbb{A}^{\to}$ that is equivalent to~$\varphi$:
for all elements $u_1, \ldots, u_j$ we have $\mathbb{A} \models \varphi(u_1, \ldots, u_j)$ if and only if $\mathbb{A}^{\to} \models \varphi^{\to}(u_1, \ldots, u_j)$.
We choose this way of encoding a unary relation because it only relates consecutive elements, which will not interfere with our twin-width bound, that is, with the argument of \cref{lem:sw-grid}.

\subparagraph{Excluding a grid yields a contraction sequence.}
Let $\mathbb{A}$ be a binary structure whose relations are a linear order~$<$ and further relations $E_1, \ldots, E_q$, and let $x_1 < x_2 < \dots < x_N$ be its elements.
The \emph{matrix encoding} of~$\mathbb{A}$ is the $N \times N$ matrix whose entry in row~$i$ and column~$j$ is the vector $(b_1, \ldots, b_q) \in \{-1, 0, 1, 2\}^q$ where, for each $\ell \in \{1, \ldots, q\}$, we have $b_\ell = 2$ if both $(x_i, x_j)$ and $(x_j, x_i)$ are in~$E_\ell$, $b_\ell = 1$ if only $(x_i, x_j)$ is in~$E_\ell$, $b_\ell = -1$ if only $(x_j, x_i)$ is in~$E_\ell$, and $b_\ell = 0$ if neither is.
Thus, the order is represented by the order of the rows and columns, and an entry is the zero vector if and only if the two elements are unrelated by $E_1, \ldots, E_q$.
A \emph{division} of a matrix is a pair of a partition of its rows into nonempty sets of consecutive rows, the \emph{row parts}, and a partition of its columns into nonempty sets of consecutive columns, the \emph{column parts}.
For a row part~$R$ and a column part~$C$, the submatrix that consists of the entries in row~$r$ and column~$c$ for all $r \in R$ and $c \in C$ is a \emph{zone} of the division.
A \emph{$k$-division} is a division with exactly $k$ row parts $R_1, \ldots, R_k$ and exactly $k$ column parts $C_1, \ldots, C_k$, both numbered in increasing order.
A \emph{rank-$k$ division} is a $k$-division in which each zone has at least $k$ pairwise distinct rows or at least $k$ pairwise distinct columns.

\begin{proposition}\label{prop:sw-tww-alg}
  There are computable functions $d$ and~$g$ and an algorithm that, given a binary structure~$\mathbb{A}$ with $n$ elements whose relations are a linear order and $q$ further relations and whose matrix encoding has no rank-$k$ division, computes in $g(q, k) \cdot n^{O(1)}$ time a contraction sequence of~$\mathbb{A}$ of width at most $d(q, k)$.
\end{proposition}
\begin{proof}
  This is a combination of two results of Bonnet et al.~\cite{BonnetGOSTT24}, which are formulated in terms of the following notion.
  For a positive integer~$r$, a division is \emph{$r$-rich} if for each row part~$R$ and each set of at most $r$ column parts, the submatrix that consists of the rows in~$R$ and the columns outside of these column parts has at least $r$ pairwise distinct rows, and if the same holds with the roles of rows and columns exchanged.
  The numbers of row parts and of column parts of an $r$-rich division may differ.
  Note that an $r'$-rich division with $r' \geq r$ is also $r$-rich.

  Let $M$ be the matrix encoding of~$\mathbb{A}$; its entries are from an alphabet of size $\alpha \coloneqq 4^q$.
  First, there is a computable function $\kappa(\alpha, k)$ such that each matrix over an alphabet of size~$\alpha$ that has a $\kappa(\alpha, k)$-rich division has a rank-$k$ division~\cite[Theorem~23]{BonnetGOSTT24}.
  Hence, $M$ has no $\kappa(\alpha, k)$-rich division.
  Second, there is an algorithm that, given~$\mathbb{A}$ and an integer~$k'$, in time bounded by a computable function of $\alpha$ and~$k'$ times a polynomial in~$n$ either outputs a contraction sequence of~$\mathbb{A}$ whose width is bounded by a computable function of $\alpha$ and~$k'$ or a $2 k' (k' + 1)$-rich division of~$M$ \cite[Theorem~7]{BonnetGOSTT24}.
  We run this algorithm with the smallest integer~$k'$ such that $2 k' (k' + 1) \geq \kappa(\alpha, k)$.
  It cannot output a $2 k' (k' + 1)$-rich division, because this would be a $\kappa(\alpha, k)$-rich division of~$M$, and thus outputs a contraction sequence.
\end{proof}

\subparagraph{The word structure contains no grid.}
It remains to exclude rank divisions in the matrix encoding of the binary version of the word structure.
The idea is that a zone that is far from the diagonal of the matrix can only be nonconstant (contain different column vectors) if it contains an entry for a pair of places of the same edge, and that three such zones in suitable positions yield three edges that alternate pairwise.

\begin{lemma}\label{lem:sw-grid}
  Let $\mathbb{W}'$ be an expansion of the word structure~$\mathbb{W}$ by unary relations.
  Then the matrix encoding of the binary version of~$\mathbb{W}'$ has no rank-$6$ division.
\end{lemma}
\begin{proof}
  Let $M$ be the matrix encoding of $\mathbb{W}'$; its rows and its columns correspond to the places in increasing order.
  For two sets $X$ and~$Y$ of places we write $X < Y$ if each place in~$X$ is smaller than each place in~$Y$.
  Suppose for a contradiction that $M$ has a rank-$6$ division with row parts $R_1 < \dots < R_6$ and column parts $C_1 < \dots < C_6$, which we view as sets of places.

  We claim that $R_3 < C_4$ or $C_3 < R_4$ (i.e., all places in these sets satisfy the corresponding inequality).
  Suppose that $R_3 < C_4$ does not hold, that is, there are places $x \in R_3$ and $y \in C_4$ with $y \leq x$.
  Let $y' \in C_3$ and $x' \in R_4$.
  Then $y' < y$ because $C_3 < C_4$, and $x < x'$ because $R_3 < R_4$.
  Thus, $y' < y \leq x < x'$.
  Since $y'$ and~$x'$ were chosen arbitrarily, $C_3 < R_4$, which shows the claim.

  Suppose first that $R_3 < C_4$ and thus $R_1 < R_2 < R_3 < C_4 < C_5 < C_6$.
  Let $i \in \{1, 2, 3\}$ and let $Z_i$ be the zone of the division for the row part~$R_i$ and the column part~$C_{i + 3}$.
  For each place $x \in R_i$ and each place $y \in C_{i + 3}$ there is a place that is larger than~$x$ and smaller than~$y$, a place that is smaller than~$x$ or larger than~$y$, and $x < y$.
  Hence, $y \neq \operatorname{succ}(x)$ and $x \neq \operatorname{succ}(y)$, and so the pairs $(x, y)$ and $(y, x)$ are in none of the relations~$U^{\to}$ that replace the unary relations.
  The entry of~$Z_i$ in row~$x$ and column~$y$ is thus the zero vector unless $x$ and~$y$ are related by~$\mathsf{Pair}$.
  Since the division is a rank-$6$ division, $Z_i$ has at least six pairwise distinct rows or at least six pairwise distinct columns. Hence, the entries of~$Z_i$ are not all equal, and so there are places $x_i \in R_i$ and $y_i \in C_{i + 3}$ that are related by~$\mathsf{Pair}$, that is, the two places of an edge~$e_i$.
  We have $x_1 < x_2 < x_3 < y_1 < y_2 < y_3$.
  Hence, the edges $e_1$, $e_2$, and~$e_3$ are pairwise distinct and alternate pairwise, which contradicts \cref{lem:sw-alternation}.

  If $C_3 < R_4$, then the same argument applies to the zones for the row part~$R_{i + 3}$ and the column part~$C_i$ for $i \in \{1, 2, 3\}$, with the roles of rows and columns exchanged.
\end{proof}

\begin{corollary}\label{cor:sw-mc}
  There is a computable function~$g$ and an algorithm that, given an expansion~$\mathbb{W}'$ of the word structure~$\mathbb{W}$ by $h$ unary relations and a first-order sentence~$\varphi$ over~$\mathbb{W}'$, decides in $g(h, |\varphi|) \cdot n^{O(1)}$ time whether $\mathbb{W}' \models \varphi$, where $n$ is the number of places.
\end{corollary}
\begin{proof}
  The binary version of~$\mathbb{W}'$ has, apart from the linear order, the relation~$\mathsf{Pair}$ and $h + 2$ relations that replace the unary relations $\mathsf{Tree}$ and~$\mathsf{Missing}$ and the $h$ added ones.
  By \cref{lem:sw-grid}, its matrix encoding has no rank-$6$ division.
  Hence, by \cref{prop:sw-tww-alg}, we can compute a contraction sequence of the binary version of~$\mathbb{W}'$ whose width is bounded by a computable function of~$h$ in time bounded by a computable function of~$h$ times a polynomial in~$n$.
  We then apply the algorithm of \cref{thm:sw-fo-tww} to the binary version of~$\mathbb{W}'$, this contraction sequence, and the sentence~$\varphi^{\to}$, which is equivalent to~$\varphi$ and at most a constant factor longer.
\end{proof}

\subsection{Recovering switches from the embedding}
\label{sec:sw-owner}

To apply the rank condition on connectivity from \cref{cor:sw-criterion}, a first-order sentence has to determine the sets~$D^t_\onset$ of missing edges from the switches that are turned on.
For this it needs to know which switch owns which edge and at which time steps an edge is an on-edge of its owner.
The word structure~$\mathbb{W}$ from \cref{sec:sw-word} contains no information about the switches.
Adding one element to the domain of the structure for each switch, related to its edges, would settle this, but we have no control over the twin-width of the resulting structure.
In this subsection we instead encode the switches by unary relations only, which are covered by the model-checking algorithm of \cref{cor:sw-mc}.
The idea (as outlined in the beginning of the section) is as follows.
The word retains the embedding of~$G$, and so a first-order formula can move from an edge of~$G$ to the other edges at each of its two endpoints (\cref{lem:sw-ports,lem:sw-navigation} below).
Since each switch is connected and has size at most~$c$ and since $G$ has maximum degree at most~$\Delta$, a bounded number of such moves leads from one edge of a switch to each other edge of the switch.
We thus mark one place of each switch with a description of these moves, of which there are boundedly many, and a formula recovers the edges of the switch from the marked place (\cref{lem:sw-owner}).
This subsection is the only place in the proof of \cref{thm:tgcs-fpt} where the degree bound and the connectedness of the switches are used.

\begin{figure}[t]
  \centering
  \includegraphics{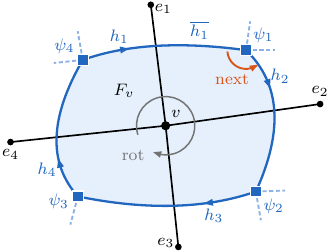}
  \caption{The places at a vertex~$v$ of degree four of the footprint.
    The dual edges $e_1^\ast, \ldots, e_4^\ast$ (blue) bound the face~$F_v$ of the dual (shaded); squares are vertices of the dual and dashed lines indicate further half-edges at them.
    The place~$h_i$ is the half-edge of~$e_i^\ast$ that is marked with an arrowhead.
    Traversing~$e_i^\ast$ in the direction of the arrowhead keeps~$F_v$ to the right, and so the incidence of~$h_i$ is $(e_i, v)$.
    At~$\psi_1$, the half-edge that follows~$\overline{h_1}$ counterclockwise is~$h_2$, that is, $\operatorname{rot}(h_1) = \operatorname{next}(\overline{h_1}) = h_2$.
    Repeating~$\operatorname{rot}$ passes through $h_1, \ldots, h_4$ and returns to~$h_1$.}
  \label{fig:rotation}
\end{figure}

\subparagraph{Places and incidences.}
We say that a place is a place of an edge~$e$ of~$G$ if it is a half-edge of the dual edge~$e^\ast$.
An \emph{incidence} of~$G$ is a pair $(e, v)$ of an edge~$e$ of~$G$ and an endpoint~$v$ of~$e$; it is an incidence \emph{at}~$v$.
Since the edges of the switches are sets of two vertices, $G$ has no loops, and so each edge of~$G$ has exactly two incidences and there are exactly $\deg_G(v)$ incidences at each vertex~$v$.
We now match the two places of each edge with its two incidences.

Recall from \cref{sec:sw-dual} that $G^\ast$ is embedded as a plane dual of~$G$: each edge~$e^\ast$ crosses~$e$ in exactly one point, and $G$ and~$G^\ast$ have no further points in common.
Then $G$ is in turn a plane dual of~$G^\ast$~\cite[Section~4.6]{Diestel05}; in particular, each face of~$G^\ast$ contains exactly one vertex of~$G$.
For a vertex~$v$ of~$G$ let $F_v$ denote the face of~$G^\ast$ that contains~$v$.
Let $e$ be an edge of~$G$ with endpoints $u$ and~$v$.
The crossing point with~$e^\ast$ divides~$e$ into two parts, which meet~$G^\ast$ in no further point and thus lie in $F_u$ and in~$F_v$, respectively.
Hence, $F_u$ and~$F_v$ are the faces of~$G^\ast$ on the two sides of~$e^\ast$, and $F_u \neq F_v$ because $u \neq v$.
Now let $h$ be a half-edge of~$e^\ast$ and traverse~$e^\ast$ from the vertex of~$h$ to the vertex of~$\overline{h}$.
If $F_v$ lies to the right of~$e^\ast$ in this traversal, then we call $(e, v)$ the \emph{incidence of}~$h$, and otherwise $(e, u)$.
Traversing~$e^\ast$ in the opposite direction exchanges its two sides.
See \cref{fig:rotation} for an illustration.
Hence, the incidences of $h$ and~$\overline{h}$ are the two incidences of~$e$, and mapping each place to its incidence is a bijection between the places and the incidences of~$G$.

Passing from~$h$ to~$\overline{h}$ thus changes the endpoint and keeps the edge.
The following map keeps the endpoint and changes the edge: for each half-edge~$h$ of~$G^\ast$ let
\[
  \operatorname{rot}(h) \coloneqq \operatorname{next}(\overline{h}).
\]
In \cref{fig:rotation}, for example, $\operatorname{rot}$ maps $h_1$ to~$h_2$, $h_2$ to~$h_3$, $h_3$ to~$h_4$, and $h_4$ back to~$h_1$.
(Recall that $\operatorname{next}(g)$ for a half edge $g$ selects the next half-edge in the cyclic order of its vertex.)

\begin{lemma}[Rotation]\label{lem:sw-ports}
  Let $v$ be a vertex of~$G$ and let $h$ be a place whose incidence is at~$v$.
  Then the places $h, \operatorname{rot}(h), \operatorname{rot}(\operatorname{rot}(h)), \ldots$ that are obtained from~$h$ by repeatedly applying~$\operatorname{rot}$ all have their incidence at~$v$, and the first $\deg_G(v)$ of them are exactly the places whose incidence is at~$v$.
\end{lemma}
\begin{proof}
  By the above, an edge of~$G^\ast$ is on the boundary of the face~$F_v$ if and only if it is the dual of an edge of~$G$ at~$v$, and $F_v$ lies on exactly one side of each such edge.
  Since $G^\ast$ is connected, the boundary of~$F_v$ is traversed by a single closed walk that keeps~$F_v$ to its right.
  This walk traverses each edge~$e^\ast$ on the boundary exactly once, namely in the direction in which $F_v$ lies to the right.
  By the definition of the incidence of a place, this is the direction from the vertex of~$g$ to the vertex of~$\overline{g}$, where $g$ is the place of~$e$ whose incidence is $(e, v)$.
  We say that the walk traverses~$g$.
  The walk thus traverses exactly the places whose incidence is at~$v$, each of them once, and there are $\deg_G(v)$ such places.

  It remains to show that after traversing a place~$g$ the walk traverses~$\operatorname{rot}(g)$.
  After traversing~$g$, the walk arrives at the vertex~$\psi$ of~$\overline{g}$ through the half-edge~$\overline{g}$.
  The face~$F_v$ contains all points close to~$\psi$ that lie in the angle between~$\overline{g}$ and the half-edge at~$\psi$ that is reached first when turning to the right.
  Turning to the right when arriving through~$\overline{g}$ means passing the half-edges at~$\psi$ in counterclockwise order, starting from~$\overline{g}$.
  Hence, this half-edge is $\operatorname{next}(\overline{g}) = \operatorname{rot}(g)$, and the walk continues along it, because it follows the boundary of~$F_v$ with $F_v$ to its right.
\end{proof}

\subparagraph{Navigation.}
A \emph{navigation word} is a finite word over the two letters $\mathsf{rot}$ and~$\mathsf{flip}$.
For a navigation word~$u$ and a place~$h$, let $u(h)$ denote the place that is obtained from~$h$ by applying the letters of~$u$ from left to right, where the letter~$\mathsf{rot}$ replaces the current place~$g$ by~$\operatorname{rot}(g)$ and the letter~$\mathsf{flip}$ replaces it by~$\overline{g}$.
In terms of incidences, $\mathsf{flip}$ moves from an incidence $(e, v)$ to the incidence of~$e$ at its other endpoint, and by \cref{lem:sw-ports} repeating~$\mathsf{rot}$ moves from $(e, v)$ through all incidences at~$v$.

\begin{lemma}[Navigation]\label{lem:sw-navigation}
  \begin{compactenum}[(i)]
  \item For each navigation word~$u$ there is a first-order formula $\mathsf{Follow}_u(x, y)$ over~$\mathbb{W}$, which can be computed from~$u$, such that for all places $x$ and~$y$ we have $\mathbb{W} \models \mathsf{Follow}_u(x, y)$ if and only if $y = u(x)$.
  \item For each switch $s \in \switches$ and all places $x$ and~$y$ of edges of~$G$ that are owned by~$s$ there is a navigation word~$u$ of length at most~$c \cdot \Delta$ such that $y = u(x)$.
  \end{compactenum}
\end{lemma}
\begin{proof}
  (i): Let
  \[
    \mathsf{Rot}(x, y) \coloneqq \bigl(\mathsf{Tree}(x) \wedge \mathsf{Succ}(x, y)\bigr) \vee \bigl(\neg \mathsf{Tree}(x) \wedge \exists z\, (\mathsf{Pair}(x, z) \wedge \mathsf{Succ}(z, y))\bigr),
  \]
  where $\mathsf{Succ}$ is the formula from \cref{lem:sw-word-fo}.
  Then $\mathbb{W} \models \mathsf{Rot}(x, y)$ if and only if $y = \operatorname{rot}(x)$:
  If $x$ is a tree half-edge, then $\operatorname{succ}(x) = \operatorname{next}(\overline{x}) = \operatorname{rot}(x)$ by the definition of~$\operatorname{succ}$.
  If $x$ is a cotree half-edge, then so is~$\overline{x}$, and thus $\operatorname{succ}(\overline{x}) = \operatorname{next}(\overline{x}) = \operatorname{rot}(x)$.
  We define $\mathsf{Follow}_u$ by induction on the length of~$u$.
  For the empty word, $\mathsf{Follow}_u(x, y)$ is the formula $x = y$.
  For a navigation word~$u$ we let
  \begin{align*}
    \mathsf{Follow}_{u\,\mathsf{rot}}(x, y) & \coloneqq \exists z\, (\mathsf{Follow}_u(x, z) \wedge \mathsf{Rot}(z, y)) \text{ and} \\
    \mathsf{Follow}_{u\,\mathsf{flip}}(x, y) & \coloneqq \exists z\, (\mathsf{Follow}_u(x, z) \wedge \mathsf{Pair}(z, y)).
  \end{align*}

  (ii): Let $x$ be a place of~$e$ and $y$ a place of~$e'$, where $e$ and~$e'$ are owned by~$s$.
  Since $s$ is connected and owns at most $c$ edges, there is a sequence $e = e_0, e_1, \ldots, e_m = e'$ of pairwise distinct edges that are owned by~$s$ such that $m \leq c - 1$ and such that $e_{i - 1}$ and~$e_i$ have a common endpoint~$v_i$ for each $i \in \{1, \ldots, m\}$.
  We construct~$u$ step by step such that after step~$i$ the current place is a place of~$e_i$; initially, the current place is~$x$.
  In step~$i \in \{1, \ldots, m\}$, the current place is a place of~$e_{i - 1}$.
  If its incidence is not $(e_{i - 1}, v_i)$, then we append the letter~$\mathsf{flip}$; afterwards the incidence of the current place is $(e_{i - 1}, v_i)$.
  By \cref{lem:sw-ports}, appending the letter~$\mathsf{rot}$ at most $\deg_G(v_i) - 1 \leq \Delta - 1$ times leads to the place with incidence $(e_i, v_i)$.
  After step~$m$ the current place is a place of~$e'$, that is, it is $y$ or~$\overline{y}$; in the latter case we append one more letter~$\mathsf{flip}$.
  In total, $u$ has length at most $(c - 1) \cdot \Delta + 1 \leq c \cdot \Delta$.
\end{proof}

\subparagraph{Templates.}
We now use navigation words to tell a formula which edges belong to which switch, using only unary relations.
By \cref{lem:sw-navigation}, all places of the edges that a switch owns can be reached from a single one of these places by navigation words of bounded length.
It thus suffices to mark, for each switch, one such place with the list of the navigation words that lead from it to the edges of the switch, together with the time steps at which each of these edges is an on-edge.
We call such a list a template.
Since the navigation words have bounded length and a switch owns at most $c$ edges, there are boundedly many templates, and so we can afford one unary relation for each of them; a formula that is given a marked place then finds the edges of the switch by following the navigation words in the template (\cref{lem:sw-owner}).
The formal definitions are as follows.

A switch that owns no edge of~$G$ has no influence on the realized graphs and has no place that could be marked; we remove such switches from~$H$.
A \emph{template} is a set of at most $c$ pairs $(u, \chi)$ of a navigation word~$u$ of length at most~$c \cdot \Delta$ and a set $\chi \subseteq \{1, \ldots, \tau\}$ of time steps.
Let $\Theta$ denote the set of all templates; it is finite, and its size is bounded by a computable function of $\Delta$, $c$, and~$\tau$.

For each switch $s \in \switches$ we choose one place of one edge owned by~$s$ as the \emph{representative}~$x_s$ of~$s$.
Since each edge of~$G$ has exactly one owner, distinct switches have distinct representatives.
For each edge~$e$ of~$G$ that is owned by~$s$ we choose a navigation word~$u_e$ of length at most~$c \cdot \Delta$ such that $u_e(x_s)$ is a place of~$e$; such a word exists by \cref{lem:sw-navigation} and can be found by trying all navigation words of length at most~$c \cdot \Delta$.
The \emph{template of}~$s$ is the set~$\theta_s$ of the pairs $(u_e, \chi_e)$ over all edges~$e$ of~$G$ that are owned by~$s$, where $\chi_e$ is the set of time steps at which $e$ is an on-edge of~$s$.
Thus, the template of~$s$ describes how to reach each edge of~$s$ from the representative and at which time steps this edge is an on-edge of~$s$.
Whether the edge is an off-edge of~$s$ is recorded by the relation~$\mathsf{Missing}$ of~$\mathbb{W}$ and is not part of the template.

Let $\mathbb{W}^+$ be the expansion of~$\mathbb{W}$ by one unary relation~$\mathsf{T}_\theta$ for each template $\theta \in \Theta$, where $\mathsf{T}_\theta$ contains the representatives of the switches whose template is~$\theta$.
Each place is thus in at most one of these relations.
The structure~$\mathbb{W}^+$ can be computed in time bounded by a computable function of $\Delta$, $c$, and~$\tau$ times a polynomial in the size of~$H$.

\begin{lemma}[Ownership]\label{lem:sw-owner}
  There are first-order formulas $\mathsf{Rep}(x)$, $\mathsf{Own}(x, y)$, and $\mathsf{On}_t(x, y)$ for $t \in \{1, \ldots, \tau\}$ over~$\mathbb{W}^+$, which can be computed from $\Delta$, $c$, and~$\tau$, such that for all places $x$ and~$y$ the following holds.
  \begin{compactenum}[(i)]
  \item $\mathbb{W}^+ \models \mathsf{Rep}(x)$ if and only if $x$ is the representative of a switch.
  \item If $x$ is the representative of a switch~$s$, then $\mathbb{W}^+ \models \mathsf{Own}(x, y)$ if and only if $y$ is a place of an edge of~$G$ that is owned by~$s$.
  \item If $x$ is the representative of a switch~$s$, then $\mathbb{W}^+ \models \mathsf{On}_t(x, y)$ if and only if $y$ is a place of an edge of~$G$ that is an on-edge of~$s$ at time step~$t$.
  \end{compactenum}
\end{lemma}
\begin{proof}
  Let $\mathsf{Rep}(x) \coloneqq \bigvee_{\theta \in \Theta} \mathsf{T}_\theta(x)$, which shows~(i).
  For a navigation word~$u$ let
  \[
    \mathsf{Reach}_u(x, y) \coloneqq \exists z\, \bigl(\mathsf{Follow}_u(x, z) \wedge (y = z \vee \mathsf{Pair}(z, y))\bigr)
  \]
  with the formula $\mathsf{Follow}_u$ from \cref{lem:sw-navigation}; it states that $y$ is a place of the edge that has $u(x)$ as one of its places.
  We let
  \begin{align*}
    \mathsf{Own}(x, y) & \coloneqq \bigvee_{\theta \in \Theta} \Bigl(\mathsf{T}_\theta(x) \wedge \bigvee_{(u, \chi) \in \theta} \mathsf{Reach}_u(x, y)\Bigr) \text{ and} \\
    \mathsf{On}_t(x, y) & \coloneqq \bigvee_{\theta \in \Theta} \Bigl(\mathsf{T}_\theta(x) \wedge \bigvee_{(u, \chi) \in \theta \colon t \in \chi} \mathsf{Reach}_u(x, y)\Bigr).
  \end{align*}
  Let $x$ be the representative of a switch~$s$.
  Then $\mathsf{T}_\theta(x)$ holds exactly for $\theta = \theta_s$.
  By the choice of~$\theta_s$, the places $u(x)$ over all pairs $(u, \chi) \in \theta_s$ are places of exactly the edges that are owned by~$s$, which shows~(ii).
  Moreover, a pair $(u, \chi) \in \theta_s$ for which $u(x)$ is a place of an edge~$e$ is the pair $(u_e, \chi_e)$ that was chosen for~$e$, because distinct edges have distinct places and thus distinct navigation words.
  Hence, $t \in \chi$ if and only if $e$ is an on-edge of~$s$ at time step~$t$, which shows~(iii).
\end{proof}

\subsection{The sentence and the proof of \cref{thm:tgcs-fpt}}
\label{sec:sw-sentence}

We now assemble the first-order sentence that expresses that $(H, p)$ is a yes-instance and prove \cref{thm:tgcs-fpt}.
The sentence is evaluated in the structure~$\mathbb{W}^+$ from \cref{sec:sw-owner}, that is, the word structure with the template relations.
It guesses the representatives of at most $p$ switches, which stand for the set~\onset\ of switches that are turned on.
From the representatives it determines the edges that are missing under~\onset\ at each time step (\cref{lem:sw-missing} below).
Then, for each time step separately, it guesses a certificate that the realized graph is connected, namely a nonsingular square submatrix of the fundamental matrix~$\mathbf{C}$ as in \cref{cor:sw-criterion} (\cref{lem:sw-conn}).
Throughout, we write $\bar{x}$ for a tuple $(x_1, \ldots, x_\ell)$ of variables or places, where $\ell$ is clear from the context.

\subparagraph{The missing edges.}
Recall from \cref{sec:sw-dual} that an edge of~$G$ is missing under~\onset\ at time step~$t$ if it is not in~$E^t_\onset$, that is, if its dual edge is in~$D^t_\onset$.

\begin{lemma}[Missing edges]\label{lem:sw-missing}
  For each $\ell \in \{0, \ldots, p\}$ and each $t \in \{1, \ldots, \tau\}$ there is a first-order formula $\mathsf{Miss}^t_\ell(\bar{x}, y)$ over~$\mathbb{W}^+$, which can be computed from $\ell$, $t$, $\Delta$, $c$, and~$\tau$, with the following property.
  If $x_1, \ldots, x_\ell$ are the representatives of the switches in a set $\onset \subseteq \switches$ with $|\onset| = \ell$, then for each place~$y$ we have $\mathbb{W}^+ \models \mathsf{Miss}^t_\ell(\bar{x}, y)$ if and only if $y$ is a place of an edge of~$G$ that is missing under~\onset\ at time step~$t$.
\end{lemma}
\begin{proof}
  With the formulas $\mathsf{Own}$ and~$\mathsf{On}_t$ from \cref{lem:sw-owner} let
  \[
    \mathsf{Miss}^t_\ell(\bar{x}, y) \coloneqq \Bigl(\bigvee_{i = 1}^{\ell} \mathsf{Own}(x_i, y) \wedge \neg \bigvee_{i = 1}^{\ell} \mathsf{On}_t(x_i, y)\Bigr) \vee \Bigl(\neg \bigvee_{i = 1}^{\ell} \mathsf{Own}(x_i, y) \wedge \mathsf{Missing}(y)\Bigr).
  \]
  Let $x_1, \ldots, x_\ell$ be the representatives of the switches $s_1, \ldots, s_\ell$ in~\onset, let $y$ be a place of an edge~$e$ of~$G$, and let $s$ be the owner of~$e$.
  By \cref{lem:sw-owner}, $\mathsf{Own}(x_i, y)$ holds if and only if $s = s_i$, and $\mathsf{On}_t(x_i, y)$ holds if and only if $s = s_i$ and $e$ is an on-edge of~$s$ at time step~$t$.

  If $s \in \onset$, then $\mathsf{Own}(x_i, y)$ holds for some~$i$, and $e$ is missing under~\onset\ at time step~$t$ if and only if $e$ is not an on-edge of~$s$ at time step~$t$, that is, if and only if $\mathsf{On}_t(x_i, y)$ holds for no~$i$.
  If $s \notin \onset$, then $\mathsf{Own}(x_i, y)$ holds for no~$i$, and $e$ is missing under~\onset\ at time step~$t$ if and only if $e$ is not an off-edge of~$s$.
  This is the case if and only if $e$ is not in~$E_\emptyset$, that is, if and only if $e^\ast$ is in the default~$D_\emptyset$, which is equivalent to $\mathsf{Missing}(y)$ by the definition of~$\mathbb{W}$.
\end{proof}

\subparagraph{Connectivity at one time step.}
We next express the rank criterion for a single time step.

\begin{lemma}[Connectivity at one time step]\label{lem:sw-conn}
  For each $\ell \in \{0, \ldots, p\}$ and each $t \in \{1, \ldots, \tau\}$ there is a first-order formula $\mathsf{Conn}^t_\ell(\bar{x})$ over~$\mathbb{W}^+$, which can be computed from $\ell$, $t$, $p$, $\Delta$, $c$, and~$\tau$, with the following property.
  If $x_1, \ldots, x_\ell$ are the representatives of the switches in a set $\onset \subseteq \switches$ with $|\onset| = \ell$, then $\mathbb{W}^+ \models \mathsf{Conn}^t_\ell(\bar{x})$ if and only if $H^t_\onset$ is connected.
\end{lemma}
\begin{proof}
  The formula states that for some $j \leq 2 c \cdot p$ there are places $a_1, \ldots, a_j$ of the cotree edges that are missing and places $r_1, \ldots, r_j$ of tree edges that are not missing such that the corresponding $j \times j$ submatrix of~$\mathbf{C}$ is nonsingular.
  We define it in three parts.
  For $j \geq 0$, the first part states that $a_1, \ldots, a_j$ are places of pairwise distinct missing cotree edges and that each missing cotree edge has a place among them:
  \begin{align*}
    \mathsf{Cols}_j(\bar{x}, a_1, \ldots, a_j) \coloneqq {}
    & \bigwedge_{i = 1}^{j} \bigl(\neg \mathsf{Tree}(a_i) \wedge \mathsf{Miss}^t_\ell(\bar{x}, a_i)\bigr) \wedge \bigwedge_{1 \leq i < i' \leq j} \bigl(a_i \neq a_{i'} \wedge \neg \mathsf{Pair}(a_i, a_{i'})\bigr) \\
    & {} \wedge \forall y\, \Bigl(\bigl(\neg \mathsf{Tree}(y) \wedge \mathsf{Miss}^t_\ell(\bar{x}, y)\bigr) \rightarrow \bigvee_{i = 1}^{j} \bigl(y = a_i \vee \mathsf{Pair}(y, a_i)\bigr)\Bigr).
  \end{align*}
  The second part states that $r_1, \ldots, r_j$ are places of tree edges that are not missing:
  \[
    \mathsf{Rows}_j(\bar{x}, r_1, \ldots, r_j) \coloneqq \bigwedge_{i = 1}^{j} \bigl(\mathsf{Tree}(r_i) \wedge \neg \mathsf{Miss}^t_\ell(\bar{x}, r_i)\bigr).
  \]
  The third part states that the matrix with the entries $\mathbf{C}[r_i, a_{i'}]$, which the formula~$\mathsf{Alt}$ from \cref{lem:sw-word-fo} reads from the word, is nonsingular.
  Let $\mathcal{B}_j$ be the set of nonsingular $j \times j$ matrices over~$\mathbb{F}_2$, where $\mathcal{B}_0$ consists of the empty matrix, and let
  \[
    \mathsf{NonSing}_j(r_1, \ldots, r_j, a_1, \ldots, a_j) \coloneqq \bigvee_{B \in \mathcal{B}_j} \Bigl(\bigwedge_{i, i' \colon B[i, i'] = 1} \mathsf{Alt}(r_i, a_{i'}) \wedge \bigwedge_{i, i' \colon B[i, i'] = 0} \neg \mathsf{Alt}(r_i, a_{i'})\Bigr).
  \]
  Finally, let
  \[
    \mathsf{Conn}^t_\ell(\bar{x}) \coloneqq \bigvee_{j = 0}^{2 c \cdot p} \exists a_1 \ldots \exists a_j\, \exists r_1 \ldots \exists r_j\, \bigl(\mathsf{Cols}_j \wedge \mathsf{Rows}_j \wedge \mathsf{NonSing}_j\bigr),
  \]
  where we omitted the arguments of the three parts.

  To show that this formula is as required, let $x_1, \ldots, x_\ell$ be the representatives of the switches in a set~\onset\ with $|\onset| = \ell$ and let $D \coloneqq D^t_\onset$.
  By \cref{lem:sw-missing}, $\mathsf{Miss}^t_\ell(\bar{x}, y)$ holds if and only if $y$ is a place of an edge of~$G^\ast$ in~$D$.
  Hence, $\mathsf{Cols}_j$ holds if and only if $|D \setminus T| = j$ and $a_1, \ldots, a_j$ are places of the $j$ edges in $D \setminus T$, one place of each edge, and $\mathsf{Rows}_j$ holds if and only if $r_1, \ldots, r_j$ are places of edges in $T \setminus D$.
  If both hold, then by \cref{lem:sw-word-fo} the formula $\mathsf{Alt}(r_i, a_{i'})$ holds if and only if the entry of~$\mathbf{C}$ in the row of the edge of~$r_i$ and the column of the edge of~$a_{i'}$ is~$1$, and so $\mathsf{NonSing}_j$ holds if and only if the $j \times j$ matrix of these entries is nonsingular.
  Note that the rows of a nonsingular matrix are pairwise distinct, and so in this case $r_1, \ldots, r_j$ are places of pairwise distinct edges.

  By \cref{lem:sw-dual,lem:sw-rank}, $H^t_\onset$ is connected if and only if the matrix $\mathbf{C}[T \setminus D, D \setminus T]$ has rank $|D \setminus T|$, which is its number of columns.
  As in the proof of \cref{cor:sw-criterion}, this is the case if and only if there is a set of $|D \setminus T|$ edges in $T \setminus D$ whose rows form a nonsingular square matrix together with the columns in $D \setminus T$.
  By the above, this holds if and only if the part of $\mathsf{Conn}^t_\ell(\bar{x})$ for $j = |D \setminus T|$ holds, and no part for another value of~$j$ holds.
  Since $|\onset| = \ell \leq p$, we have $|D \setminus T| \leq 2 c \cdot p$ by \cref{lem:sw-few-cotree}, and so the value $j = |D \setminus T|$ is among those in the disjunction.
\end{proof}

The certificate $a_1, \ldots, a_j, r_1, \ldots, r_j$ is quantified inside the formula~$\mathsf{Conn}^t_\ell$ and is thus chosen separately for each time step, whereas the representatives of the switches are shared by all time steps.

\subparagraph{The proof of the theorem.}
We now put everything together.

\begin{proof}[Proof of \cref{thm:tgcs-fpt}]
  Let $(H, p)$ be an instance of \pTGCS, where $H = (V, \switches)$ has lifetime~$\tau$, such that the footprint~$G$ of~$H$ is planar and has maximum degree at most~$\Delta$ and such that each switch is connected and has size at most~$c$.
  The algorithm first removes each switch that owns no edge of~$G$.
  It rejects if $G$ is disconnected, and it accepts if $G$ consists of a single vertex.
  Otherwise, it computes a plane embedding of~$G$, the dual~$G^\ast$, and the default~$D_\emptyset$, and it rejects if $\nu(D_\emptyset) > c \cdot p$, which is correct by \cref{lem:sw-nullity}.
  It then computes the spanning tree~$T$ of~$G^\ast$ as in \cref{sec:sw-dual}, the Euler-tour word~$w$ and the word structure~$\mathbb{W}$ as in \cref{sec:sw-word}, and the structure~$\mathbb{W}^+$ as in \cref{sec:sw-owner}.
  Finally, it decides whether $\mathbb{W}^+$ satisfies the sentence
  \[
    \Phi \coloneqq \bigvee_{\ell = 0}^{p} \exists x_1 \ldots \exists x_\ell\, \Bigl(\bigwedge_{1 \leq i < i' \leq \ell} x_i \neq x_{i'} \wedge \bigwedge_{i = 1}^{\ell} \mathsf{Rep}(x_i) \wedge \bigwedge_{t = 1}^{\tau} \mathsf{Conn}^t_\ell(\bar{x})\Bigr)
  \]
  with the formulas $\mathsf{Rep}$ from \cref{lem:sw-owner} and $\mathsf{Conn}^t_\ell$ from \cref{lem:sw-conn}, and it accepts if and only if this is the case.

  For the correctness, recall that each switch has exactly one representative and that distinct switches have distinct representatives.
  Hence, by \cref{lem:sw-owner}, the tuples $(x_1, \ldots, x_\ell)$ of pairwise distinct places that satisfy~$\mathsf{Rep}$ are exactly the tuples of the representatives of the sets $\onset \subseteq \switches$ with $|\onset| = \ell$, in an arbitrary order.
  By \cref{lem:sw-conn}, such a tuple satisfies $\mathsf{Conn}^t_\ell$ for each $t \in \{1, \ldots, \tau\}$ if and only if $H^t_\onset$ is connected for each $t \in \{1, \ldots, \tau\}$.
  Thus, $\mathbb{W}^+ \models \Phi$ if and only if there is a set of at most $p$ switches that is a solution, that is, if and only if $(H, p)$ is a yes-instance.

  For the running time, note that all steps before the last one take time bounded by a computable function of $\Delta$, $c$, and~$\tau$ times a polynomial in~$|V|$:
  after removing the switches that own no edge, there are at most $|E(G)| \leq \Delta \cdot |V| / 2$ switches, and thus $H$ has size polynomial in $|V|$ and~$\tau$.
  The structure~$\mathbb{W}^+$ is an expansion of the word structure~$\mathbb{W}$ by $|\Theta|$ unary relations, where $|\Theta|$ is bounded by a computable function of $\Delta$, $c$, and~$\tau$, and it has $2 |E(G)| \leq \Delta \cdot |V|$ places.
  The sentence~$\Phi$ can be computed from $p$, $\Delta$, $c$, and~$\tau$, and so its length is bounded by a computable function of these parameters.
  Hence, by \cref{cor:sw-mc}, the last step takes $f(p, \Delta, c, \tau) \cdot |V|^{O(1)}$ time for a computable function~$f$.
\end{proof}

\end{document}